\documentclass[11pt,a4paper]{article}
\usepackage[margin=26mm,top=26mm,bottom=28mm,headheight=15pt,headsep=7mm,footskip=11mm]{geometry}
\usepackage[T1]{fontenc}
\usepackage{amsmath,amsthm,mathtools}
\usepackage{newtxtext}
\usepackage[smallerops]{newtxmath}
\usepackage{microtype,enumitem,booktabs,array,xcolor,fancyhdr}
\definecolor{ink}{HTML}{172F45}
\definecolor{link}{HTML}{006666}
\definecolor{muted}{HTML}{465C6C}
\usepackage[unicode=true,pdfdisplaydoctitle,bookmarksopen=true,bookmarksopenlevel=1,
  bookmarksnumbered=true,colorlinks,linkcolor=link,citecolor=link,urlcolor=link]{hyperref}
\usepackage{bookmark}
\usepackage[capitalise,noabbrev]{cleveref}
\hypersetup{pdftitle={Every Level of the Dot-Depth Hierarchy Is Decidable},
 pdfsubject={Automata theory, formal languages and computability},
 pdfkeywords={dot-depth, finite automata, concatenation hierarchies, pointlike sets, Lean 4},
 pdfauthor={Hao Wu and Liangran Zhao}}
\fancypagestyle{plain}{\fancyhf{}\fancyfoot[C]{\small\thepage}}
\setlist{itemsep=2pt,topsep=5pt,parsep=1pt,leftmargin=2em}
\allowdisplaybreaks[1]
\newtheoremstyle{ddplain}{8pt plus 2pt}{5pt plus 1pt}{\itshape}{}%
 {\bfseries\color{ink}}{.}{.46em}{}
\theoremstyle{ddplain}
\newtheorem{theorem}{Theorem}[section]
\newtheorem{lemma}[theorem]{Lemma}
\newtheorem{prop}[theorem]{Proposition}
\newtheorem{cor}[theorem]{Corollary}
\theoremstyle{definition}
\newtheorem{definition}[theorem]{Definition}

\crefname{prop}{Proposition}{Propositions}
\Crefname{prop}{Proposition}{Propositions}
\crefname{cor}{Corollary}{Corollaries}
\Crefname{cor}{Corollary}{Corollaries}
\title{Every Level of the Dot-Depth Hierarchy Is Decidable%
  \texorpdfstring{\hyperref[ai-disclosure]{\textsuperscript{*}}}{}}
\newcommand{\authorblock}[4]{%
  \begin{minipage}[t]{.49\textwidth}
    \centering
    \href{https://orcid.org/#2}{#1}\par
    \vspace{2pt}
    {\small #3\par}
    \if\relax\detokenize{#4}\relax\else
      {\footnotesize\href{mailto:#4}{\texttt{#4}}\par}
    \fi
  \end{minipage}}
\author{%
  \authorblock{Hao Wu}{0000-0001-9368-4744}%
    {Institute of Science and Technology Austria}{musan.haowu@gmail.com}\hfill
  \authorblock{Liangran Zhao}{0009-0006-4316-5528}%
    {School of Computer Science, Peking University}{2501112116@stu.pku.edu.cn}}
\date{29 December 2026}
\makeatletter
\renewcommand{\@maketitle}{%
  \begin{center}
  {\LARGE\bfseries\color{ink}\@title\par}
  \medskip{\large\@author\par}
  \medskip{\small\itshape\color{muted}\@date\par}
  \end{center}\par\vspace{-5pt}}
\makeatother

\newcommand{\HH}{\mathcal H}
\newcommand{\BB}{\mathcal B}
\newcommand{\RR}{\mathcal R}
\newcommand{\DD}{\mathcal D}
\newcommand{\TT}{\mathcal T}
\newcommand{\WW}{\mathcal W}
\newcommand{\CC}{\mathcal C}
\newcommand{\pp}{\preceq}
\newcommand{\geqP}{\succeq}
\newcommand{\eqv}{\equiv}
\newcommand{\Nat}{\mathbb N}
\newcommand{\Pol}{\operatorname{Pol}}
\newcommand{\Bool}{\operatorname{Bool}}
\newcommand{\cl}{\operatorname{cl}}
\newcommand{\Lift}{\operatorname{Lift}}
\newcommand{\Lists}{\mathsf L}
\newcommand{\Trees}{\mathsf T}
\newcommand{\Ev}[1]{[\![#1]\!]}
\newcommand{\lang}[1]{\mathcal L(#1)}
\newcommand{\rk}{\operatorname{rk}}
\newcommand{\mm}{\mathbf m}
\newcommand{\yy}{\mathbf y}
\newcommand{\rr}{\mathbf r}
\newcommand{\powset}{\mathcal P}
\newcommand{\fat}{\widehat}
\newcommand{\gl}{\mathsf G}
\newcommand{\A}{\mathsf A}
\newcommand{\ctree}{\mathsf Z}
\newcommand{\pal}{\mathsf Y}
\newcommand{\tr}{\operatorname{tr}}
\newcommand{\down}{\mathord{\downarrow}}
\newcommand{\up}{\mathord{\uparrow}}
\newcommand{\capto}[1]{\operatorname{cut}_{#1}}

\begin{document}
\thispagestyle{plain}
\maketitle
\begingroup
\renewcommand{\thefootnote}{\fnsymbol{footnote}}
\footnotetext[1]{For details on our use of artificial intelligence (AI), see
\hyperref[ai-disclosure]{\emph{Use of generative AI} on page~\pageref*{ai-disclosure}}.}
\endgroup

\begin{abstract}
The problem of deciding membership at every level of the dot-depth
hierarchy has been open for more than fifty years. We resolve it
with a single algorithm that takes a deterministic finite automaton
$D$ and a nonnegative integer $h$ as input and decides whether
the language $L(D)$ accepted by $D$ belongs to level $h$.

More generally, we decide whether a given list of states of $D$ is
pointlike at level $h$. This means that for every finite family of
level-$h$ languages, one can choose a word leading to each state so
that the words agree on membership in every language in the family.
We characterize pointlikeness by finite certificates. For a final
state and a nonfinal state, such a certificate proves that $L(D)$
lies outside level $h$. To prove completeness, we pass to pseudowords
and factor the witnesses simultaneously so that the left factors
agree among themselves and so do the right factors.

Our algorithm also decides separation at each integer level.
A reduction of Place and Zeitoun then gives decidability of
membership at the half-integer levels.
\end{abstract}

\section{Introduction}\label{intro}

Given a finite automaton and a nonnegative integer $h$, can we decide
whether $h$ rounds of concatenation and Boolean operations suffice to
describe its language?
Consider, for instance, the language of words ending in $a$ over
$A=\{a,b\}$. To describe this language it suffices to distinguish
the empty word from the nonempty words and to use one marked product,
\[
                 \{w\in A^*:w\text{ ends in }a\}
                 = A^*a\{\varepsilon\}.
\]
The distinction between the empty word and the nonempty words alone
does not suffice, since we have to distinguish $a$ from $b$.

For a finite nonempty alphabet $A$, write $A^*$ for the set of finite
words over $A$, $\varepsilon$ for the empty word and
$A^+=A^*\setminus\{\varepsilon\}$. Unless otherwise specified,
a \emph{level} means an integer level. For a class $\CC$ of languages over
$A$, let $\Pol(\CC)$ consist of all finite unions of marked products
\[
             L_0 a_1 L_1 \cdots a_r L_r
      \qquad (r\geq 0,\ a_i\in A,\ L_i\in\CC).
\]
We call the $L_i$ the gaps and the $a_i$ the markers.
The case $r=0$ gives $L_0$ and the empty union gives $\varnothing$.
Write $\Bool$ for Boolean closure relative to $A^*$. We fix the convention
\begin{equation}\label{hierarchy}
 \BB_0=\{\varnothing,\{\varepsilon\},A^+,A^*\},\qquad
 \HH_i=\Pol(\BB_{i-1}),\qquad
 \BB_i=\Bool(\HH_i)\quad(i\geq 1).
\end{equation}
We write $\mathrm{DD}_h(A)=\BB_h$ for level $h$ of dot-depth over $A$ and set $\HH_0=\BB_0$.

Cohen and Brzozowski introduced the dot-depth hierarchy in
1971~\cite{CB71}. The four-language basis in \eqref{hierarchy} gives
the same levels as their original definition for $h\ge1$%
~\cite[p.~2, footnote~1]{PZ26}. In 1978, Brzozowski and Knast
proved that over any alphabet with at least two letters we have
$\BB_h\subsetneq\BB_{h+1}$ for every $h\ge0$~\cite{BK78}.
Whether each $\BB_h$ admits a membership algorithm remained open
for over half a century~\cite[Section~1]{PZ26}.%
\footnote{This question also appears on the TCS500 list of open
problems in theoretical computer science~\cite{TCS}.}
Our algorithm takes $h$ as part of the input.

\begin{theorem}[Uniform membership]\label{main}
There is a single algorithm which, given $h\geq0$ and a deterministic
finite automaton $D$ over $A$, halts and decides whether $L(D)\in \mathrm{DD}_h(A)$.
The alphabet is part of the input.
\end{theorem}

In particular, we do not need to assume that $L(D)$ is star-free.

% BEGIN related-work
\subsection*{Related work}

Thomas characterized dot-depth by quantifier alternation on words%
~\cite{Thomas}. For $h\geq1$ the correspondence takes the form%
~\cite[Theorem~12]{PZGeneric}
\[
             \BB_h=\mathrm{B}\Sigma_h(<,{+}1,\min,\max,\varepsilon).
\]
Here $\Sigma_h$ consists of first-order sentences in prenex form
with fewer than $h$ quantifier blocks, or with exactly $h$ blocks
starting with an existential block. A block is a maximal run of
quantifiers of the same kind. The prefix $\mathrm B$ allows Boolean
combinations. Besides the letter predicates, the signature includes
order, successor, the two endpoint predicates and a test for the empty
word. Keeping just the letter predicates and order gives level $h$
of the Straubing--Th\'erien hierarchy~\cite{PP86}.
Its basis is $\{\varnothing,A^*\}$. Every nonempty marked product
over this basis tests for a scattered subword. Over $\{a,b\}$ the
words $(ab)^n$ and $(ab)^na$ both contain every word of length at
most $n$ as a scattered subword. Thus no fixed Boolean combination
of these tests defines $A^*a\{\varepsilon\}$, our first example.

Knast characterized the languages of dot-depth at most one by a
condition on their syntactic semigroups~\cite{Knast}. Place and Zeitoun
decided membership at level two~\cite[Corollary~12.6]{PZ19}.
The step to level three uses a stronger decision problem.
Given regular languages $L,L_1,\ldots,L_r$, the \emph{covering problem}
for $\CC$ asks whether finitely many languages in $\CC$ cover $L$,
each missing at least one $L_i$~\cite{PZCover}.
For $r=1$ and $\CC$ closed under finite unions, this is separation.

Write $\operatorname{BPol}(\CC)=\Bool(\Pol(\CC))$. Place and
Zeitoun proved that covering for $\operatorname{BPol}(\CC)$ is
decidable when $\CC$ is a \emph{finite} quotient-closed Boolean
algebra~\cite[Theorem~3.7]{PZ21}. To see how this gives level two,
let $\mathrm{AT}$ be the class of \emph{alphabet-testable} languages.
Membership in such a language depends only on the set of letters
occurring in a word. By a result
of Pin and Straubing~\cite{PS85}, level two of the Straubing--Th\'erien
hierarchy is $\operatorname{BPol}(\mathrm{AT})$%
~\cite[Theorem~3.10]{PZ21}. Since $\mathrm{AT}$ is finite and
quotient-closed, the theorem applies. The transfer theorem for
successor~\cite{PZSucc} then gives covering for $\BB_2$%
~\cite[Corollary~3.12]{PZ21}.

What happens if we now take $\CC=\BB_2$? This class contains
every singleton, so the finiteness hypothesis fails. A different
result of Place and Zeitoun~\cite{PZ24,PZ26} gives the following Turing reduction
\[
    \text{membership in }\BB_{i+1}
       \ \leq_{\mathrm T}\ \text{covering for }\BB_i
       \qquad(i\geq1).
\]
Taking $i=2$ gives membership at level three%
~\cite[Corollaries~12.3 and~12.7]{PZ26}. To take $i=3$ we would
need \emph{covering} at level three.

The half level $i+1/2$ is $\HH_{i+1}=\Pol(\BB_i)$. Place decided
separation and covering at dot-depth $5/2$ and membership at
dot-depth $7/2$~\cite[Corollaries~3.11 and~3.12]{Place}.
The preprint of Barloy, Cadilhac, Paperman and Straubing on
quantifier alternation was withdrawn~\cite{BCPS}. We do not use
its results.

We decide covering at each integer level by keeping track of
several words at once. To see why this helps even for membership,
we first consider two words, one accepted by the given automaton
and the other rejected.
% END related-work

\section{From membership to simultaneous agreement}\label{guide}

We can enumerate expressions for the languages in $\BB_h$ and test
each of them for equality with $L(D)$. This settles the question if
$L(D)\in\BB_h$. What can we enumerate if $L(D)\notin\BB_h$?

Let $f:A^*\to M$ be a map to a finite set. For the moment, think of
$f(w)$ as the state reached by $D$ on $w$. Suppose we have chosen
finitely many languages in $\BB_h$ as tests. If the answers to these
tests determine whether $D$ accepts, then $L(D)$ is a union of classes
of the induced partition, and thus belongs to $\BB_h$. Otherwise
there is an accepted word and a rejected word with the same answers.
The words may change when we add tests. We will see that we can keep
their two states fixed.

For a finite set $I$ of size $k$, call a tuple $\mm=(m_i)_{i\in I}\in M^I$
\emph{pointlike at level $h$} for $f$ if for every finite
$\mathcal F\subseteq\BB_h$ there exist words $w_i$ such that
\begin{equation}\label{agreement}
 f(w_i)=m_i\quad(i\in I),\qquad
 w_i\in L\ \Longleftrightarrow\ w_j\in L
       \quad(i,j\in I,\ L\in\mathcal F).
\end{equation}
We allow repeated entries and the empty tuple. We call $f^{-1}(s)$
the fiber of $s$.

A pair $(s,t)$ is pointlike at level $h$ if and only if no language
in $\BB_h$ contains the fiber of $s$ and misses the fiber of $t$.
Indeed, a separator is by itself a distinguishing test. Conversely,
if a finite family precludes agreement, take the union of the classes
of its partition which meet the first fiber.

\begin{prop}[The finite obstruction]\label{pairs}
For $F\subseteq M$, the language $f^{-1}(F)$ belongs to $\BB_h$ if and
only if no pair $(s,t)$ with $s\in F$ and $t\notin F$ is pointlike at level $h$.
\end{prop}
\begin{proof}
If $f^{-1}(F)\in\BB_h$, this language separates every such pair.
Conversely, choose a separator $L_{s,t}$ for each pair. Then
\[
             f^{-1}(F)=\bigcup_{s\in F}\ \bigcap_{t\notin F}L_{s,t}.
\]
In fact the intersection indexed by $s$ contains the fiber of $s$
and misses every fiber outside $F$. Both operations are finite.
\end{proof}

We will also use the following version for several fibers. Given
$D_i\subseteq M$ for $i\in I$, we have
\begin{equation}\label{cover-test}
 \begin{aligned}
 &\text{no tuple in }\textstyle\prod_{i\in I}D_i\text{ is pointlike}\\[-1pt]
 &\qquad\Longleftrightarrow\
 \begin{gathered}
  A^*\text{ has a finite cover by languages in }\BB_h,\\
  \text{each disjoint from some }f^{-1}(D_i).
 \end{gathered}
 \end{aligned}
\end{equation}
For the forward implication take the union of the distinguishing
families over all tuples in the finite product. Each class of the
induced partition misses some $f^{-1}(D_i)$, since otherwise we
could choose a word in it from every preimage. For the converse use
the cover as the family of tests. A piece containing one of the
words must contain all of them. When $I$ is empty the empty tuple is
pointlike and no such cover exists.

\begin{theorem}[Simultaneous agreement for automata]\label{point}
Given a deterministic finite automaton, a nonnegative integer $h$ and
a finite list of states, one can decide whether the list is pointlike
at level $h$ for the map sending a word to the state reached from the
initial state.
\end{theorem}

% BEGIN pointlikes
\paragraph{Pointlike sets and covering.}
Suppose $f=\alpha$ is a morphism to a finite monoid. Taking
$D_i=\{m_i\}$ in \eqref{cover-test} shows that $\mm$ is pointlike
precisely when $\{m_i:i\in I\}$ is a $\BB_h$-set for $\alpha$ in
the terminology of Place and Zeitoun~\cite[Section~4.2]{PZ26}.
Equivalently, every finite $\BB_h$-cover of $A^*$ has a member $K$
with $\{m_i:i\in I\}\subseteq\alpha(K)$. This is exactly membership
in the optimal universal imprint for $K\mapsto\alpha(K)$%
~\cite{PZCover,PZ21}. We retain the indices
because in a product we must multiply the two entries with the same
index. The use of a common theory in \cref{semantics} has a classical
counterpart for pointlike sets of finite semigroups, where the
representatives have a common profinite projection%
~\cite[Proposition~2.1]{ACZ}.

To decide covering for $L,L_1,\ldots,L_r$, take a product automaton
recognizing all these languages with respective final sets
$D_0,D_1,\ldots,D_r$. Apply \cref{point} to each tuple in
$D_0\times\cdots\times D_r$. By \eqref{cover-test}, excluding all
these tuples amounts to covering $A^*$ with each piece missing one
of $L,L_1,\ldots,L_r$. Discard the pieces missing $L$ to obtain the
desired cover. Conversely, a cover of $L$ extends to such a cover of
$A^*$ by adjoining the complement of its union.

Taking $r=1$ gives separation for $\BB_h$. Since each $\BB_h$ is
a quotient-closed Boolean algebra of regular languages%
~\cite[Proposition~23 and Theorem~29]{PZGeneric}, the reduction
of Place and Zeitoun~\cite[Theorem~50]{PZGeneric} now gives
membership at the next half level $\Pol(\BB_h)$.
% END pointlikes

\paragraph{Why the words must be allowed to vary.}
Take the two-state unary automaton accepting words of even length.
For every fixed test in $\BB_h$, membership of $a^n$ is eventually
constant by \cref{stability}. Given finitely many tests, choose an even
$n$ beyond all their thresholds. The words $a^n,a^{n+1}$ agree on
every test and lead to different states. Thus the two states are
pointlike at every level. Yet for $h\ge1$ no fixed pair of words
works, since $\{a^n\}$ itself is a level-one test for every $n$.

\subsection{Outline of the proof}

To replace the varying witnesses in \eqref{agreement} by fixed ones,
we pass to the compact monoid of pseudowords. We also replace the
state map by a finite monoid morphism $\alpha$. In this setting a
tuple is pointlike precisely when its fibers have representatives
agreeing on \emph{all} tests in $\BB_h$.
We need to recover finite evidence for this assertion.

Here is the first difficulty. Suppose we cut a word as $uv$ and
want to cut all its representatives simultaneously. Even when each
representative admits a suitable cut, the left factors must agree
among themselves, and so must the right factors. In \cref{semantics}
we allow the common positive theory to extend that of $uv$. Writing
$P(uv)$ for the resulting set of tuples, we prove the identity
\[
                         P(uv)=P(u)P(v).
\]
The nontrivial inclusion follows by taking a maximal cut and lifting
it to each representative and back.

At level one we can record all the necessary information in a finite
set of pairs $(s,E)$, where $s$ is a monoid element and $E$ is a set
of tuples. We work out this case in \cref{conclusion}. At level two,
inserting a factor $y$ between two copies of the idempotent power
$x^\omega$ requires
a comparison of $y$ with $x$ at level one. We record this comparison
by an edge from the request for $y$ to the request for $x$. Further
comparisons give trees. A finite table of regular tree languages
can describe infinitely many such requests. We give
the rules for these tables in \cref{checker} and prove their soundness
in \cref{soundness}.

For completeness we need a finite description of these families of
trees that preserves the product identity. We first prove a generation
result for finite projections in \cref{full-generation}. We then show
how to factor trees simultaneously in \cref{completion} and how to
choose a finite set of witnesses for them in \cref{support}. The
difficulty is to make one projection exact while keeping all the
previously chosen coordinates. We do this in \cref{joint,truncation}
and use it to construct a finite table in \cref{selection,table}. Finally,
\cref{algorithm} shows how to search for these tables and combines
the two searches to prove \cref{point,main}.

\section{Pseudowords, cuts and tuple requests}\label{semantics}

To use concatenation we would like the image of $uv$ to be
determined by the images of $u$ and $v$. Knowing the states reached
from the initial state need not suffice. Instead we record the action
of a word on \emph{every} state.

\subsection{Passing to a finite monoid}

Let $Q$ be the state set of $D$ and let $q_0$ be its initial state.
Write $q\cdot w$ for the state reached from $q$ on reading $w$.
Put $\rho(w)=q_0\cdot w$ and $\tau_w(q)=q\cdot w$. We multiply
these transformations in reading order, so $\tau_u\tau_v=\tau_{uv}$. We also record whether a word
is empty. More precisely, put
\[
  \delta(w)=\begin{cases}0&w=\varepsilon,\\1&w\ne\varepsilon,\end{cases}
  \qquad
  \alpha(w)=(\tau_w,\delta(w)),\qquad M=\alpha(A^*),
\]
where the second coordinates multiply by taking the maximum. Thus
$\alpha:A^*\to M$ is an onto morphism to a finite monoid. We can
compute $M$ by starting with the identity and closing under right
multiplication by the images of the letters.

\begin{lemma}[Lifting a tuple of states]\label{presented}
For each $i\in I$ let $t_i\in Q$ and
$D_i=\{(\tau,b)\in M:\tau(q_0)=t_i\}$. Then $(t_i)_{i\in I}$ is
pointlike for $\rho$ if and only if some tuple in $\prod_i D_i$ is
pointlike for $\alpha$.
\end{lemma}
\begin{proof}
We have $\rho^{-1}(t_i)=\alpha^{-1}(D_i)$. Thus the covers on the
right of \eqref{cover-test} are the same for the two problems.
\end{proof}

From now on $\alpha:A^*\to M$ can be any onto morphism to a finite
monoid equipped with a morphism $\beta:M\to(\{0,1\},\max)$ satisfying
$\beta\alpha=\delta$. In the construction above $\beta$ is projection
onto the second coordinate. In particular,
$\alpha(w)=1_M$ if and only if $w=\varepsilon$. We call $\delta(w)$
the \emph{base value} of $w$ and write $1$ for the identity when the
monoid is clear.

\subsection{The compact monoid of words}\label{compact-words}

We want to choose one representative in each fiber that will work
for all finite families of tests. The unary example shows why we
have to enlarge the space of words.

Let $\mathcal M$ consist of all morphisms $\gamma:A^*\to M_\gamma$
whose target is a monoid on a finite initial segment of
$\Nat=\{0,1,\ldots\}$. Give each $M_\gamma$ the discrete topology.
Writing $\cl$ for closure in the product topology, put
\[
       U=\cl\bigl\{(\gamma(w))_{\gamma\in\mathcal M}:w\in A^*\bigr\}
                  \ \subseteq\ \prod_{\gamma\in\mathcal M}M_\gamma .
\]
Then $U$ is a compact Hausdorff monoid. We call its elements
\emph{pseudowords}. We identify a word with its image. This map
is injective since a finite quotient can distinguish all words of
length at most $n$ by identifying all longer words with a zero.
Every morphism to a finite monoid extends continuously to $U$ by
numbering the elements of its target and projecting to the
corresponding coordinate. We use the same notation for the extension,
which is unique by density.
Continuous morphisms to finite monoids separate points. Taking
finite products shows that their fibers form a basis of clopen sets
(sets that are both open and closed). By compactness, each clopen
set is a union of fibers of one such morphism. The \emph{trace}
of $K\subseteq U$ is $K\cap A^*$. Density implies that a clopen
set is determined by its trace.

In any compact Hausdorff monoid separated by continuous morphisms to
finite monoids we put $x^\omega=\lim_{n\to\infty}x^{n!}$.
Indeed, the powers of an element of a finite monoid are eventually
periodic. Any sufficiently large exponent divisible by the period
gives the same idempotent. Thus the factorial powers eventually
stabilize in each finite quotient. Compactness supplies a
cluster point and separation forces uniqueness and hence convergence.
Consequently $x^\omega$ is idempotent. Its image under any such morphism
depends only on the image of $x$ under that morphism, proving continuity
of $x\mapsto x^\omega$.

\begin{lemma}[Products and comparison of cuts]\label{word-cuts}
The product of two clopens in $U$ is clopen and its trace is the
concatenation of their traces. Multiplication $U^2\to U$ is open.
If $uv=xy$, some $t\in U$ satisfies
\[
    (u=xt,\ y=tv)\qquad\text{or}\qquad(x=ut,\ v=ty).
\]
\end{lemma}
\begin{proof}
Suppose the traces of $K,L$ are recognized by $f,g$, respectively.
For an ordinary word $w$ put
\[
 C(w)=\{(f(l),g(r)): w=lr,\ l\ne\varepsilon\}.
\]
A cut of $uv$ is either in $u$ or in $v$. Hence
\[
 C(uv)=\{(s,tg(v)):(s,t)\in C(u)\}
       \cup\{(f(u)s,t):(s,t)\in C(v)\}.
\]
It follows that the finitely many triples $(f(w),g(w),C(w))$ form
a quotient monoid. They recognize the concatenation of the two
traces, since the cut with empty left factor can be tested using
$g(w)$. The corresponding clopen is the closure of that concatenation.
This closure equals $KL$, since $KL$ is compact and ordinary words
are dense in each of $K,L$.
Open rectangles are unions of clopen rectangles, which gives openness.

For comparability, take clopen neighborhoods of the four factors.
The two corresponding open products have an intersection containing
$uv$, hence containing an ordinary word. The trace assertion provides
both cuts of that same word. Ordinary cuts are comparable. The relation
in the display is closed in all four entries, since the auxiliary $t$
ranges over a compact space. Shrinking the neighborhoods gives the
claim.
\end{proof}

The finite quotient distinguishing the empty word, each single letter,
and all longer words shows that the unit and individual letters are
isolated. A cut of the unit is trivial, and a cut of a letter has a unit
factor. Every nonunit starts with some letter, by density and finiteness
of $A$.

\subsection{Positive theories}

Interpret \eqref{hierarchy} in $U$, using the singleton of the unit,
clopen complements, and multiplication with the letter singletons.
The traces are the ordinary classes by \cref{word-cuts} and induction
on the expressions. A polynomial can equivalently be built by taking
gaps, unions and marked binary products. Distribute unions and concatenate
the two lists of gaps around the new marker.
The positive theory of $x$ at level $i$ is the set of all $T\in\HH_i$
containing $x$. For $i\geq0$ write
\[
  x\pp_i y\quad\Longleftrightarrow\quad
      \forall T\in\HH_i\ (x\in T\Rightarrow y\in T),\qquad
  x\eqv_i y\quad\Longleftrightarrow\quad x\pp_i y\ \text{and}\ y\pp_i x .
\]
Thus $\eqv_i$ is agreement on $\BB_i$. Since the previous Boolean
level is included among the tests, $x\pp_j y$ implies $x\eqv_i y$
whenever $i<j$. At level zero agreement is equality of base values,
so $x\pp_i y$ always implies $\delta(x)=\delta(y)$.

\begin{lemma}[Test families and lifting cuts]\label{test-family}
Each $\pp_i$ is a closed preorder compatible with multiplication.
For $i>0$ the family $\HH_i$ is closed under finite intersections
and ordinary concatenation, and contains every ordinary word singleton.
In particular, $w\pp_i y$ with $w$ an ordinary word implies $y=w$.
If $uv\pp_i w$ with $i>0$, there are $b,c$ satisfying
$u\pp_i b$, $v\pp_i c$ and $w=bc$.
\end{lemma}
\begin{proof}
All tests are clopen. For $b\in A$ write
$b^{-1}L=\{u\in U:bu\in L\}$ for the left quotient and
$Lb^{-1}=\{u\in U:ub\in L\}$ for the right quotient.
Quotients by a letter preserve each family.
For a marked product $L a R$ the left quotient by $b$ is
$(b^{-1}L)aR$ together with $R$ if $b=a$ and $1\in L$.
The right quotient is symmetric. These operations commute with
Boolean operations and preserve the base family. Thus contexts by
ordinary words preserve the preorder. Closedness follows by intersecting
the closed implications for individual clopens. Density then gives
compatibility with arbitrary contexts.
For $S,T$ in a positive level $i>0$, the product $ST$ is the union of
$Sa(a^{-1}T)$ over letters $a$, together with $S$ if $1\in T$.
This also gives the singleton assertion by products of letters.

Here is the intersection argument. A family has a \emph{local meet}
if two tests holding at a point have a common refinement there.
It has a \emph{local split} if $xy\in T$ allows tests $L\ni x,R\ni y$
with $LR\subseteq T$. A Boolean level has local meets and hence local
splits. Indeed, in the absence of a local split the closed set
$\{(u,v):uv\notin T\}$ meets each rectangle of test neighborhoods of
$x,y$. Local meets and compactness give one such pair satisfying
all these tests. Compatibility of the corresponding Boolean theories
contradicts $xy\in T$.

Local splitting passes to the polynomial level by induction over gaps,
single letters, unions and products. For a product, compare its witnessing
cut with the given cut by \cref{word-cuts}. Split the factor containing
the given cut, reattaching the unchanged factor on its original side.
For a letter one factor is the unit. To merge tests $S,T$ at a common
point, induct on the polynomial $S$. At a product split $T$ at the cut
of $S$, merge the two sides recursively and multiply the results.
The union and letter cases follow by choosing the successful summand
and the letter singleton, respectively. First carry out this induction
against a gap $T$, using meets of gaps. In this first induction split
$T$ inside $\BB_{i-1}$, so both tests passed to the induction
hypothesis are still gaps. Then interchange the two sides
to obtain the gap case for the induction against arbitrary polynomial
$T$. This proves local meets. A finite subcover of the compact
intersection gives an actual intersection test.

Finally the closed space of cuts of $w$ meets each rectangle $L\times R$
of positive test neighborhoods of $u,v$ because $LR$ is a positive test.
Finite intersections and compactness give the required cut.
\end{proof}

\begin{lemma}[Stability of powers]\label{stability}
For each test in $\BB_i$ or $\HH_i$ there is $n$ such that in every
two-sided context $x^n$ and $x^{n+1}$ give the same answer for all
$x\in U$. In particular $x^\omega\eqv_i x^\omega x x^\omega$.
\end{lemma}
\begin{proof}
Write $x\to_S x'$ if $lxr\in S$ implies $lx'r\in S$ for every $l,r$.
The key product rule is
\[
 x\to_S x',\quad y\to_T y',\quad x'y=xy'
     \quad\Longrightarrow\quad xy\to_{ST} x'y.
\]
Compare the cut $lx\mid yr$ with a cut witnessing $lxyr\in ST$.
Either the first factor contains $x$ in context or the second contains
$y$ in context. Rewriting in the corresponding factor gives the same
product by the balance equation.

The unit singleton has threshold one and a letter singleton has
threshold two, by the trivial cuts above. Thresholds can be increased
by extending contexts. Boolean operations preserve a common threshold.
For a product, if the two thresholds are $n,m$, apply the product
rule to $x^n,x^m$ increasing either exponent and extend the contexts
by one copy of $x$. Apply it to
$x^{n+1},x^{m+1}$ decreasing either exponent. The common threshold
$n+m+1$ works. This proves the assertion by induction on the syntax.
Use the clopen test on $x^{r!}$ and $x^{2r!+1}$ and pass to the
limit.
\end{proof}

\begin{lemma}[Insertion]\label{insert}
Put $e=x^\omega$. If $y\pp_i x$ then $e\pp_{i+1}eye$.
At $i=0$ the hypothesis is precisely equality of the two base values.
\end{lemma}
\begin{proof}
For any idempotent $e$, agreement of $e,eye$ on $\BB_i$ implies
$e\pp_{i+1}eye$. In fact $e\to_T eye$ holds on every gap by compatibility.
It holds for letters since $le^2r$ can be a letter only when $e=1$,
in which case agreement on the unit gives $eye=1$. The product rule
works with $e=e^2$ since $(eye)e=e(eye)$, and unions pose no further
condition.

For $i=0$, equality of base values gives the required agreement.
For $i>0$, apply the induction hypothesis after lowering the grade to
get $e\pp_i eye$. In the reverse direction $eye\pp_i exe\eqv_i e$
by compatibility and \cref{stability}. This gives agreement on $\BB_i$.
\end{proof}

\subsection{Common theories above a lower bound}

Fix $h\geq1$ and an index set $I$ of size $k$. We multiply tuples
in $N=M^I$ (also written $M^k$) coordinatewise. We use bold letters
for tuples, so $\mm=(m_i)_{i\in I}$. The power set $S=\powset(N)$
has the setwise product
\[
             EF=\{\mathbf u\mathbf v:\mathbf u\in E,\ \mathbf v\in F\}.
\]
In particular $\varnothing$ is an allowed set label. Put
$X=M\times S$ with componentwise multiplication. For $s\in M$ write
$\Delta(s)=(s)_{i\in I}$ and $\fat s=(s,\{\Delta(s)\})\in X$.
Thus $1_X=\fat{1_M}$. For $u\in U$ put
\[
 P(u)=\left\{\mm\in N:
    \exists w\geqP_h u\ \ \forall i\in I\ \exists v_i\eqv_h w,\
                 \alpha(v_i)=m_i\right\}.
\]
It always contains $\Delta(\alpha u)$. When $u$ is a finite word
\cref{test-family} makes this the only possible tuple.

\begin{lemma}[Compact agreement]\label{compact-match}
A tuple is pointlike for $\alpha$ at level $h$ if and only if it belongs
to $P(u)$ for some $u\in U$.
\end{lemma}
\begin{proof}
In the compact product of the specified fibers impose agreement on each
clopen test in $\BB_h$. Each such constraint is closed, and
\eqref{agreement} gives the finite intersection property, including
nonemptiness for the empty list. A solution has a common theory. Take
any coordinate as $w=u$, or $w=u=1$ for the empty tuple. Conversely,
given the common theory, a finite family specifies for each coordinate
a clopen neighborhood inside the required fiber on which all its
answers persist. Density supplies ordinary words. The trace
identification establishes \eqref{agreement}.
\end{proof}

To certify that $\mm\in P(u)$, we first ask for less. Suppose that
for each $i$ we can go from $u$ to a point $v\geqP_h u$ in the fiber
of $m_i$. These points agree on $\BB_{h-1}$, but they need not agree
on $\BB_h$. We therefore ask that the same choices be possible again
starting at each such $v$. With a \emph{budget} of $d$ successive
choices, this gives the following recursion. Put
$P_0(u)=N$ and
\begin{equation}\label{budget}
  \mm\in P_{d+1}(u)\quad\Longleftrightarrow\quad
     \forall i\in I\ \exists v\geqP_h u,\
                       \alpha(v)=m_i,\quad\mm\in P_d(v).
\end{equation}
The same tuple is requested at every successor. Only the coordinate
that the successor must realize is changed.

\begin{lemma}[Exact products and budgets]\label{tuples}
For all $u,v\in U$ and $d\ge0$,
\[
  P(uv)=P(u)P(v),\qquad P_d(u)P_d(v)\subseteq P_d(uv),\qquad
  P(u)=\bigcap_{d\geq0}P_d(u).
\]
The $P_d$ decrease. Membership of a fixed tuple in $P_d(u)$ or in
$P(u)$ is a closed condition on $u$.
\end{lemma}
\begin{proof}
Every nonempty closed subset of a compact space with a closed preorder
contains a maximal point. Intersect the subset with the upper cones of
a chain in it. The finite intersection property supplies an upper bound
in the subset, so the maximal element principle applies.

Multiplication of witnesses gives $P(u)P(v)\subseteq P(uv)$.
For the reverse inclusion let $w$ witness $\mm\in P(uv)$ and
choose $v_i\eqv_h w$ mapping to $m_i$. In the closed set of cuts
$w=bc$ with $u\pp_h b$ and $v\pp_h c$, take a componentwise maximal cut.
The set is nonempty by \cref{test-family}. Lift that cut to each $v_i$,
then lift the resulting cut back to $w$. In the product preorder we get
\[
 (b,c)\ \preceq\ (b_i,c_i)\ \preceq\ (b'_i,c'_i),\qquad
 b_i c_i=v_i,\quad b'_i c'_i=w.
\]
Maximality forces both intermediate factors to be equivalent to their
respective starting factors. Consequently
\[
 \mm=\bigl(\alpha(b_i)\bigr)_{i\in I}\bigl(\alpha(c_i)\bigr)_{i\in I}
        \in P(u)P(v).
\]
Here the same $b$ serves as the common representative for all left
factors, and the same $c$ serves for all right factors.

Induction in \eqref{budget} gives monotonicity in $d$ and the product
inclusion. At each step closedness follows by projecting a closed
condition on the compact space of successors and intersecting over
coordinates. A common class supplies witnesses at every budget.
Indeed, once we have chosen $(v_i)_{i\in I}$ in this class, we can
use the same family again above each $v_i$, since $v_i\eqv_h v_j$
for all $i,j$.
Conversely, suppose $\mm\in P_d(u)$ for every $d$. Take a maximal
$w\geqP_h u$ satisfying these same conditions. For each $i$, successors
above $w$ with image $m_i$ that still support the tuple at budget $d$
form decreasing nonempty compact sets. A point in their intersection
is equivalent to $w$ by maximality. This gives the common class, and
the intersection formula also gives closed membership for $P$.
\end{proof}

\subsection{A finite rank}

We will repeatedly enlarge a set of tuples at an idempotent. A
useful measure of progress has to survive multiplication on either
side. The cardinality of the set may decrease under multiplication,
so we count its divisors instead. For any finite monoid $B$ put
$\rk_B(f)=|\{g\in B:f\in BgB\}|$. The rank of a product is at least
the rank of either factor, by inclusion of the divisor sets.
We will use finite monoids ordered by a join operation $\vee$ over
which multiplication distributes on both sides. The order is given
by $f\le g$ if and only if $f\vee g=g$. Examples include
power monoids and their products, with componentwise union.

\begin{lemma}[Strict growth in a local monoid]\label{strict}
If $f^2=f$, $fg=gf=g$ and $f<g$, then $\rk_B(f)<\rk_B(g)$.
In particular, if $f^2=f$ and $f\vee fYf\ne f$, then
$\rk_B(f\vee fYf)>\rk_B(f)$.
\end{lemma}
\begin{proof}
Since $f$ divides $g$, equality of ranks would give $f=lgr$.
On the finite set $D=\{x:fx=x\}$ let $T_a(x)=fax$. Then
$T_l\circ T_g\circ T_r$ is the identity by $fg=gf=g$ and $f=lgr$.
Thus $T_l\circ T_g$ is surjective, hence injective, so left multiplication
by $g$ is injective on $D$. It is monotone. The finite set $\{x\in D:x<gx\}$ contains $f$.
A maximal element $x$ of this set would satisfy $gx<g^2x$ by
monotonicity and injectivity. Thus $gx$ is a strictly larger element
of the same set, a contradiction. For the last assertion use distributivity and $f^2=f$
to check both absorption identities.
\end{proof}

\section{The two initial levels}\label{conclusion}

We continue with a surjective $\alpha$ with $\beta\alpha=\delta$.
In particular $\alpha^{-1}(1)=\{\varepsilon\}$, and the extension to
$U$ also has just the identity above $1$. For the latter assertion
use density in the clopen fiber.

\begin{prop}[Level zero]\label{zero}
The tuple $\mm$ is pointlike at level zero if and only if
$m_i=1\Longleftrightarrow m_j=1$ for every $i,j\in I$.
\end{prop}
\begin{proof}
Use $\{\varepsilon\}$ as a test for necessity. Conversely take any
preimage word at each coordinate. The hypothesis makes all these
words agree on the four tests of $\BB_0$.
\end{proof}

\subsection{A certificate at level one}

Set $h=1$. By \cref{compact-match} we want to know whether $\mm\in P(u)$ for
some $u$. A first attempt is to keep pairs $(s,E)$ with the intended
meaning
\[
            \exists u\in U\qquad \alpha u=s,\qquad E\subseteq P(u).
\]
We have the diagonal pairs $\fat s$, and we can multiply pairs by
\cref{tuples}. However, any product of diagonal pairs is still
diagonal. How can we obtain even one tuple with two distinct entries?

By \cref{insert}, whenever $u$ and $v$ agree on emptiness, we have
$u^\omega\pp_1 u^\omega v u^\omega$. Thus at an idempotent we
can try to insert a tuple $\yy$ between two copies of $E$. For
each coordinate $i$ we need a middle factor with image $y_i$ that
still supports the whole tuple $\yy$. This leads to the following
rule.

\begin{definition}[A level-one certificate]\label{one-cert}
Call a pair $(s,E)\in X$ a \emph{cell}. Fix $T\subseteq X$.
Relative to $T$, cells have finite derivations by the following rules.
\begin{enumerate}[label=\textup{(\roman*)}]
\item Derive $\fat s$ for any $s\in M$.
\item Multiply two derived cells.
\item From an idempotent derived cell $(s,E)$ derive $(s,E\cup EYE)$
for any $Y\subseteq N$ satisfying
\begin{equation}\label{firstquery}
\forall\yy\in Y\ \forall i\in I\quad
 \bigl[(s=1\Longleftrightarrow y_i=1)\ \land\
 \exists F\subseteq N\ \bigl((y_i,F)\in T\ \land\ \yy\in F\bigr)\bigr].
\end{equation}
\end{enumerate}
Every member of $T$ must be derivable relative to $T$.
At least one $(s,E)\in T$ must have $\mm\in E$.
\end{definition}

The premises of a derivation are earlier steps of that derivation.
The query \eqref{firstquery} can use any member of $T$, including
a cell whose derivation uses the current step. There is no strict
growth condition in this rule.

\paragraph{Example.}
Return to the unary automaton for even length and take $I=\{1,2\}$.
Its refined monoid
has elements $1,e,z$, the images of the empty word, the positive
even powers and the odd powers, respectively. On $\{e,z\}$ we have
$e^2=z^2=e$ and $ez=ze=z$. Put
\[
       F=\{e,z\}^2,\qquad T=\{(e,F),(z,F)\}.
\]
Start with the idempotent $\fat e=(e,\{(e,e)\})$ and take $Y=F$.
For any $\yy\in F$ and either coordinate $i$, the cell $(y_i,F)$
in $T$ answers \eqref{firstquery}. Since $(e,e)$ acts as the identity
on $F$, rule (iii) gives $(e,F)$. Multiplying by $\fat z$ gives
$(z,F)$, since multiplication by $z$ interchanges $e$ and $z$.
In particular $(e,z)$ has a certificate.

This derivation used $(e,F)$ in the query that produced it. To see
why this is legitimate, we distinguish a premise of the rule from
an answer to its query. Only the latter will be used at a smaller
budget.

\begin{lemma}[Soundness at level one]\label{one-sound}
Every tuple with a level-one certificate is pointlike at level one.
\end{lemma}
\begin{proof}
Say that $u$ supports $(s,E)$ at $d$ if $\alpha u=s$
and $E\subseteq P_d(u)$, now with $h=1$. At budget zero every cell
has support by surjectivity. Suppose all cells in $T$ have support
at $d$. Induct on a derivation to obtain support at $d+1$. The diagonal and product steps follow from
\cref{tuples}. In the last step let $u$ support the premise at $d+1$.
It is idempotence of the \emph{cell} that allows every positive
power of $u$ to support it. Closedness then gives the same support
at $e=u^\omega$.

Fix $\mathbf l,\rr\in E$, $\yy\in Y$ and a coordinate $i$.
The query and the budget-$d$ hypothesis give a $v$ with
$\alpha v=y_i$ and $\yy\in P_d(v)$. The unit test gives equality of
the base values of $u,v$, hence $e\pp_1 eve$ by \cref{insert}.
Apply \eqref{budget} to $\mathbf l,\rr\in P_{d+1}(e)$ at coordinate
$i$ to obtain $x,z\geqP_1 e$ with images $l_i,r_i$ and
$\mathbf l\in P_d(x)$, $\rr\in P_d(z)$. Now
\[
 e\pp_1 xvz,\qquad \alpha(xvz)=l_i y_i r_i,\qquad
                  \mathbf l\yy\rr\in P_d(xvz).
\]
Thus $e$ supports the conclusion at $d+1$. This completes the two
inductions. Intersect the decreasing nonempty closed sets of supports
of the cell containing $\mm$ and use \cref{tuples,compact-match}.
\end{proof}

\subsection{Generating all tuples at a pseudoword}

For the converse we need to know that the enlargement in
\eqref{firstquery} can produce enough tuples. We state here the
generation lemma that will also be used for all higher levels.
Its proof in \cref{full-generation} uses only the properties of
$P$ proved in \cref{semantics}.

Fix any $h\ge1$. For the moment we keep the pseudoword itself
instead of its image in $M$. Give $S=\powset(N)$ the discrete
topology. We construct closed submonoids $\RR_d$ of $U\times S$.
Here $d$ counts stages of generation, independently of the budget
in $P_d$. Start with $\RR_0=\{(u,\{\Delta(\alpha u)\}):u\in U\}$.
Let $\RR_{d+1}$ be the closed submonoid generated by $\RR_d$ and
\begin{equation}\label{high-gen}
        (e,E\cup EYE),\qquad (e,E)\in\RR_d,\quad
        (e,E)^2=(e,E),\quad\varnothing\ne Y\subseteq P(e).
\end{equation}
The sets of generators are compact. For the new generators this follows
by closed membership, finiteness of $N$, and continuity of the displayed
operation on the compact parameter set.

\begin{lemma}[Generation of the full tuple set]\label{top-exact}
Put $d_* = |\{E\subseteq N:E\ne\varnothing\}|$ and
$\RR=\RR_{d_*}$. Then $\RR_d=\RR$ for $d\ge d_*$.
For every $u\in U$ and $d\ge0$,
\[
 (u,E)\in\RR_d\ \Longrightarrow\
       \{\Delta(\alpha u)\}\subseteq E\subseteq P(u),
 \qquad\text{and}\qquad (u,P(u))\in\RR .
\]
\end{lemma}

The last assertion is the essential one. Individual tuples in $P(u)$
could in principle occur in different pairs $(u,E)$. The lemma gives
a single pair containing all of them. Although the definition of
$\RR_d$ uses the unknown sets $P(e)$, we use it only to prove
that a finite certificate exists.

\begin{prop}[Level one]\label{one}
The tuple $\mm$ is pointlike at level one if and only if it has a
level-one certificate.
\end{prop}
\begin{proof}
One direction is \cref{one-sound}. Conversely, form the finite set
\[
 T=\{(\alpha u,E): (u,E)\in\RR_d\text{ for some }d\}
\]
using \cref{top-exact} at $h=1$. For $\yy\in P(u)$, choose a witnessing common theory above $u$.
For each $i$, take a representative $v_i$ of that same theory with
$\alpha v_i=y_i$. Then $\yy\in P(v_i)$, since the theory also lies
above $v_i$. The cell $(y_i,P(v_i))$ belongs to $T$ by
\cref{top-exact}, and $u\pp_1 v_i$ gives agreement on emptiness.
Consequently every $Y\subseteq P(u)$ meets the query for $\alpha u$.

The pairs $(u,E)$ for which $(\alpha u,E)$ is derivable form a
submonoid by the first two rules. It is closed since derivability
depends only on the finite data $(\alpha u,E)$. It contains $\RR_0$.
If it contains $\RR_d$, the query just proved and the last rule
put every generator in \eqref{high-gen} in the submonoid. It therefore
contains $\RR_{d+1}$. This proves derivability of
all of $T$. Finally choose $u$ with $\mm\in P(u)$ by
\cref{compact-match}. The cell $(\alpha u,P(u))$ belongs to $T$
by \cref{top-exact}, as required.
\end{proof}

Both tests are finite. In the second one we can enumerate all $T$ and
compute the least set of derivable cells for each $T$ by closing
under the three rules. This terminates since $X$ is finite.
The empty tuple causes no exception in either test.

\section{The finite test}\label{checker}

Fix $h\ge2$ and put $p=h-1$. As in \cref{semantics}, $\alpha$ is
onto and $\beta\alpha=\delta$. By \cref{compact-match}, to prove
that $\mm$ is pointlike it suffices to find $x\in U$ with $\mm\in P(x)$.
We keep track of several tuples at once. A pair
$a=(s,E)\in X=M\times\powset(N)$ asks for a common witness $x$ with
\[
                   \alpha x=s,\qquad E\subseteq P(x).
\]
These requests multiply. If $x$ and $y$ witness $(s,E)$ and $(t,F)$,
then $xy$ witnesses $(st,EF)$ by \cref{tuples}.

To use \cref{insert} at level $h$, we also need comparisons at
level $h-1$. Applying the same argument again leads to comparisons at
level $h-2$, and so on. We record them by a tree. A node carries a
pair $(s,E)$, and an edge of grade $i$ from a parent to a child asks
that their witnesses $x,y$ satisfy $x\pp_i y$. The important point
is that the \emph{same} $x$ must work for all the children.

Already for $h=2$ we can see which way the edge must go. To insert
$y$ between two copies of $e=x^\omega$, we used $\delta y=\delta x$
in \cref{one-sound}. To obtain $e\pp_2 eye$ by \cref{insert} we
now need $y\pp_1 x$. Thus the new node for $y$ must have a
grade-one child carrying the old request for $x$.

\subsection{Trees, rows and regularity}

A tree over a finite alphabet $\Gamma$ consists of a root letter
in $\Gamma$ and one ordered
list of children for each grade $1,\ldots,p$. All trees are finite
and any list may be empty. Write $f=(f_1,\ldots,f_p)$ for the
\emph{forest} of child lists and $(a,f)$ for the tree with root
letter $a$ and forest $f$.

A tree language is \emph{regular} if a bottom-up machine with
finitely many tree and list states recognizes it. Read each list of
children from right to left, starting in a fixed empty-list state.
Prepending a child updates the list state using the child's tree state.
The root letter and the $p$ resulting list states determine the tree
state. A tree is accepted if its root state is accepting.

For each intermediate grade $2\le j\le p$ we add two integers to
the node label. They will allow us to compare the cost of a request
with the costs of the requests used to justify it. Fix $B\in\Nat$.
A \emph{concrete} tree has letters of the form
\[
  (a,\nu),\qquad a=(s,E)\in X,\qquad
  \nu=\bigl((r_j,c_j)\bigr)_{2\le j\le p},\quad
  0\le r_j,c_j\le B .
\]
We call $a$ the value, $r_j$ the cap and $c_j$ the counter.
Write $\nu\le\nu'$ for componentwise comparison and
$\nu\equiv_{>j}\nu'$ for equality at all grades strictly above $j$.
Each node has the full array, which is empty for $h=2$.
There is no restriction on the sequence of grades along a path
or on the arrays at adjacent nodes.

\begin{definition}[Row and table]\label{row}
A \emph{row} $R$ consists of a head $(a,\nu)$ and regular languages
$K_1,\ldots,K_p$ of concrete trees. A forest $f$ is allowed by $R$
if every tree in $f_i$ belongs to $K_i$ for each $i$. The language
$\lang R$ consists of the trees with that head and any allowed forest.
A \emph{table} $T$ is a finite list of rows. We put
\[
                   \WW=\bigcup_{R\text{ in }T}\lang R .
\]
\end{definition}

Thus a row may describe infinitely many trees. In particular,
if $v,w\in K_i$, we can request both by taking $f_i=[v,w]$.

Given a ternary relation on letters, write $z\in xy$ if the relation
allows output $z$ on inputs $x,y$. This defines a \emph{synchronized
product} of trees of identical shape, including all list lengths and
positions. The two input letters and the output letter must satisfy
the relation at each position.
The product of languages consists of all such outputs over all input
pairs. If the letter product is associative as a multivalued operation,
so is the language product, since we can choose intermediate letters
independently at each position. For concrete letters the only products
are
\[
                 (a,\nu)(b,\nu)=(ab,\nu).
\]
We say that a language $K$ \emph{splits} if
\begin{equation}\label{split}
                           K\subseteq K^2 .
\end{equation}
By splitting one factor at a time we get $K\subseteq K^n$ for every
$n\ge1$. We do not require the reverse inclusion.

\begin{definition}[Passing table]\label{passing-table}
A table is \emph{valid} if each row follows by one of the seven rules
below. A premise must be an earlier row. A query may use all of
$\WW$, including the current row and later ones. All auxiliary tree
languages in the rules must be regular. A valid table \emph{passes}
for $\mm$ if some row has $\mm\in E$. A certificate for $\mm$ consists
of a bound $B$ and a passing table.
\end{definition}

\subsection{The four direct rules}

Write $R$ for a premise, $R'$ for the conclusion, and use primes
for the data of $R'$. The first four rules require no queries.
\begin{enumerate}[label=\textup{D\arabic*.}]
\item \emph{Diagonal.}
With no premise choose any $s\in M$ and set $a'=\fat s$.
Every node of every tree in any $K'_i$ must have value $\fat s$.
The arrays are arbitrary.
\item \emph{Product.}
Given two premises with data $(a,\nu,(K_i)_i)$ and $(b,\mu,(L_i)_i)$,
require $a'=ab$, $\nu'=\nu=\mu$ and $K'_i\subseteq K_i L_i$ for
every $i$.
\item \emph{Shrink.}
Require $a'=a$, $\nu\le\nu'$ and $K'_i\subseteq K_i$ for every $i$.
\item \emph{Reset.}
For some $2\le j\le p$ require $a'=a$, $\nu\equiv_{>j}\nu'$
and $r_j<r'_j$. The new $c'_j$ and all lower pairs are free.
At every grade $i$, each tree in $K'_i$ must be obtained from a
tree in $K_i$ by keeping the shape and all values and weakly
increasing the arrays componentwise at every node.
\end{enumerate}
In D4 only the head can reset a counter. The separate condition
on the child trees will preserve all their witnesses.

\subsection{The grade-one rule}\label{lowrule}

Put $e=x^\omega$. If $\delta y=\delta x$, then
$e\pp_1 eye$ by \cref{insert}. To exploit this comparison we want
to factor a new child into three parts. The outer two should attach
to arbitrarily large powers of $x$, and the middle one should have
a witness $y$ with the required base value. The following rule
encodes all the necessary factorizations by finitely many inclusions.

\emph{Low.} Keep the head fixed and require $a^2=a$.
For each $i>1$ require that $K_i$ splits and $K'_i\subseteq K_i$.
To change $K_1$, choose a finite alphabet $Y$ with an associative
multivalued product $xy\subseteq Y$, possibly empty. For each $y\in Y$
choose a regular language $B_y$ of concrete trees such that
\[
                 z\in xy\quad\Longrightarrow\quad B_z\subseteq B_xB_y .
\]
Given a tree language $H$ over $Y$, we construct $\Phi(H)$ as follows.
Take a tree in $H$ all of whose edges have grade one, called the
\emph{skeleton}. At each node labeled $y$, independently choose a
\emph{block} in $B_y$ whose root has no grade-one children.
Replace the node by its block and attach the substituted children
in order at the block root. These shape conditions only concern
skeletons and blocks used in a substitution.

Recall that $a=(s,E)$. Let $D_s$ consist of the trees with value
$1_X$ at every node, together with the trees in $\WW$ whose first
root component $t$ satisfies $\beta(t)=\beta(s)$. For regular
languages $H,V$ over $Y$ require
\begin{equation}\label{lowcheck}
\begin{gathered}
 HV\subseteq H^2V,\qquad VH\subseteq VH^2,\\
 \Phi(H)\subseteq K_1,\qquad K'_1\subseteq\Phi(HVH),\qquad
 \Phi(V)\subseteq D_s .
\end{gathered}
\end{equation}
Only the last inclusion can refer to the full table.

\begin{lemma}[Arbitrarily long flanks]\label{flank-power}
For any two skeleton languages,
\begin{equation}\label{phi}
          \Phi(H_1H_2)\subseteq\Phi(H_1)\Phi(H_2).
\end{equation}
Under \eqref{lowcheck}, for each $n\ge1$ we have
\begin{equation}\label{longlow}
                  K'_1\subseteq K_1^n D_s K_1^n .
\end{equation}
\end{lemma}
\begin{proof}
A skeleton for the left side of \eqref{phi} has two factors of
the same grade-one shape. At a node with $z\in xy$, factor the
chosen block using $B_z\subseteq B_xB_y$. Both factors have empty
grade-one lists at their roots. By induction on the skeleton we
can therefore reattach the substituted children to obtain the
two required factors.

To prove \eqref{longlow}, apply $HV\subseteq H^2V$ repeatedly at the
copy of $H$ next to $V$, then do the same on the right using
$VH\subseteq VH^2$. Thus
\[
 K'_1\subseteq\Phi(HVH)\subseteq\Phi(H^nVH^n)
      \subseteq\Phi(H)^n\Phi(V)\Phi(H)^n\subseteq K_1^nD_sK_1^n,
\]
where the third inclusion follows from \eqref{phi}.
\end{proof}

\subsection{The guard and the intermediate rules}\label{midrule}

For $2\le j\le h$ we again want $x^\omega\pp_j x^\omega yx^\omega$.
This time \cref{insert} asks for $y\pp_g x$, where $g=j-1$.
To obtain this comparison we put a child, called the \emph{guard},
at grade $g$ of a new parent. The parent will supply $y$ and the
guard will supply $x$. We must still be able to attach the children
of the premise to $x$.

A \emph{guard query} specifies a premise $R$, a grade $g$, lists
$F_i$ for $i>g$ and a condition on the parent label. For
\emph{every} forest $f$ allowed by $R$, there must exist a parent
label satisfying this condition and a guard label $(a,\mu)$ with
$\mu\equiv_{>g}\nu$ such that the following tree belongs to $\WW$.
\begin{center}
\begin{tabular}{@{}lccc@{}}
\toprule
Child lists at & $i<g$ & $i=g$ & $i>g$\\
\midrule
Parent & $f_i$ & the guard alone & $F_i$\\
Guard & empty & $f_g$ & $f_i$\\
\bottomrule
\end{tabular}
\end{center}
Both labels may depend on $f$. To see why we can leave the lists
$f_i$ for $i<g$ at the parent, observe that $y\pp_g x$ implies
$x\eqv_i y$ for $i<g$. Thus a child at any such grade that
attaches to $y$ also attaches to $x$.

\emph{Mid$_j$.} Choose $2\le j\le p$ and set $g=j-1$.
Require $a'=a$, $a^2=a$ and
\[
        \nu'\equiv_{>j}\nu,\qquad r_j\le r'_j,\qquad c_j<c'_j.
\]
Lower pairs are arbitrary. Every $K_i$, including $K_j$, must
split. Require $K'_i\subseteq K_i$ for $i\ne j$. For a regular
language $H$ of concrete trees require
\begin{equation}\label{midcheck}
                         K'_j\subseteq K_j\cup K_j H K_j .
\end{equation}
For each $t\in H$ the child lists at grades $i<j$ at its root
must be empty. Use the guard query with the remaining lists of $t$
as the prescribed $F_i$, $i\ge j$. The parent must have the value
of the root of $t$ and agree with its array strictly above $j$.
Thus the parent is free to change the pair at $j$, whereas the
guard keeps the premise pair there.

\subsection{The highest rule}\label{toprule}

At $j=h$ we enlarge the set of tuples at the head. For a new
middle tuple $\yy$, \eqref{budget} asks us to realize its
coordinates separately while retaining the whole tuple at the
next smaller budget.

\emph{Top.} Require $a^2=a$, splitting of every $K_i$,
$K'_i\subseteq K_i$ for all $i$, and $\nu'=\nu$.
Choose $Y_0\subseteq N$ and put
\[
                  G=E\cup E Y_0 E,\qquad G\ne E,\qquad a'=(s,G).
\]
For every $\yy\in Y_0$ and every $n\in I$, use the guard query
with $g=p$. There are no prescribed higher lists.
The parent value must be $(y_n,Z)$ for some $Z$ containing $\yy$.
The arrays at the new parent and guard are unrestricted.

\subsection{What must be enumerated}\label{effective}

We can describe a candidate certificate by giving $B$, the rows,
their rules and premise indices, the finite relations and the
machines for all child and auxiliary languages. In particular we
include the data $H,V,B_y$ for each application of Low in the
candidate. This allows us to enumerate complete candidates without
waiting for a search for auxiliary data to terminate. The guard
query still quantifies over arbitrary forests. We show in \cref{algorithm} how to check it by finite automata.

\section{Soundness of the test}\label{soundness}

An induction on the position of a row in the table would fail as
soon as a query referred to that same row. However, to establish
membership in $P(x)$ we may work at each budget $d$ separately.
In Top a query about a new tuple at budget $d>0$ needs only budget
$d-1$ at the parent. The guard keeps budget $d$, but its label
has smaller rank by \cref{strict}. We now assign a cost to each
tree so that these two decreases together pay for the extra node.

\subsection{Realizations and cost}

Give the nodes of a concrete tree arbitrary, independent budgets
in $\Nat$. Write $\bar t$ for the concrete tree obtained from $t$
by erasing the budgets. A budgeted tree $t$ of a row $R$ is one
with $\bar t\in\lang R$. A pseudoword $x\in U$ \emph{supports}
$a=(s,E)$ at $d$ if
\[
                        \alpha x=s,\qquad E\subseteq P_d(x).
\]
We write $\operatorname{Real}(t,x)$ if $x$ supports the root value
at its budget and each grade-$i$ child $v$ \emph{attaches} to $x$,
where
\[
       \operatorname{Att}_i(x,v)
       \quad\Longleftrightarrow\quad
       \exists y\in U\quad x\pp_i y\ \text{ and }\
                               \operatorname{Real}(v,y).
\]
The caps and counters do not occur in this recursion.
For fixed budgeted trees, both conditions are closed in $x$.
Indeed, support is closed by \cref{tuples}, and attachment uses
projection along the compact space of child witnesses. Induction
on the tree gives the claim.

In a product of trees we copy each budget to the corresponding
node of both factors. By \cref{tuples} and compatibility of the
preorders with multiplication, induction on the common shape gives
\[
\begin{aligned}
 \operatorname{Real}(v,x),\ \operatorname{Real}(w,y)
     &\ \Longrightarrow\ \operatorname{Real}(vw,xy),\\
 \operatorname{Att}_i(x,v),\ \operatorname{Att}_i(y,w)
     &\ \Longrightarrow\ \operatorname{Att}_i(xy,vw).
\end{aligned}
\]
Also, if $v$ attaches to $y$ at grade $i$ and $x\pp_i y$, then
$v$ attaches to $x$ at grade $i$ by transitivity.

We compare the root budget first and the rank of the set label
second. At each intermediate grade we will compare the cost
computed at that grade first, then the cap and the
counter. Put $b=|S|+1$ for $S=\powset(N)$ and $C=B+1$. For a tree
$t$ with root value $(s,E)$, array $\nu$ and root budget $d$, put
\begin{equation}\label{weight}
\begin{aligned}
 W_h(t)&=1+bd+\rk_S(E),\\
 e_i(t)&=\max_{t\xrightarrow{i}v} A_i(v),\qquad
 A_i(t)=3^{W_{i+1}(t)}+e_i(t) &&(p\ge i\ge1),\\
 W_i(t)&=C^2 A_i(t)+Cr_i+c_i &&(p\ge i\ge2).
\end{aligned}
\end{equation}
Here $v$ ranges over the grade-$i$ children of $t$, and the empty
maximum is zero. Compute the $A_i$ of all children first, then
descend from $W_h(t)$ to $A_1(t)$ at the root. We call $A_1(t)$
the \emph{cost} of $t$. Write $\sigma_R(d,e)$ for the cost computed
with the head of $R$ and prescribed bounds $e=(e_1,\ldots,e_p)$
in place of the actual maxima.

\begin{lemma}[Cost comparisons]\label{cost-comparisons}
Passing to a synchronized factor with copied budgets or undoing
a componentwise increase of arrays throughout a tree cannot
increase any $A_i$. In the root calculation, a strict decrease
of $W_j$ for $2\le j\le h$ forces a strict decrease of $A_1$
if the bounds $e_i$ do not increase for $i<j$.
\end{lemma}
\begin{proof}
Both factors of a product in $S$ have rank at most that of the
product. The first claim follows by monotonicity of the maxima
and \eqref{weight}, starting at the leaves.

For the second claim, a decrease in $W_j$ strictly decreases
$3^{W_j}+e_{j-1}=A_{j-1}$. If $j-1\ge2$, both digits in $W_{j-1}$
are less than $C$. Thus comparing $W_{j-1}$ amounts to comparing
$(A_{j-1},r_{j-1},c_{j-1})$ lexicographically. No change of the
two digits can offset the drop in $A_{j-1}$. Continue down to
grade one.
\end{proof}

\subsection{A single pseudoword for all bounded requests}

When we factor a child, we may obtain several different trees
from one child language $K_i$. We want the witness for the premise
to work for all these factors. Fix $R,d,e$. A \emph{request} is a
pair $(i,v)$ with $\bar v\in K_i$ and $A_i(v)\le e_i$. A forest
fits the bounds if each of its entries is such a request. Put
\[
 \mathcal S_R(d,e)=
 \{x\in U:\alpha x=s,\ E\subseteq P_d(x),\
      \operatorname{Att}_i(x,v)\text{ for every request }(i,v)\}.
\]
Different budget assignments on the same concrete tree can give
different requests.

\begin{lemma}[Common support]\label{common-stock}
The set $\mathcal S_R(d,e)$ is closed. It is nonempty if every
budgeted tree of $R$ of cost at most $\sigma_R(d,e)$ has a
realization. If $a^2=a$ and all $K_i$ split, then
$\mathcal S_R(d,e)$ is closed under multiplication and
$x\mapsto x^\omega$.
\end{lemma}
\begin{proof}
All conditions on $x$ are closed. To prove nonemptiness, put
any finite family of requests into the child lists of a single
tree of $R$ with root budget $d$. Its cost is at most
$\sigma_R(d,e)$. A realization supplies a common witness for
this finite family, so compactness gives one for all requests.

For $x,y\in\mathcal S_R(d,e)$, idempotence gives root support at
$xy$. Split each requested tree into two factors in its child
language and copy its budgets. By \cref{cost-comparisons} both
factors are still requests. Attach them to $x$ and $y$, respectively,
and multiply. Thus $xy\in\mathcal S_R(d,e)$. Taking the limit
of factorial powers gives the last assertion.
\end{proof}

\subsection{The cost of a guard}

Fix a conclusion $R'$ of Mid$_j$ or Top, writing $j=h$ for Top.
Put $g=j-1$ and $q=\sigma_{R'}(d,e)$. In both cases the guard
gets budget $d$. We need a strict cost bound that holds for
\emph{every} forest fitting $R,e$.

\begin{lemma}[Cost of a guarded query]\label{query-cost}
Supply any budgeted forest fitting $R,e$ and apply the query to
its erasure. In Mid$_j$ take a budgeted $t$ with $\bar t\in H$
and $A_j(t)\le e_j$. Copy its root budget to the new parent and
retain the budgets on its prescribed children. In Top assume $d>0$
and put budget $d-1$ on the parent. For every permitted choice of
the two labels, the query tree has cost strictly less than $q$.
\end{lemma}
\begin{proof}
Write $u$ for the query tree and $v$ for its guard subtree.
Let $w$ be the value of $W_j$ in the calculation of $q$.
We first show that
\[
                        W_j(u)<w,\qquad W_j(v)<w .
\]

In Mid$_j$, the parent has the same value, budget, pairs above
$j$ and lists at grades at least $j$ as the root of $t$. Hence
$A_j(u)=A_j(t)\le e_j$. This is strictly less than the $A_j$ in
the calculation of $q$, so $W_j(u)$ drops regardless of the two
new digits. At the guard, the bounds on the forest give no larger
$A_j$ than in the calculation of $q$. The pair at $j$ is the
premise pair. Its cap is at most $r'_j$ and its counter is
strictly less than $c'_j$. Thus $W_j(v)$ drops as well.

In Top the parent's smaller budget forces a drop in $W_h$, as
every rank is less than $b$. At the guard, $E^2=E$ gives
$EG=GE=G$ and $E\subsetneq G$. Thus $\rk_S(E)<\rk_S(G)$
by \cref{strict}.

The guard is the only child of the parent at grade $g$.
Its own grade-$g$ children satisfy the bound $e_g$. Therefore
\begin{equation}\label{two}
 \begin{aligned}
 A_g(u)&=3^{W_j(u)}+A_g(v)\\
       &\le 3^{w-1}+\bigl(3^{w-1}+e_g\bigr)<3^w+e_g .
 \end{aligned}
\end{equation}
This is why we use base three. Two terms of size $3^{w-1}$
are strictly smaller than the single term they replace.
If $g=1$ we are done. Otherwise the decrease passes to $W_g$
and then to $A_1$ by \cref{cost-comparisons}, since the lower
lists come from the supplied forest.
\end{proof}

\begin{lemma}[Simultaneous guard]\label{shared-guard}
Suppose every budgeted tree of cost below $q$ whose erasure belongs
to $\WW$ has a realization. Fix one query as in \cref{query-cost},
with a particular budgeted $t$ in Mid$_j$ or a particular
$(\yy,n)\in Y_0\times I$ in Top. Let $Q$ be a closed condition on the
parent witness implied, for every allowed parent label, by support
at the prescribed budget and attachment of the prescribed higher
lists. Then there exist
\[
           x\in\mathcal S_R(d,e),\qquad y\pp_g x
           \qquad\text{with}\qquad Q(y).
\]
\end{lemma}
\begin{proof}
Keep $Q$, the parent budget and the higher lists fixed. Put any
finite family of requests for $R$ into a forest and supply it to
the query. By \cref{query-cost}, the resulting tree has a realization
with parent witness $y$ and guard witness $x$. Then $x$ supports
$a$ at $d$, $Q(y)$ holds and $y\pp_g x$. The requests at grades
$i\ge g$ attach directly to $x$. Those at $i<g$ attach to $y$,
hence also to $x$ since $x\eqv_i y$.

The choices of labels may vary with the forest. The condition
$\exists y\,(y\pp_g x\ \land\ Q(y))$ on $x$ is fixed and is closed
by compact projection. Include it among the closed conditions
in the proof of \cref{common-stock}. The finite intersection
property just proved gives the desired $x$.
\end{proof}

\Cref{shared-guard} gives a possibly different $x$ for each query.
We now combine finitely many of them. Write
$\mathcal S=\mathcal S_R(d,e)$.

\begin{lemma}[Combining insertions]\label{combine-splices}
Fix $2\le j\le h$. Suppose $a^2=a$, every $K_i$ splits and
$\mathcal S$ is nonempty. For each predicate $Q_b$ in a finite list
suppose there are $x_b\in\mathcal S$ and $y_b\pp_{j-1}x_b$
with $Q_b(y_b)$. There exists one $u\in\mathcal S$ such that for
every $b$ there are $L,R_0\in\mathcal S$ and $y$ satisfying
\[
                            u\pp_j L y R_0,\qquad Q_b(y).
\]
\end{lemma}
\begin{proof}
For the empty list take any $u\in\mathcal S$. Otherwise let the
list have length $m$ and put $z_b=x_b^\omega$. By \cref{insert},
$z_b\pp_j z_by_bz_b$. Hence for each $b$ we have
\[
 u:=z_1\cdots z_m
 \ \pp_j\ \underbrace{z_1\cdots z_b}_{L}\,y_b\,
               \underbrace{z_b\cdots z_m}_{R_0}.
\]
Both products flanking $y_b$ contain $z_b$, even at an endpoint.
Thus $L,R_0$ and $u$ belong to $\mathcal S$ by \cref{common-stock}.
\end{proof}

\subsection{Induction over costs and rows}

\begin{prop}[Soundness at every budget]\label{sound}
In every valid table, each tree of every listed row has a realization
for every assignment of budgets to its nodes.
\end{prop}
\begin{proof}
We induct lexicographically on the cost and the position of the row.
Fix a budgeted tree $t$ of row $R'$ with root budget $d$ and
$e_i=e_i(t)$. Its cost is $q=\sigma_{R'}(d,e)$. The induction
hypothesis applies to earlier rows at cost at most $q$ and to
\emph{all} rows at cost strictly below $q$. In particular, for
each premise $R$ we have
\[
  \sigma_R(d,e)\le q
      \quad\Longrightarrow\quad
      \mathcal S_R(d,e)\ne\varnothing
\]
by \cref{common-stock}. Regularity is not used in the induction.

\paragraph{Direct rules.}
For D1 choose $x$ with $\alpha x=s$ by surjectivity. Use $x$ at
every node. The diagonal tuple belongs to every $P_d(x)$ by
reflexivity.

For D2 both premises have cost bounds at most $q$, since the rank
of either factor is at most that of the product. Choose one common
witness for each premise. Every child of $t$ factors into two
premise children. After copying budgets both are still within the
bounds by \cref{cost-comparisons}. Attach them to the two chosen
witnesses and multiply. The product realizes the entire tree.

For D3 the premise cost bound is at most $q$ by monotonicity,
and all children are already among its requests. For D4 the
premise calculation agrees through $A_j$ and has strictly smaller
$r_j$, hence smaller $W_j$ and smaller cost bound. Replace each
child by its predecessor, copying budgets. Its cost cannot increase,
and the realization is unchanged when we restore the arrays.

\paragraph{Low.}
The premise has cost bound $q$. Fix $x\in\mathcal S_R(d,e)$.
We claim that $x^\omega$ realizes $t$. Since $a^2=a$, every
positive power of $x$ supports $a$ at $d$, hence so does $x^\omega$.
For a child $v$ at grade $i>1$, splitting gives a product of $n$
old children for every $n\ge1$. With the copied budgets each factor
is still a request. Thus $v$ attaches to $x^n$ and, by closedness,
to $x^\omega$.

For a grade-one child $v$, use \eqref{longlow} for any $n\ge1$.
Both outer products attach to $x^n$. The middle factor has cost
at most $A_1(v)\le e_1<q$. If its value is everywhere $1_X$,
realize it by the identity. Otherwise its erasure belongs to
$\WW$ and the induction hypothesis realizes it at some $y$ with
$\beta(\alpha y)=\beta(s)$. Multiplying the three attachments gives
\[
 \exists y\in U\quad
  \bigl(y=1\ \lor\ \beta(\alpha y)=\beta(s)\bigr)
   \ \land\ \operatorname{Att}_1(x^n y x^n,v).
\]
Here $y$ may depend on $n$. The admissible middle witnesses
form a closed set, a union of the identity singleton and finitely
many closed fibers. Thus the displayed condition on $x^n$ is
closed by continuity of multiplication and compact projection.
Taking $n$ through the factorials gives a witness $y$ with $x^\omega$
in place of $x^n$. If $y=1$, use idempotence. Otherwise
$\delta y=\beta(s)=\delta x$, so \cref{insert} gives
$x^\omega\pp_1 x^\omega yx^\omega$. In either case $v$ attaches
to the same $x^\omega$.

\paragraph{Mid$_j$.}
The premise has smaller cost bound by comparison at $W_j$.
Thus $\mathcal S_R(d,e)$ is nonempty. For each grade-$j$ child
$v$ with $\bar v\notin K_j$, fix a factorization from \eqref{midcheck}
with copied budgets,
\[
 v=\ell_v t_v r_v,\qquad
 \bar\ell_v,\bar r_v\in K_j,\qquad \bar t_v\in H .
\]
All three costs at $j$ are at most $e_j$, so the outer factors are
requests for $R$. Apply \cref{shared-guard} to $t_v$ with the closed
condition $Q_v(y)=\operatorname{Real}(t_v,y)$. Indeed the parent
has the value and budget of the root of $t_v$ and keeps every one
of its children, since $t_v$ has no root children at grades below
$j$. Discarding the guard and the other added lists gives the
required realization.

By \cref{combine-splices} there is one $u\in\mathcal S_R(d,e)$ that
works for this finite list. For each listed $v$, take the comparison
$u\pp_j L y R_0$ with $Q_v(y)$. Attach $\ell_v$ to $L$ and $r_v$
to $R_0$. The middle $t_v$ attaches to $y$ by reflexivity.
Multiply and use transitivity to attach $v$ to $u$. Every remaining
child already attaches to $u$ by the premise bounds and the
inclusions for the other grades. The unchanged value at the head
is supported at $u$.

\paragraph{Top.}
The rank increase from $E$ to $G$ again gives a smaller premise
cost bound. Take any $u\in\mathcal S_R(d,e)$ if $d=0$, since
$P_0(u)=N$. For $d>0$ the guard query for $(\yy,n)\in Y_0\times I$
imposes the closed condition
\[
                        \alpha z=y_n,\qquad \yy\in P_{d-1}(z)
\]
on the parent witness $z$. Both requirements hold because the
parent with value $(y_n,Z)$ has budget $d-1$ and $\yy\in Z$.
Apply \cref{shared-guard,combine-splices} with $j=h$. We obtain
one $u\in\mathcal S_R(d,e)$ with comparisons $u\pp_h LzR_0$ for
all pairs, each with its own $L,R_0\in\mathcal S_R(d,e)$ and $z$.

It remains to show that $EY_0E\subseteq P_d(u)$. Fix $\yy\in Y_0$,
$\mathbf l,\rr\in E$ and $n\in I$. Take the comparison for
$(\yy,n)$. Since $E\subseteq P_d(L)\cap P_d(R_0)$,
\eqref{budget} yields
\[
\begin{array}{lll}
 L\pp_h L', & \alpha L'=l_n, & \mathbf l\in P_{d-1}(L'),\\
 R_0\pp_h R_1, & \alpha R_1=r_n, & \rr\in P_{d-1}(R_1).
\end{array}
\]
Multiplying and using \cref{tuples}, we get
\[
 u\pp_h LzR_0\pp_h L'zR_1,\qquad
 \alpha(L'zR_1)=l_n y_n r_n,\qquad
 \mathbf l\yy\rr\in P_{d-1}(L'zR_1).
\]
This realizes coordinate $n$ while retaining the entire tuple.
As $n$ was arbitrary, \eqref{budget} gives $\mathbf l\yy\rr\in P_d(u)$.
Thus $u$ supports $(s,G)$ at $d$. It also serves all the retained
children, completing the induction.
\end{proof}

\begin{cor}[From a table to ordinary words]\label{pass-sound}
If a table passes for $\mm$, then $\mm$ is pointlike for $\BB_h$.
\end{cor}
\begin{proof}
Choose the row with $\mm\in E$ and use its one-node tree.
For each $d$, the set $\{x\in U:\alpha x=s,\ E\subseteq P_d(x)\}$
is nonempty by \cref{sound}. These closed sets decrease with $d$.
A pseudoword $x$ in their compact intersection has $\alpha x=s$
and $E\subseteq P(x)$ by \cref{tuples}. Hence $\mm\in P(x)$,
and \cref{compact-match} gives ordinary witnesses for each finite
family of tests.
\end{proof}

\section{Generation over closed products}\label{full-generation}

For a finite word $w$ we have $P(w)=\{\Delta(\alpha w)\}$. Thus
multiplying the pairs $(a,P(a))$ for letters $a\in A$ gives
$(w,P(w))$ for every finite word $w$. What do we obtain by taking
limits? Since $\alpha$ is continuous with finite range, the closure
of these products is precisely
\[
             \{(u,\{\Delta(\alpha u)\}):u\in U\}.
\]
Yet $P(u)$ may contain a tuple with distinct entries. To recover the
missing tuples we will allow the operation
$E\mapsto E\cup EYE$ at an idempotent, as in \eqref{high-gen}.
We will prove \cref{top-exact} by showing that these enlargements
suffice.

The same problem will arise in \cref{joint} when we project a downset of diagrams onto
finitely many shapes. We therefore prove a general result,
\cref{full}, in which the first coordinate may also record previously
chosen diagram coordinates. This will allow us to recover the full
value of one projection while fixing all earlier choices.

\subsection{Two forms of finite compression}\label{compression}

For a subset $D$ of a monoid write $D^*$ for the set of all finite
products, including the unit. To control the closure of $D^*$,
we will reduce to products whose factors all have the same idempotent
image in a finite monoid. This use of an idempotent color is familiar
from Simon's factorization forest theorem~\cite{Simon}. We give the
iteration argument needed here.

\begin{lemma}[Iteration at one idempotent color]\label{iterate}
Let $\theta:C\to T_0$ be a monoid morphism with $T_0$ finite.
We call $\theta(x)$ the \emph{color} of $x$.
Let a property of subsets of $C$ be inherited by subsets, hold for
$\{1\}$, and be preserved by binary union and setwise product.
Suppose it passes from $D$ to $D^*$ whenever $\theta$ is constant
on $D$ with an idempotent value. Then it passes from $D$ to $D^*$
without any condition on its colors.
\end{lemma}
\begin{proof}
Take $A_0\subseteq T\subseteq T_0$ with $T$ closed under multiplication
and $\theta(D)\subseteq A_0$. Induct lexicographically on
$(|T|,|A_0|)$. We may assume $D\ne\varnothing$ since
$\varnothing^*=\{1\}$.

Suppose first that $J=\{a\}\cup aT$ is a proper subset of $T$
for some $a\in A_0$. Write $V=D\cap\theta^{-1}(a)$ and
$U_0=D\setminus V$. Cutting before every occurrence of color $a$ gives
\[
                        D^*=U_0^*(VU_0^*)^* .
\]
By induction on $|A_0|$ the property holds for $U_0^*$ and hence for
$VU_0^*$. All colors of this last set lie in $J$, which is closed
under multiplication. Thus induction on $|T|$ gives the property for
$(VU_0^*)^*$ as well.

Suppose now that $\{a\}\cup aT=T$ for all $a\in A_0$. If $aT\ne T$
for some $a$, then $A_0=\{a\}$. Indeed a distinct $b\in A_0$ would
give $b=au$ and $a=bv$ with $u,v\in T$, whence $a=a(uv)\in aT$,
a contradiction. The color of $DD$ is $a^2\in aT$. Apply induction
to $DD$ with the smaller set $aT$ and use
$D^*=(DD)^*\cup D(DD)^*$.

It remains to consider the case where left multiplication by each
generator color permutes $T$. On $T_0$ draw an edge
$s\to s\theta(x)$ labeled by $x$ for every $x\in D$. Write
$L_{st}(R)$ for the products of edge labels along nonempty paths
from $s$ to $t$ with all intermediate vertices in $R$. We prove the
property for these sets whenever every $p\in R$ acts injectively on
$T$ by left multiplication.

For $R=\varnothing$ we have $L_{st}(R)\subseteq D$. To admit one more
vertex $p$ acting injectively on $T$, cut a path at its successive
intermediate visits to $p$.
This gives
\[
 L_{st}(R\cup\{p\})=L_{st}(R)\cup
       L_{sp}(R)L_{pp}(R)^*L_{pt}(R).
\]
Each loop color $c$ lies in $T$ and satisfies $pc=p$. By injectivity
all loop colors coincide, and $pc^2=pc$ gives $c^2=c$. Thus the
hypothesis applies to $L_{pp}(R)$ if it is nonempty. If it is empty,
its star is $\{1\}$. This proves the induction on $|R|$.

On paths starting at $1$, every intermediate vertex acts injectively
on $T$ by composition. Take the union over endpoints and include
the empty product to obtain $D^*$.
\end{proof}

We will use two consequences. For the first, let $\gamma:D_0\to B$ be
a coloring of a possibly infinite alphabet by a finite monoid $B$. There is $n$ such that every word of length greater than $n$
contains a nonempty factor of length at most $n$ with idempotent
color product. Apply \cref{iterate} in the free monoid to the property
of admitting such a bound. Take the sum of the two bounds for either
a union or a product. In an iteration of a family of common idempotent color,
the first nonempty constituent is itself a short witness if it does
not already contain one. The one-letter family has bound one.

Place~\cite[Lemma~6.2]{Place} puts a product on each side of a middle
factor and requires the two products to have the same idempotent rating.
Here we separate the choice of the two short factors from the
property of their common label. This allows us to use the same
argument with the weaker identities of \cref{blocks}.

\begin{lemma}[Compression by short factors]\label{compress}
Let letters have values in a monoid $C$ and labels in a monoid $B$.
Multiply both in word order, using the respective units for the
empty word.
Suppose every word longer than $n$ contains a nonempty factor of length
at most $n$ whose label product lies in a fixed finite set $J$.
Write $V$ for all word values, $V_n$ for those of length at most $n$,
and $D_f$ for the values of nonempty words of length at most $n$ and
label product $f$. A property of sets inherited by subsets, binary
unions and products holds for $V$ if it holds for $V_n$ and all
$D_fVD_f$ with $f\in J$.
\end{lemma}
\begin{proof}
For $J'\subseteq J$, let $V(J')$ consist of the values of words
in which every nonempty factor of length at most $n$ with label
in $J$ has label in $J'$. We have $V(\varnothing)\subseteq V_n$.
For $f\in J'\subseteq J$, set $W=V(J'\setminus\{f\})$. Then
\[
            V(J')\subseteq W\cup W(V_n\cup D_fVD_f)W .
\]
Indeed, if a short factor labeled $f$ occurs, choose one starting as
early as possible. The prefix before it contains no such factor.
If the remaining suffix contains one, choose one ending as late as
possible in that suffix. The two selected factors are disjoint,
and the suffix following the second also avoids $f$. The interval
from the first through the second has value in $D_fVD_f$. If there
is no second factor, the first alone has value in $V_n$. Induction
on $|J'|$ now gives the property for $V(J)=V$.
\end{proof}

For the second consequence call a set \emph{covered in} $G$ if it lies
in a single compact subset of $G$. No closedness of $G$ is assumed.

\begin{lemma}[Compact coverage]\label{covered}
Let $G$ be a submonoid of a Hausdorff topological monoid $C$ and
$\theta$ a continuous morphism to a finite discrete monoid. Suppose
$K^*$ is covered in $G$ for every compact $K\subseteq G$ of one
idempotent color. Then $D^*$ is covered in $G$ for every $D$ covered
in $G$. In particular $\cl(D^*)\subseteq G$.
\end{lemma}
\begin{proof}
Coverage is inherited by subsets and preserved by finite unions and
products. When $D$ has one idempotent color, intersect its compact
cover with that color fiber to get the required $K$. Apply
\cref{iterate} and use closedness of compact sets.
\end{proof}

At grade one the labels we multiply will be downsets in an infinite
monoid. We cannot use finiteness to get an idempotent factor. The
two inclusions in \eqref{lowcheck} suggest a weaker conclusion.
We need the extra copy of a factor to disappear only when it is
next to a fixed idempotent $V$.

\begin{lemma}[Stable blocks]\label{blocks}
Let a finite alphabet have values in an ordered monoid with monotone
product and well-founded strict order. Suppose each value is at most
$V$ and $V^2=V$. Some length $n$ suffices for every word of length $n$
to contain a nonempty factor with product $H$ such that
\[
                        HV=H^2V,\qquad VH=VH^2 .
\]
\end{lemma}
\begin{proof}
If this fails, the words avoiding such factors form a factorial language
with words of every length. Here factorial means closed under taking
contiguous factors. Take a minimal such sublanguage by the chain
intersection argument. At each length a descending chain of nonempty
subsets of a finite set has nonempty intersection. In the minimal
language each word $u$ occurs in all sufficiently long words, since
otherwise the words avoiding $u$ would give a proper such sublanguage.
In particular $uwu$ occurs for some $w$, using two disjoint long
blocks.

Write $K_u$ for the value of $u$. Among nonempty words in this language
choose $u$ with minimal $K_uV$ in the partial order. Among nonempty $v$
such that $vu$ occurs choose one with minimal $VK_v$.
Such a $v$ exists by repetition of $u$. Every nonempty word has
value at most $V$ since $V^2=V$. If $us$ occurs and $s$ is nonempty,
then $K_{us}V\le K_uV^2=K_uV$, so equality holds by minimality.
Similarly $VK_{sv}=VK_v$ whenever $svu$ occurs.

Repeat $vu$ to obtain $vu m vu$ in the language and set $w=umv$.
Both $w$ and $wu$ start with $u$, and both $w$ and $vw$ end with
$v$ followed in this occurrence by $u$. Hence
\[
 \begin{aligned}
 K_w^2V&=K_w(K_uV)=K_{wu}V=K_uV=K_wV,\\
 VK_w^2&=(VK_v)K_w=VK_{vw}=VK_v=VK_w.
 \end{aligned}
\]
Thus $H=K_w$ satisfies both identities, although we have made no
assumption that $ww$ occurs. This contradicts the choice of the language.
\end{proof}

\subsection{Propagation through a compactly generated submonoid}\label{sandwich}

Let $C$ be a compact Hausdorff topological monoid whose points are
separated by continuous morphisms to finite discrete monoids. We call
these morphisms \emph{finite tests} on $C$. They can be combined by
taking products. A test $\eta$ \emph{refines} $\lambda$ if equal
$\eta$-colors imply equal $\lambda$-colors. Disjoint compact sets can
be separated by one finite test. Indeed their product is covered by
the open sets $\{(x,y):\lambda(x)\ne\lambda(y)\}$ as $\lambda$
ranges over the tests. Take a finite subcover and combine its
tests.

Let $B$ be a finite monoid with a join $\vee$ distributing through
multiplication on either side, in the sense that products preserve
binary joins in each argument. Let $q:C\to B$ be multiplicative,
without requiring $q(1)=1_B$. Say it has \emph{closed values} if
$\{x:f\le q(x)\}$ is closed for every $f\in B$. Then for each $x$,
the set $\{z:q(z)\not\le q(x)\}$ is closed as a finite union of such
sets. Some clopen neighborhood of $x$ therefore has all values at
most $q(x)$.

\begin{lemma}[Closure under products with a common color]\label{sand}
Assume $q$ has closed values. Let $G\subseteq D$ be submonoids of $C$
with $D$ closed, and let $\eta$ be a finite test. Assume the following
implication for $w\in D$, $x\in G$, $m\in C$,
\begin{equation}\label{sand-condition}
 \left.
 \begin{gathered}
   \eta(w)=\eta(x)=\eta(m)=b,\quad b^2=b,\\
   f=q(x),\quad f^2=f,\quad q(w)\le f q(m) f
 \end{gathered}
 \right\}\quad\Longrightarrow\quad w\in G .
\end{equation}
Then $\cl(K^*)\subseteq G$ for every compact $K\subseteq G$.
\end{lemma}
\begin{proof}
By \cref{covered} it suffices to cover $K^*$ in $G$ when
$\eta(K)=\{b\}$ with $b^2=b$. We would like to label each $z\in K$
by $q(z)$ and use \cref{compress}. But $q$ need not be continuous,
so the resulting alphabet of pairs need not be compact.

Instead choose $x_1,\ldots,x_s\in K$ and clopen neighborhoods $O_i$
of $x_i$ covering $K$ such that $q(z)\le q(x_i)$ on $O_i$. Take as
our alphabet the compact set
\[
             \bigcup_{i=1}^s (K\cap O_i)\times\{q(x_i)\}.
\]
The two facts we need about a pair $(z,d)$ are that $q(z)\le d$
and that the label $d$ is attained at a point of $K$.

Apply \cref{compress} to the pairs, taking their points as values and
the second components as labels. By the short idempotent factor
property we may use the idempotents of $B$ for $J$. Bounded products
are compact subsets of $G$. For each $f\in J$ the set $D_f$ of short
end products is compact as well, since fixing the label of a bounded
product imposes a closed condition before projection. Each $z\in D_f$
has $\eta(z)=b$ and $q(z)\le f$. If $D_f\ne\varnothing$, multiplying
one sequence of centers gives $x\in G$ with $\eta(x)=b$ and $q(x)=f$.
To cover the remaining products, we claim that
\[
 D_f K^* D_f\subseteq
 D_f\bigl(\{1\}\cup (D\cap\eta^{-1}(b))\bigr)D_f\subseteq G.
\]
The first inclusion holds since every nonempty product of elements
of $K$ has color $b$. For the second, let $z,z'\in D_f$. If
$m\in D\cap\eta^{-1}(b)$, then $w=zmz'$ lies in $D$, has color $b$
and satisfies $q(w)\le f q(m)f$. Apply \eqref{sand-condition} with
the $x$ just constructed. For $w=zz'$ use $m=x$ in the same implication,
since $q(w)\le f^2=f^3$. The middle set in the display is compact.
This proves coverage.
\end{proof}

\subsection{The projection lemma}\label{projection}

Consider a submonoid $V\subseteq C\times B$ with closed fibers
$V_f=\{x:(x,f)\in V\}$. In applications the elements of $V$ are
values obtained so far. We assume
\begin{align}
 (x,f)\in V&\quad\Longrightarrow\quad f\le q(x),
       \qquad (1,q(1))\in V,\label{small}\\
 (e,f)\in V,\quad e^2=e,\ f^2=f
   &\quad\Longrightarrow\quad (e,f\vee f q(e) f)\in V .\label{enlarge}
\end{align}
To use \eqref{enlarge} we need $e^2=e$ in $C$, whereas finite
compression only gives an idempotent color. We may, however, replace
a point by another point of the same color. The next lemma shows how
to do this while incorporating the value of a second point $m$.

\begin{lemma}[Transfer to an idempotent]\label{pump}
Assume \eqref{small}--\eqref{enlarge} and closed values for $q$.
Every finite test $\lambda$ has a refinement $\eta$ with the
following property. If $(x,f)\in V$, $f^2=f$,
$\lambda(x)^2=\lambda(x)$ and $\eta(x)=\eta(m)$, there are $v,F$
such that
\[
 (v,F)\in V,\quad\lambda(v)=\lambda(x),\quad
                    f\vee f q(m) f\le F .
\]
\end{lemma}
\begin{proof}
For each color $a$ and each $f,d\in B$ take the compact sets
$V_f\cap\lambda^{-1}(a)$ and $\{z:d\le q(z)\}$.
Combine $\lambda$ with tests separating all disjoint pairs on this finite
list. For $a=\lambda(x)$ and $d=q(m)$ the two $\eta$-images meet,
so the sets intersect at a point $z$.
Put $g=f\vee f q(m)f$. The compact set
\[
           V_f\cap\lambda^{-1}(a)\cap\{y:g\le q(y)\}
\]
contains $z^3$ since $q(z)$ dominates both $f$ and $q(m)$.
It is multiplicatively closed since $g=gf\le gg$.
A nonempty compact subsemigroup contains an idempotent $e$.
Here one can see this directly by taking the factorial limit of
powers of $z^3$. Apply \eqref{enlarge} with $v=e$ and
$F=f\vee f q(e)f$. Then $g=fgf\le f q(e)f\le F$.
\end{proof}

\begin{theorem}[Full projected values]\label{full}
Under the hypotheses of \cref{pump}, let $K\subseteq C$ be compact.
If $(x,q(x))\in V$ for every $x\in K$, the same is true for every
$x\in\cl(K^*)$.
\end{theorem}
\begin{proof}
Write $D=\cl(K^*)$. Induct on the rank of the target $T=q(u)$ for
$u\in D$. Suppose $(u,T)\notin V$. Choose a finite test $\lambda$
separating $u$ from the compact set
$V_T\cup\{z:q(z)\not\le T\}$. In particular
\begin{equation}\label{outerbound}
       \lambda(z)=\lambda(u)\quad\Longrightarrow\quad
                            q(z)\le T\quad\text{and}\quad(z,T)\notin V .
\end{equation}
Take $\eta$ as in \cref{pump}. We need a pair of color
$\lambda(u)$ with second coordinate $T$. When replacing a factor $w$
of a product, it suffices to preserve its contribution to $T$ in
the given context. We therefore call $w\in D$ \emph{replaceable} if, for
every $l,r\in C$ and $L,R\in B$ satisfying
\begin{equation}\label{context}
 L\le q(l),\quad R\le q(r),\quad \lambda(lwr)=\lambda(u),\quad Lq(w)R=T,
\end{equation}
there is $(v,F)\in V$ with $\lambda(v)=\lambda(w)$ and $LFR=T$.
The upper bound is automatic. For every $v$ of color $\lambda(w)$
and $F\le q(v)$, we have $\lambda(lvr)=\lambda(u)$ and hence
\[
                     LFR\le q(lvr)\le T
\]
by \eqref{outerbound}. Thus we need only arrange $LFR\ge T$.

The replaceable elements form a submonoid $G$ containing $K$.
For the product $xy$ first replace $x$ in the right context
$(yr,q(y)R)$. If the result is $(v,F)$, use $(lv,LF)$ as the
left context for $y$, which is legitimate by \eqref{small}. Multiply
the two replacements. The unit and the generators have their full
values, so need no change.

We check \eqref{sand-condition}. In its notation set
$g=f\vee f q(m)f$. Since $\eta$ refines $\lambda$, the
$\lambda$-colors of $x,m,w$ coincide and are idempotent.
Fix a context as in \eqref{context}. Both $x$ and $xmx$ have
the $\lambda$-color of $w$. Applying the automatic upper bound to
these two points gives
\[
 T=Lq(w)R\le Lf q(m)fR\le
 LfR\vee Lf q(m)fR=LgR\le T.
\]
If $f=g$, this gives $Lq(x)R=T$ and we use replaceability of $x$.
Otherwise \cref{strict} and $fg=gf=g$ give
\[
                \rk_B(f)<\rk_B(g)\le\rk_B(T).
\]
Here $g$ divides $T$ because $LgR=T$. Since $x\in D$ and $q(x)=f$,
the outer induction gives $(x,f)\in V$.
By \cref{pump} a pair $(v,F)\in V$ of the required $\lambda$-color
exists with $F\ge g$. Then $T=LgR\le LFR\le T$, which proves
replaceability of $w$.

It follows from \cref{sand} that $u$ is replaceable.
Use $l=r=1$ and $L=R=q(1)$ in \eqref{context}. Multiply the resulting
pair on both sides by $(1,q(1))$. This gives a pair $(v,T)\in V$
of color $\lambda(u)$, contradicting \eqref{outerbound}.
The final multiplication is needed because $q$ need not preserve
the unit.
\end{proof}

\subsection{Proof of the generation lemma}\label{top-coordinate}

We now return to the sequence $\RR_d$ of \cref{conclusion}.
We apply \cref{full} with $C=U$, $B=S$ and $q=P$.
\begin{proof}[Proof of \cref{top-exact}]
The two inclusions hold on the diagonal. They define a closed
submonoid by \cref{tuples}, and they persist under \eqref{high-gen}
since $P(e)^2=P(e)$.
At stage $d+1$ every pair either belongs to $\RR_d$ or has set
label of rank at least $d+1$. The disjunction defines a closed
submonoid since rank cannot decrease in products. For $d=0$ every
label divides itself. For the induction step it suffices to check
a changed expansion. If its premise occurred one stage earlier,
the expansion belongs to $\RR_d$. Otherwise the premise has rank
at least $d$ and the expansion strictly increases it by \cref{strict}.
A nonempty set has only nonempty divisors. Thus its rank is at most
$d_*$, proving stabilization.

The stable stage satisfies \eqref{enlarge} with $Y=P(e)$, a nonempty
set. The unit and letters have their full values by isolation.
These letters generate $U$ as a closed monoid. Apply \cref{full},
using the product equality and closed membership of \cref{tuples}.
\end{proof}

\section{Finite representations of tree downsets}\label{completion}

We have proved that every passing table gives a pointlike tuple.
For the converse, suppose that $\mm\in P(u)$. We would like to
construct a row with head value $(\alpha u,P(u))$. By \cref{tuples},
a cut $u=vw$ gives the factorization
\[
  (\alpha u,P(u))=(\alpha v,P(v))(\alpha w,P(w)).
\]
To use the product rule we need a corresponding factorization of the
child languages. There can be infinitely many requests in such a
language, and the factors of a tree must have exactly the same shape
as the tree.

We will represent a family of trees by a finite diagram $g$. Our aim is
to show that if every tree represented by $g$ can be split between
two given downsets, then we can split $g$ itself, once for the
whole family. We first specify the order defining these downsets.

\subsection{Shapes and the structural order}

Starting from the finite monoid $X$, form types by finite tagged sums,
finite products, lists $\Lists(D)$, nonempty lists $\Lists^+(D)$ and
nonempty finite ordered rooted trees $\Trees(D)$ with node labels in
$D$. Each node of $\Trees(D)$ has a single ordered
list of children. Separate grades will be encoded by nesting these
types. The \emph{shape} of an object is obtained by
replacing every $X$-value by $1_X$. This keeps all tags, arities and
positions. Objects of the same shape are its \emph{decorations}.
They form a finite monoid by multiplication at corresponding
$X$-positions. Write $a=bc$ only for a product on one shape and
$KH$ for the set of defined products with $b\in K$, $c\in H$.

We compare two objects by the following structural preorder, even
when they have different shapes. Use equality on $X$. In a sum require
equal tags and compare the entries in that summand. In a product compare
coordinatewise. For lists put
\[
 [a_1,\ldots,a_m]\le [b_1,\ldots,b_n]
 \quad\Longleftrightarrow\quad
 \forall i\ \exists j\quad a_i\le b_j .
\]
For trees require a map from the smaller tree to the larger one
which weakly increases labels and sends each edge to a downward
path of length at least zero. We call such a map a \emph{weak descent
map}. The root may map anywhere. These comparisons may reuse positions
and ignore sibling order. Thus $[a]$ and $[a,a]$ dominate each other,
although their product is undefined.

A \emph{downset} contains every object below any of its members.
We write $\down E$ for the downset generated by a set $E$, and
$\down a$ for $\down\{a\}$.

\begin{lemma}[Finite forbidden patterns]\label{shape-wqo}
Every type $D$ above is well-quasi-ordered. For each downset $K$ of
$D$ there is a finite $F\subseteq D$ such that
$x\in K$ if and only if no $q\in F$ satisfies $q\le x$.
\end{lemma}
\begin{proof}
A sequence is bad if no earlier element is below a later one.
We must rule out infinite bad sequences. This holds for $X$ by
finiteness. In a well-quasi-order every infinite sequence has an
infinite nondecreasing subsequence, by applying the infinite Ramsey
theorem to the two possible answers to $x_i\le x_j$ for $i<j$.
Thus finite sums and products preserve the assertion, by passing to
a constant tag or taking successive subsequences for the coordinates. For lists, Higman's lemma \cite{Higman} gives a pair
even with the stronger requirement of an increasing injection of
positions.

For trees suppose that a bad sequence $(t_n)$ exists. At each step
choose a tree of least height that allows the prefix to extend to a
bad sequence. The set of immediate child trees of all $t_n$ is
well-quasi-ordered. Indeed, given a bad sequence of children, assign
each its parent index and let $q$ be the least assigned index.
After $t_0,\ldots,t_{q-1}$ append the tail of the child sequence
starting with a child of $t_q$. The result is bad, since a comparison
across the join would give a comparison with the corresponding
parent. Its entry at $q$ has smaller height, a contradiction.
Now pass to a subsequence with nondecreasing root labels. The list
result applied to the immediate children gives two trees in the
required order. Finally, if no finite subset of
$D\setminus K$ sufficed as $F$, successively choosing an excluded
object above none of the earlier choices would give a bad sequence.
\end{proof}

Write $\DD(D)$ for the downsets of $D$, including the empty set.
Their product is again a downset. Indeed,
\[
 a\le bc\quad\Longrightarrow\quad
 \exists b'\le b,\ c'\le c\quad a=b'c' .
\]
Pull the decorations of $b$ and $c$ back to the shape of $a$ along
the \emph{same} choices of positions witnessing $a\le bc$. At each
$X$-position the required equality holds because the order on $X$
is equality. The same argument shows that every object below a blank
decoration is blank, where blank means that all $X$-values are $1_X$.
Thus $\DD(D)$ is a monoid with identity the set of all blank
decorations. Associativity follows since either bracketing of three
factors requires the same common shape. Its topology is induced by the characteristic functions
in $\{0,1\}^D$. The downset condition is closed, so this space is compact
Hausdorff and has a clopen basis. Multiplication is continuous because
a fixed decoration admits only finitely many factorizations.

Let $\Lambda$ index a finite family of shapes in $D$. Write
$\operatorname{Decor}(\lambda)$ for the monoid of decorations of
the shape indexed by $\lambda$. We record the decorations present
in $K\in\DD(D)$ by the projection
\begin{equation}\label{decoration-projection}
 \pi_\Lambda(K)=
 \bigl(K\cap\operatorname{Decor}(\lambda)\bigr)_{\lambda\in\Lambda}
 \ \in\ B_\Lambda=
 \prod_{\lambda\in\Lambda}\powset(\operatorname{Decor}(\lambda)).
\end{equation}
This map to a finite discrete monoid is continuous since it tests
only finitely many positions in $\{0,1\}^D$. It preserves products
and the unit since we multiply separately on each shape.
These projections separate downsets. In particular factorial powers
converge to an idempotent and the resulting $\omega$-power is
continuous.
We always retain the full set of positions on each selected shape.

\subsection{Diagrams and their interpretations}

Consider first trees labeled by two distinct elements $a,b\in X$.
All chains labeled only by $a$ map to a single node labeled $a$.
However, to map a chain whose labels alternate between $a$ and $b$,
we must descend strictly at every step. No finite collection of
ordinary trees can receive all such chains. If we allow a node to
carry the list $[a,b]$ and choose a label on each visit, one node
suffices for every tree over $\{a,b\}$.

Accordingly we leave $X$ unchanged, commute the operation $D\mapsto
D^\sharp$ with sums, products and both list constructors, and put
\[
  \Trees(D)^\sharp=\Trees\bigl(\Lists^+(D^\sharp)\bigr).
\]
An element $g\in D^\sharp$ is a \emph{diagram}. We define its
interpretation $\Ev g\subseteq D$ by induction on the type.
For $x\in X$ put $\Ev x=\{x\}$. At a sum keep the tag, and at
a product take the product of the coordinate interpretations.
At a list we put
\[
 [x_1,\ldots,x_m]\in\Ev{[a_1,\ldots,a_n]}
 \quad\Longleftrightarrow\quad
 \forall i\ \exists j\quad x_i\in\Ev{a_j}.
\]
The list must be nonempty when the type requires this. At a tree, each
node of the diagram holds a nonempty list of \emph{slots}.
An ordinary tree maps to it by weak descent, as in the structural
order. At each image node we choose a slot whose interpretation
contains the ordinary label.
In particular, multiple visits to one node may use different slots.

Embed $a$ as $\iota_D(a)$ by inserting singleton lists at tree nodes
and recursing on labels. By the definitions,
\begin{equation}\label{iota}
                    \Ev{\iota_D(a)}=\down a .
\end{equation}
This map is injective and induces a monoid isomorphism from the
decorations of each source shape to those of the corresponding target
shape. The inserted lists have length one and all original positions
are preserved.

A nonempty set is \emph{directed} if any two of its elements have
a common upper bound in the set. This property will allow us to
choose one factorization for many requests.

\begin{lemma}[Finite representation]\label{ideals}
Every interpretation is a nonempty directed downset. Every downset
is a finite union of interpretations.
\end{lemma}
\begin{proof}
Composition of the maps proves downward closure. For lists, an upper
bound for two members of an interpretation is a list of the items
occurring in either. For trees, choose any ordinary label allowed at
the diagram root and attach the two trees below a fresh root with
that label. This works since the two trees may start anywhere.
Nonemptiness follows by the same construction, using a single node
in the tree case. Tags and products preserve these assertions.

We prove the second assertion by induction on the type. The cases
of $X$ and tagged sums are immediate. For a product with forbidden basis $F$, record
at coordinate $i$ of $x$ the set of $q\in F$ for which $q_i\le x_i$.
There are finitely many records. For each record realized in the
downset, allow every tuple whose record is componentwise included
in it. This introduces no forbidden tuple. Each such rectangle is a
product of downsets and hence a finite union of interpretations.

For lists, record which of the items occurring in the forbidden lists
are below some entry of the input. Again a subset of a permitted
record is safe. To stay within a record, all entries must belong to
the downset of items introducing no new match. Write this downset
as a finite union of interpretations by induction and list their
diagrams. The list may be empty only when empty inputs are permitted,
since each record used comes from an actual input in the downset.

For $D=\Trees(C)$ take a finite forbidden basis $F$. Let
$\mathcal U$ be the finite set of its members and all their rooted
subtrees. Define the state of $t$ by
$S(t)=\{q\in\mathcal U:q\le t\}$. States decrease by inclusion on
passing to a descendant. For each realized state $S$ let $A_S$
be the downset of labels $a\in C$ satisfying, for all $q\in\mathcal U$,
\[
  \bigl(\operatorname{label}(q)\le a
   \ \text{and every immediate child tree of }q\text{ belongs to }S\bigr)
   \ \Longrightarrow\ q\in S .
\]
Here $\operatorname{label}$ takes the root label. The root label
of $t$ belongs to $A_{S(t)}$, because the child tests can map
independently into $t$, even starting at its root.

We now encode all trees whose states are contained in $S$. Use the
induction hypothesis on $C$ to write $A_S$ as a finite union of
interpretations. Take the corresponding diagrams as the root slots
of $g_S$. At least one slot is present since $S$ is realized.
Give the root one child $g_T$ for each realized $T\subsetneq S$.
This defines $g_S$ by induction on $|S|$. We claim that
\[
                 \Ev{g_S}=\{t:S(t)\subseteq S\}.
\]
For the inclusion from right to left, map the root of $t$ to the
root of $g_{S(t)}$, which is either the root of $g_S$ or one of its
children. Follow the subtree states, staying at the current node
when the state is unchanged and descending one edge at a strict
decrease.

Conversely, suppose $t\in\Ev{g_S}$. If the map starts in a child
diagram the assertion follows by induction on $|S|$. Otherwise the
root label lies in $A_S$, and each child tree of $t$ has state
contained in $S$ by induction on the size of $t$. It remains to show
$q\in S$ for every $q\in\mathcal U$ with $q\le t$. We induct on the
size of $q$. If the map starts below the root of $t$, one of the
child states contains $q$. If it starts at the root, each child of
$q$ belongs to $\mathcal U$ and maps into $t$. The induction on
$q$ places all these children in $S$, even when the map collapses
an edge at the root. Now apply the definition of $A_S$.

The states avoiding $F$ are exactly those of trees in the desired
downset. Taking the union over these finitely many realized states
proves the claim.
\end{proof}

\subsection{Splitting diagrams on their original shapes}

Let $I$ be a directed nonempty downset and $U_t$ a finite family
of downsets. We can test all inclusions $I\subseteq U_t$ on a single
element of $I$. For each failed inclusion choose an element of
$I\setminus U_t$, and take a common upper bound $a\in I$ of the
chosen elements. If no inclusion fails take any $a\in I$. Then
\[
              a\in U_t\quad\Longleftrightarrow\quad I\subseteq U_t .
\]
In particular, if the $U_t$ cover $I$, one of them contains $I$.

To apply this observation at a tree node we must test all its slots
at the same target position. A chain through the slots might visit
several positions. Repeating the chain forces at least one traversal
to stay at one position.

\begin{lemma}[A single tree test]\label{shape-probe}
Let $g\in\Trees(\Lists^+(C^\sharp))$ and let $P$ be a finite nonempty
partially ordered set with a downset $U_t\subseteq C$ at each $t\in P$.
There exists $w\in\Ev g$ with the following property for every $p_0\in P$.
Suppose the nodes of $w$ map into $P$ weakly increasingly along
edges, with the root at or above $p_0$ and each label in the downset
at its image. Then there exists a weakly increasing map $\varphi$
from the nodes of $g$ into $P$, again starting at or above $p_0$,
such that for every node $v$ and every slot $a$ at $v$,
\begin{equation}\label{allslot}
                        \Ev a\subseteq U_{\varphi(v)} .
\end{equation}
\end{lemma}
\begin{proof}
At every slot choose the single member just described for
$I=\Ev a$. Replace the node by a chain containing the chosen labels
in slot order, repeating this entire list $|P|$ times. Attach the
converted children at the end of the chain. Collapsing each chain
to its original node shows $w\in\Ev g$. In a map to $P$, a chain
has at most $|P|-1$ strict rises. At least one full repetition
therefore maps to a single point. Use this point for the original
node. Child chains start weakly above it and the chosen labels
give \eqref{allslot}.
\end{proof}

For $K\in\DD(D)$ define its \emph{completion} by
$K^\sharp=\{g\in D^\sharp:\Ev g\subseteq K\}$.
\begin{theorem}[Same-shape splitting]\label{sharp}
Let $K,H\in\DD(D)$ and $g,d\in D^\sharp$. Then $K^\sharp$ is
a downset and
\[
   (KH)^\sharp=K^\sharp H^\sharp,\qquad
   \Ev g\subseteq\Ev d\ \Longleftrightarrow\ g\le d .
\]
If $K=\bigcup_{d\in F}\Ev d$ for finite $F$, then
$K^\sharp=\bigcup_{d\in F}\down d$.
\end{theorem}
\begin{proof}
We prove the order assertion and two factorization assertions by
induction on $D$. A product $g=bc$ gives
$\Ev g\subseteq\Ev b\Ev c$ by pulling both factors back through the
same interpretation choices, including the same slot at a tree node. In the other direction we prove
\begin{equation}\label{graphsplit}
 \Ev g\subseteq\Ev d\Ev e
 \ \Longrightarrow\ \exists b\le d,\ c\le e,\quad g=bc .
\end{equation}
For the base type use multiplication in $X$. At sums nonemptiness forces
matching tags. At products test one coordinate at a time, filling
the others by nonemptiness, then assemble the coordinatewise
splittings.

For a list $g$, apply the hypothesis to singleton ordinary lists
drawn from each item interpretation. In the one-target case that
interpretation is covered by the finitely many item interpretations
of $d$, so it lies in one of them. In the two-target case it is
covered by the products of item interpretations of $d,e$. These
products are downsets. Choose one pair covering the entire item
interpretation and use the induction hypothesis there. The choices
give the desired comparisons and a factorization at the original
list length, including length zero when allowed.

Order the nodes of the target tree $d$ by ancestry, with its root
least. At each node allow the union of the interpretations of its
slots. A weakly increasing map into this poset with allowed labels
is precisely a witness for membership in $\Ev d$.
For two targets use the product poset, with
the product of the two allowed sets at each pair. A witness into this
product is equivalent to membership in $\Ev d\Ev e$. The maps of two
factors combine at corresponding nodes. Conversely, split each label
on its own shape and project the map to obtain two trees.

Apply \cref{shape-probe} above the least element of the target
poset. Our containment hypothesis gives a map of its test tree.
For a single target, \eqref{allslot} and the one-target list argument
give comparison at every node, hence $g\le d$. The reverse implication
follows by composition. For two targets the two-target list argument
splits each node label of $g$. Using the two projections of the map
yields \eqref{graphsplit} without moving any position in $g$.

Order reflection and monotonicity now give downward closure of
$K^\sharp$ and the formula for a finite union, using directedness.
Represent $K,H$ as in \cref{ideals}. If $\Ev g\subseteq KH$, the
finitely many products of the representing interpretations cover
$\Ev g$. One product suffices by directedness, so
\eqref{graphsplit} gives $g\in K^\sharp H^\sharp$. The converse
uses the pullback assertion.
\end{proof}

Two consequences will be useful. First, finitely many shapes detect
$K^\sharp$ among its subdownsets. Use the shapes of the finite
generators above. Agreement on those shapes retains the generators
and therefore every element below them. Second, for fixed
$g$, membership $g\in K^\sharp$ is closed as a condition on $K$,
being the intersection of the tests $x\in K$ for $x\in\Ev g$.
The relation $H\subseteq K^\sharp$ is closed in $(K,H)$ for the same
reason. We use no continuity of $K\mapsto K^\sharp$.

\subsection{Changing colors}\label{colors}

A recoloring changes the tags of sums by fixed functions and recurses
in the selected branches. It acts componentwise on products, lists
and trees, leaving $X$-values fixed. Both $f:D\to E$ and its
expansion $f^\sharp:D^\sharp\to E^\sharp$ are monotone and are
monoid isomorphisms on the decorations of each given source shape
onto those of the image shape. Thus inverse
image is a continuous homomorphism on downsets. Indeed two factors
of $f(x)$ lift to the shape of $x$, and injectivity there identifies
their product with $x$. Each inverse-image membership test reads just
one coordinate. Moreover
\begin{equation}\label{recolor}
        f(\Ev g)=\Ev{f^\sharp(g)},\qquad
        (f^{-1}K)^\sharp=(f^\sharp)^{-1}(K^\sharp).
\end{equation}
For the image equality, a witness maps forward by recoloring.
Conversely lift each chosen path in the image tree by following the
same child indices in the source. Lift each chosen slot recursively,
independently on repeated visits. Lists use the same argument on
positions. The second equality follows by testing inclusion in $K$.

A predicate on $X$ holds at every $X$-position of $g$ exactly when
it holds at every $X$-position of every member of $\Ev g$.
In the reverse direction
inspect each list item by a singleton list and each tree slot by a
one-node tree, filling unused product coordinates by nonemptiness.
In particular, completion takes the set of constant decorations with
value $x$ to the corresponding set for $D^\sharp$. For $x=1_X$
this proves that $K\mapsto K^\sharp$ preserves the identity.

\subsection{Exact tests on a finite alphabet}

An \emph{exact map} from $t\in\Trees(C)$ to $g\in\Trees(\Lists^+(C))$
sends each edge of $t$ to a downward path of length at least zero
in $g$. The label of each node must equal one of the slots at its
image. The root may map anywhere. Write $g^\circ$ for the diagram obtained by
applying $\iota_C$ to each slot. Then
\[
 \Ev{g^\circ}=\down\{t:t\text{ has an exact map into }g\}.
\]
Indeed, replace each label in an interpretation by the actual slot
label, using \eqref{iota}. Conversely exact matches belong to the
interpretation, which is downward closed. Every same-shape
factorization of $g^\circ$ lifts to one of $g$ by the isomorphism
on decorations.

\begin{lemma}[Exact finite family]\label{exact-family}
Let $K$ be a downset of $\Trees(C)$ and let $Y\subseteq C$ be finite.
There is a finite family of $g\in\Trees(\Lists^+(C))$ with all slots
in $Y$ and $\Ev{g^\circ}\subseteq K$, such that every tree in $K$
with labels in $Y$ has an exact map into a member of the family.
\end{lemma}
\begin{proof}
Use a distinct tag for each element of $Y$, with the one-element
monoid as decoration. The map from these tags to $C$ is monotone,
so the inverse image of $K$ on trees is a downset. Apply
\cref{ideals} over this discrete alphabet. Its interpretations
are precisely exact matches, since tag comparison is equality.
Relabel the resulting finite family by the original letters.
Every desired ordinary tree lifts to a tagged tree and maps back
exactly. Every exact match in the relabeled family lifts by copying
the tags of the chosen slots. Its image therefore belongs to $K$,
as do all its weakenings.
\end{proof}

\section{Finite support in compact preorders}\label{support}

We can now encode a downset of trees by finitely many diagrams. We
will also need a finite set of pseudowords at which to realize the
requests in the trees. The point is to choose this set before
we know the size of the tree.

Let $U$ be a compact Hausdorff space with closed preorder $\pp$.
Write $\up x=\{z:x\pp z\}$.
Fix an arbitrary alphabet $C$. At each $x\in U$ let $\sigma(x)\subseteq C$
be the set of letters supplied at $x$. We call the supply \emph{locally dominating} when
\begin{equation}\label{LD}
 \forall x\ \exists\text{ open }O\ni x\quad
 \forall z\in O,\qquad \sigma(z)\subseteq\sigma(x).
\end{equation}
For supplies that are downsets of a well-quasi-order, closedness of
each individual membership condition suffices. Exclude the finitely
many forbidden patterns for $\sigma(x)$ on one common neighborhood.

For $F\subseteq U$ let $L_F(x)$ consist of the trees in $\Trees(C)$
whose nodes $v$ can be assigned points $x_v\in F$ satisfying
\[
 x\pp x_{\rm root},\qquad
 x_v\pp x_w\ \text{for every edge }v\to w,\qquad
 \operatorname{label}(v)\in\sigma(x_v)\ \text{for every node }v .
\]
Here $\operatorname{label}(v)$ is the letter at $v$. The starting
point $x$ need not be in $F$. Put $L(x)=L_U(x)$.

\begin{lemma}[Finite support]\label{compact-support}
If $\sigma$ is locally dominating, then for every $x$ there are
a finite $F\subseteq\up x$ and an open neighborhood $O$ of $x$
such that $L(z)\subseteq L_F(x)$ for every $z\in O$.
In particular $L$ is locally dominating.
\end{lemma}
\begin{proof}
Call $x$ good if it has this property. If some point is bad, there is
a maximal bad point $x$. Indeed, a nonempty chain of bad points has
an upper bound $v$ in its closure. Intersect the closure with the
closed upper cones of the chain points and use compactness. If $v$
were good, its witnessing neighborhood would contain a chain point
$z\pp v$. The same neighborhood and support would work at $z$,
since $\up v\subseteq\up z$. Thus the bound is bad and the maximal
element principle applies.

Cover $\up x$ by open sets of two kinds. At each point equivalent to
$x$, take a neighborhood as in \eqref{LD} and record its center.
At each strictly higher point, take its good neighborhood and
record its finite support. Take a finite subcover. Let $G$ be its
open union and let $F\subseteq\up x$ be the union of the recorded
centers and supports. The points $z$ with $\up z\subseteq G$ form
an open neighborhood of $x$. Indeed, its complement is the projection
of the compact set of pairs $(z,w)$ with $z\pp w$ and $w\notin G$.

Fix such a $z$ and a tree in $L(z)$. All its assigned points
belong to $G$. Suppose first that the root lies in a good
neighborhood centered at $y$ strictly above $x$. By the choice of
this neighborhood the entire tree can be realized on the support
recorded at $y$, hence in $F$ above $x$. Otherwise choose a covering
neighborhood centered at $y$ equivalent to $x$. By \eqref{LD} we
may assign the root to $y$. Each child tree still belongs to $L(z)$,
so by induction on tree size we can realize it in $F$ above $x$.
Every new child root lies above $y$ since $y\pp x$. This gives
$L(z)\subseteq L_F(x)$, contradicting the choice of $x$.
\end{proof}

The support may depend on $x$ but works at every height. In particular
one can impose finitely many pointwise bounds on the suppliers in $F$
and take their maximum before the tree is chosen.

\section{Joint generation at the intermediate grades}\label{joint}

We return to the setting of \cref{checker}. Thus $h\ge2$, $p=h-1$
and $U$ is the monoid of pseudowords. Recall that $N=M^I$,
$S=\powset(N)$, $X=M\times S$ and $d_*=2^{|N|}-1$.

By \cref{top-exact} we can generate the pair $(u,P(u))$ for every
pseudoword $u$. This suffices to record all tuple requests at a root.
Consider now a root with two children at grade $j$. For each child
we have a tree of requests, represented by a diagram. Even if we can
generate labels $F,F'$ at $u$ containing the respective diagrams, we still need \emph{one}
label containing both. The product $FF'$ belongs at $u^2$
and multiplies decorations on a common shape. Taking $F\cup F'$ need
not be a permitted step.

We therefore generate a single label at $u$ with a coordinate for
each grade in use. When $u=vw$, the label must split at this cut so
that all left factors are witnessed together at $v$, and likewise
at $w$. We will show that we can adjoin a new coordinate containing
\emph{all} the requests at its grade while retaining every old
coordinate. This is the content of \cref{add}.

\subsection{The types used at a grade}\label{types-used}

In the tables we construct, after following a grade-$i$ edge we
first consider the subtree obtained by following only edges of grade
$i$. At each of its nodes we must also specify what may be attached
at every higher grade $j$.
We record these attachments by lists of diagrams, together with the
cap $r_j$ and counter $c_j$ used to generate them. This suggests
defining the types in the order $p,p-1,\ldots,1$. For $r\in\Nat$
let $\nu=((r_j,c_j))_{i<j\le p}$ range over all arrays with
$0\le r_j,c_j\le r$. Each array gives one summand in the disjoint
union below. For $i=p$ there is just the empty array. Put
\begin{equation}\label{types}
 \A_i(r)=
 \coprod_{\nu}
    \left(X\times\prod_{j>i}\Lists(\gl_j(r_j))\right),
 \quad \ctree_i(r)=\Trees(\A_i(r)),
 \quad \gl_i(r)=\ctree_i(r)^\sharp .
\end{equation}
A letter of $\A_i(r)$ has the form
$\ell=(a,(\nu_j,D_j)_{j>i})$, with $a=(s,E)$ and $\nu_j=(r_j,c_j)$.
The list $D_j$ may be empty. The outer bound $r$ limits both digits
of $\nu_j$. Inside $D_j$ the bound is $r_j$. The order of the list
and repetitions in it are part of the shape.

For example, take $h=3$, so $p=2$. Then $\A_2(r)=X$ and
$\gl_2(r)=\Trees(\Lists^+(X))$. A grade-one letter consists of an
$X$-value, a pair $(r_2,c_2)$ and a list of these diagrams.
In general, $\sharp$ in \eqref{types} acts on the entire type,
including occurrences of $\gl_j(r_j)$ inside a list. We will use
the singleton embedding \eqref{iota} at these inner positions.
At grade one we need only the ordinary trees $\ctree_1(r)$.

For $s\le r$ the recoloring $\capto{s}$ takes the minimum with $s$
at every numerical position, including those in nested lists. Thus a
subtype of bound $r_j$ acquires bound $\min(r_j,s)$. The map is the
composite of single decrements. On downsets define
\begin{equation}\label{lift}
 \Lift_{s,r}F=(\capto{s})^{-1}F.
\end{equation}
These are monotone continuous monoid homomorphisms by \cref{colors}.
For $s\le t\le r$ we have $\Lift_{t,r}\Lift_{s,t}=\Lift_{s,r}$,
since taking the minimum with $t$ and then with $s$ gives the minimum
with $s$.
Write $C_i^r(t)$ for the downset of diagrams with every $X$ entry
equal to $\fat t$, on every shape.

\subsection{A stage with several coordinates}\label{joint-def}

For each grade $i$ we will define a downset $Q_i^r(u)$ of diagrams
that can be realized above $u$. We call it the \emph{true value} at
that grade. To define it, we first describe how to generate requests
jointly at grades whose true values are already known. At the first
step this set of grades is empty.

For each grade already constructed we use the following properties.
Membership of each fixed diagram in $Q_i^r(u)$ is closed in $u$, and
\[
  Q_i^r(uv)=Q_i^r(u)Q_i^r(v),\qquad C_i^r(\alpha u)\subseteq Q_i^r(u),
\]
with equality in the inclusion at every finite word $u$. Moreover,
for $s\le r$,
\begin{equation}\label{lift-Q}
                 \Lift_{s,r} Q_i^s(u)\subseteq Q_i^r(u).
\end{equation}
Thus a request whose truncation is true at the smaller bound is
itself true at the larger bound.

\begin{definition}[Joint stage]\label{joint-stage}
For a subset $J$ of the grades already constructed in $\{2,\ldots,p\}$,
a top parameter
$d\in\Nat$ and pairs $\nu_j=(r_j,c_j)\in\Nat^2$ for $j\in J$, let
\[
 \TT_J(d,\nu)\ \subseteq\
       U\times S\times\prod_{j\in J}\DD(\gl_j(r_j)).
\]
An element is denoted by $(u,E,(F_j)_{j\in J})$. Take the least
family of closed submonoids containing at every parameter the atoms
\[
   \left(a,\{\Delta(\alpha a)\},(C_j^{r_j}(\alpha a))_{j\in J}\right)
   \qquad(a\in A)
\]
and closed under the following steps. We identify a letter with its image
in $U$. An idempotence requirement applies to the \emph{entire} source
element, including the actual pseudoword. Unspecified coordinates and
parameters remain fixed.
\begin{enumerate}[label=\textup{G\arabic*.}]
\item From $d$ to $d+1$, inherit the source or, on an idempotent
source, apply \eqref{high-gen} to $E$.
\item From $c_j$ to $c_j+1$, inherit the source or, on an idempotent
source, make the change
\begin{equation}\label{gen-i}
       F_j\longmapsto F_j\cup F_j H F_j,\qquad
       H\in\DD(\gl_j(r_j)),\quad H\subseteq Q_j^{r_j}(u).
\end{equation}
\item From $(r_j,c)$ to $(r_j+1,c')$ replace $F_j$ by
$\Lift_{r_j,r_j+1}F_j$. Both counters are arbitrary.
\end{enumerate}
\end{definition}

The parameter $d$ bounds the number of G1 steps along a branch of
the construction. It is independent of
the budgets in the soundness proof. With $J=\varnothing$ we recover
$\RR_d$. At every parameter the diagonal
\[
  \left(u,\{\Delta(\alpha u)\},(C_j^{r_j}(\alpha u))_{j\in J}\right)
\]
belongs to the stage. Indeed, for finite words multiply the letter
atoms. For arbitrary $u$ use density and continuity of the diagonal
map, which factors through $\alpha$ in all but its first coordinate.

We may order $J$ arbitrarily. Permuting coordinates preserves atoms,
products, idempotence and the three steps, hence gives an isomorphism
between the resulting systems. Fix one such order. Every step has
a strictly smaller source in the lexicographic order on
\begin{equation}\label{stage}
                   (d,(r_j,c_j)_{j\in J}).
\end{equation}
In G3 the increase in $r_j$ permits an arbitrary change in $c_j$.

In particular, at each parameter we may take as generators just the
atoms and the outputs of single steps on the source stages, and form
the closed submonoid they generate. Indeed, these submonoids lie in the
corresponding stages. Applying any of G1--G3 to their elements gives
one of the indicated generators at the target. Thus this smaller
family also satisfies the definition, proving equality by minimality.

\begin{prop}[Forgetting coordinates and lifting cuts]\label{forget}
In every joint stage,
\[
       \{\Delta(\alpha u)\}\subseteq E\subseteq P(u),\qquad
                            F_j\subseteq Q_j^{r_j}(u).
\]
Dropping any list of diagram coordinates projects onto exactly the
stage with those parameters omitted. For every cut $u=vw$ the whole
label splits as a product of labels at $v,w$ in the same stage.
\end{prop}
\begin{proof}
It suffices to drop one coordinate, say the last. Induction on
\eqref{stage} gives inclusion in the smaller stage. A step on the
last coordinate leaves the projection unchanged, and any other
step remains valid. The assertion on $E$ now follows by dropping
all coordinates and applying \cref{top-exact}. The condition on
$F_j$ is closed, being the intersection over diagrams of the conditions
that membership in $F_j$ implies membership in $Q_j^{r_j}(u)$. It
holds for the unit and the atoms, is preserved by products, and passes
through G3 by \eqref{lift-Q}. In G2 it follows from idempotence of
$Q_j^{r_j}(u)$ at an idempotent $u$.

For the converse projection, fix the extra parameter pair and induct
on the old parameters. The projection is a closed submonoid by
compactness. Each old atom lifts to an atom. For each old step lift
the premise by induction. When idempotence is needed the fiber over
that premise is a nonempty compact subsemigroup, hence contains an
idempotent. Use this lift and perform the same step. The permitted
middle sets depend only on the word and the coordinate being changed.
This proves surjectivity.

For the cut assertion, induct again on \eqref{stage}. Letter atoms
have only trivial cuts. Inheritance and G3 carry a factorization at
the source to one at the target. For an expansion write $b$ for the
old element and $b'$ for the new one. The old element belongs to the
target stage by inheritance. Since $b$ is idempotent and the changed
coordinate has the form $F\cup FHF$, we have
\[
                 bb'=b'b=b',\qquad u^2=u .
\]
Compare $u=vw$ with $u=uu$ by \cref{word-cuts}. If $u=vt$ and $w=tu$,
split $b=b_v b_t$ at $v\mid t$. Then
$b'=b_v(b_t b')$ is the required splitting. If $v=ut$ and $u=tw$,
split $b=b_t b_w$ and take $b'=(b'b_t)b_w$.

The property is preserved by products. Compare the desired cut with
the cut between the factors, split the factor containing the desired
cut and multiply on the other side. To check closedness, write $z$
for the coordinates other than the word. The set of triples $(v,w,z)$ for which $(vw,z)$ admits
a splitting at $v\mid w$ is compact, as the image of the product
of two copies of the target stage. Its open complement has open
image under $(v,w,z)\mapsto(vw,z)$ by \cref{word-cuts}. This image
is the set of labels failing at some cut. The property follows
throughout the closed submonoid generated by the indicated elements.
\end{proof}

\subsection{Defining the true requests at the next grade}\label{true-requests}

We can now pass from grades $J=\{j:i<j\le p\}$ to grade $i$.
For $\ell=(a,(\nu_j,D_j)_{j\in J})\in\A_i(r)$, $a=(s,E)$, we say
that $x$ supplies $\ell$, written $\ell\in\sigma_i^r(x)$, if
\begin{equation}\label{sigma}
 \alpha x=s,\quad
 \exists(F_j)_{j\in J}\quad
      (x,E,(F_j))\in\TT_J(d_*,\nu),\quad D_j\subseteq F_j\quad(j\in J).
\end{equation}
Here $D_j\subseteq F_j$ means that the \emph{same} $F_j$ contains
every listed item. In particular at $i=p$ the only requirement
beyond $\alpha x=s$ is that $(x,E)\in\RR_{d_*}$.
Let $L_i^r(u)\subseteq\ctree_i(r)$ consist of the trees whose nodes can be assigned
points $x$ supplying their letters, with the root above $u$ in
$\pp_i$ and the point nondecreasing along edges in that preorder.
Set
\begin{equation}\label{Q}
                          Q_i^r(u)=(L_i^r(u))^\sharp .
\end{equation}
Only strictly higher grades occur in \eqref{sigma}.

\begin{prop}[Exact request values]\label{properties-Q}
The values $Q_i^r$ have all the properties required in
\cref{joint-def}, and each $Q_i^r(u)$ is generated as a downset by
finitely many of its diagrams.
\end{prop}
\begin{proof}
For a fixed letter $\ell$, the set $\{x:\ell\in\sigma_i^r(x)\}$ is
closed by compact projection and clopenness of the $\alpha$-fibers.
For a fixed $x$, the set $\sigma_i^r(x)$ is a downset since a
structural weakening keeps the tags and weakens each list.
To split a supplied letter at a fixed cut of $x$,
split the joint label once using \cref{forget}. For every occurrence
in $D_j$, factor its decoration in the resulting product of the
two $j$-downsets. Keep all list positions, with both factors of
each occurrence on its own shape. The two letters obtained this way
are supplied on the two sides. Conversely multiply joint witnesses
and the listed factors pointwise.

Composing a structural comparison with an assignment shows that
$L_i^r(u)$ is a downset. The product of two assignments on
one shape is an assignment above $uv$ by compatibility of $\pp_i$.
Conversely, suppose $t\in L_i^r(uv)$ has root assigned to $x$.
Since $uv\pp_i x$, \cref{test-family} gives $x=yz$ with
$u\pp_i y$ and $v\pp_i z$. If a child is assigned to $x'$,
apply the same argument to $yz\pp_i x'$. Continuing down the tree
gives a cut at every node. Splitting the supplied letters at these
cuts produces the two required assignments. Thus
\[
 L_i^r(uv)=L_i^r(u)L_i^r(v),\qquad
 Q_i^r(uv)=Q_i^r(u)Q_i^r(v),
\]
where the second equality uses \cref{sharp}. By \cref{ideals,sharp}
the latter downsets have finite generating sets. Membership of a
fixed ordinary tree is closed by projecting the compact set of
assignments together with their lower bounds. Membership of a fixed
diagram is the intersection of these conditions over all its
interpretations.

By the diagonal, $u$ supplies every letter whose $X$-entries all
equal $\fat{\alpha u}$. Assigning $u$ to every node and using
\cref{colors} gives $C_i^r(\alpha u)\subseteq Q_i^r(u)$. For a
finite word $w$, every successor of $w$ is $w$ by \cref{test-family}.
Moreover $P(w)=\{\Delta(\alpha w)\}$. Thus \cref{forget} forces the
$X$-value of every supplied letter to be $\fat{\alpha w}$ and, by
the assertion at higher grades, forces the same value inside each
list. Every leaf of a diagram occurs in some interpretation, so
$Q_i^r(w)\subseteq C_i^r(\alpha w)$.

It remains to prove \eqref{lift-Q}. Let $\ell\in\A_i(s+1)$ and
suppose $x$ supplies $\capto{s}\ell$. If a cap $r_j=s+1$ was lowered,
apply G3 to the witness in \eqref{sigma}, restoring $r_j$ and choosing
the original counter $c_j$. Each original diagram belongs to the new
downset because its truncation belonged to the old one. If $r_j\le s$,
the list $D_j$ was unchanged. In this case restore $c_j$ by inheritance.
These operations preserve all other coordinates. Thus $x$ supplies
$\ell$. Apply the argument at every node of a tree, keeping the
assignment fixed, and then use \eqref{recolor} for diagrams.
Iteration yields \eqref{lift-Q}.
\end{proof}

\subsection{Stabilization in one finite projection}\label{stages}

Fix $2\le j\le p$ and its cap $r$. Let $J$ be a set of intermediate
grades omitting $j$. By \cref{forget} we can adjoin
some downset $F$ at grade $j$ to any old label at $u$. Our aim is
to obtain $F=Q_j^r(u)$ by increasing the counter $c_j$. We first
require equality on finitely many shapes. This allows us to use the
same rank argument as for \cref{top-exact}.

Write $x$ for \emph{all} the old data, including the actual word,
and $\rho x$ for that word. With $a=(d,\nu)$ the old parameters
and $c=c_j$, write
\[
  W_a(c)=\TT_{J\cup\{j\}}(d,\nu,(r,c)).
\]
An element has the form $(x,F)$. For any finite family $\Lambda$
of shapes in $\gl_j(r)$ take the projection of
\eqref{decoration-projection},
\[
  \pi=\pi_\Lambda:\DD(\gl_j(r))\longrightarrow B_\Lambda,\qquad
  (\pi F)_\lambda=F\cap\operatorname{Decor}(\lambda).
\]
It is continuous and preserves products, the unit and unions.
Several indices may specify the same shape. Project \emph{only} $F$,
keeping $x$ fixed, and put $V_a(c)=\{(x,\pi F):(x,F)\in W_a(c)\}$.

\begin{lemma}[Stabilization with the other data fixed]\label{stage-bound}
If $(x,f)\in V_a(c)$ and $c>0$, then
\[
          (x,f)\in V_a(c-1)\quad\text{or}\quad
          c\le \rk_{B_\Lambda}(f).
\]
Consequently $\bigcup_c V_a(c)=V_a(|B_\Lambda|)$ for every $a$.
\end{lemma}
\begin{proof}
Induct on $a$ in the old order \eqref{stage}, then on $c$. The
case $c=1$ follows from positivity of rank. For $c\ge2$ the displayed
alternative defines a closed submonoid. The earlier projection is
compact, the test on $f$ is clopen, and a single factor of high rank
makes the product have high rank. It suffices to check the generators.

Letter atoms and incoming resets at $j$ are available at any count.
Inheritance at $j$ already uses a premise at $c-1$. Consider next a
step changing an old parameter. Its premise belongs to $W_{a'}(c)$
for some $a'<a$, and its last coordinate is unchanged. Apply the
outer induction hypothesis to the projected premise $(y,f)$.
If $c\le\rk_{B_\Lambda}(f)$ we are done. Otherwise $(y,f)$ already
belongs to $V_{a'}(c-1)$. Choose a lift there, idempotent when
required, as in \cref{forget}. The lift preserves $y$ in full, so
we can perform the same old step and obtain $(x,f)$ at $c-1$.

For expansion at $j$ write the projected output as
$g=f\cup f(\pi H)f$, with idempotent premise $(x,f)\in V_a(c-1)$.
If $g=f$ the claim holds. Otherwise, if $(x,f)\in V_a(c-2)$, take
an idempotent lift there. We can expand with the same $H$ because
its admissibility depends only on $\rho x$ at this fixed grade and cap.
This gives $(x,g)\in V_a(c-1)$. In the remaining case the inner induction
hypothesis gives $\rk_{B_\Lambda}(f)\ge c-1$, so \cref{strict}
gives $\rk_{B_\Lambda}(g)\ge c$. Rank is bounded by the size of
the finite monoid and inheritance gives monotonicity in $c$.
\end{proof}

\subsection{Compact families of generators}\label{trim-stage}

We would like to apply \cref{full} to the generators of the old
stage. There is one difficulty. Even with the target parameters
fixed, G3 admits every source counter $c\in\Nat$. Compactness at each source counter gives no immediate conclusion
about the union.
The stabilization just proved lets us replace this union by a
compact set for any prescribed finite test.

Let $C$ be the ambient compact monoid of a stage and let
$\rho:C\to U$ be its word projection. Finite tests separate points
of $C$ since they do so in each coordinate. Call a set $G\subseteq C$
\emph{trimmable} if for every finite test $\theta$ there is a compact
$K\subseteq G$ such that
\[
                (\rho,\theta)(K)=(\rho,\theta)(G).
\]
The word is preserved exactly, even though the other data are only
tested.

\begin{cor}[Compact representatives of generators]\label{compact-generators}
At each parameter the generators of the joint stage are trimmable.
\end{cor}
\begin{proof}
This property is preserved by finite unions. Letter atoms form a finite
set. G1 has at most one source parameter and its condition on the
middle set is closed since $N$ is finite and $P$ has closed membership.
For G2, idempotence and $H\subseteq Q_j^{r_j}(u)$ are closed conditions,
the latter by intersecting the closed implications
$g\in H\Rightarrow g\in Q_j^{r_j}(u)$ over all diagrams $g$.
The output is a continuous image of this compact domain. Thus the
families arising from the atoms, G1 and G2 are compact.

For a reset at $j$ from cap $r$ to $r+1$, put $j$ last and write
\[
               \psi(x,F)=\theta(x,\Lift_{r,r+1} F).
\]
The ambient product containing all the source stages $W_a(c)$ is
compact and independent of $c$. On this product $\psi$ is continuous
and takes finitely many values. We claim that finitely many shapes
of $F$ suffice, together with $x$, to determine $\psi(x,F)$.
Indeed the set of
triples $(x,F,F')$ with $\psi(x,F)\ne\psi(x,F')$ is compact. It is
covered by the open sets on which the two projections differ at a
given shape. A finite subcover supplies the required $\Lambda$.
By \cref{stage-bound}, each $(x,F)$ in any source stage admits
$(x,F')\in W_a(|B_\Lambda|)$ with $\pi_\Lambda F'=\pi_\Lambda F$.
Resetting this one compact stage therefore gives the same values
of $(\rho,\theta)$ as resetting all the source stages.
\end{proof}

\begin{lemma}[Full values after trimming]\label{trim-full}
Under the hypotheses of \cref{pump}, let $G\subseteq C$ be
trimmable for a continuous morphism $\rho:C\to U$, and suppose
$q(x)$ depends only on $\rho x$. If $(x,q(x))\in V$ for every
$x\in G$, then $(x,q(x))\in V$ for every $x\in\cl(G^*)$.
\end{lemma}
\begin{proof}
Suppose $x\in\cl(G^*)$ and $(x,q(x))\notin V$. Choose a finite
test $\theta$ separating $x$ from the compact set
$V_{q(x)}=\{y:(y,q(x))\in V\}$. Take a compact $K\subseteq G$
with $(\rho,\theta)(K)=(\rho,\theta)(G)$. Then
\[
              (\rho,\theta)(\cl(K^*))=(\rho,\theta)(\cl(G^*)).
\]
Indeed, the left side is a compact submonoid containing the image of
$G$, so its inverse image contains $\cl(G^*)$. The reverse inclusion
follows from $K\subseteq G$. Choose $y\in\cl(K^*)$ with $\rho y=\rho x$
and $\theta y=\theta x$. By \cref{full}, $(y,q(y))\in V$. As
$q(y)=q(x)$, we have $y\in V_{q(x)}$, a contradiction.
\end{proof}

\subsection{Adding a full value without disturbing the other labels}\label{addition}

\begin{prop}[Adjoining a coordinate]\label{add}
Fix $j\notin J$ among the grades $2,\ldots,p$, a bound $r$ for it,
and a finite family $\Lambda$ of shapes of $\gl_j(r)$. For every
$x\in\TT_J(d,\nu)$ with $\rho x=u$ there is $F$ such that
\[
 (x,F)\in \TT_{J\cup\{j\}}(d,\nu,(r,|B_\Lambda|)),
 \qquad \pi_\Lambda F=\pi_\Lambda Q_j^r(u).
\]
There is a count $C_j(u,r)$, chosen independently of $J,d,\nu,x$ at
the given $u$, at which one may adjoin $Q_j^r(u)$ itself.
\end{prop}
\begin{proof}
Keep $c=|B_\Lambda|$ fixed. For each old parameter $a=(d,\nu)$
take
\[
  C=U\times S\times\prod_{t\in J}\DD(\gl_t(r_t)),\qquad
  B=B_\Lambda,\qquad V=V_a(c),\qquad
  q(x)=\pi_\Lambda Q_j^r(\rho x).
\]
Thus $x$ includes the entire old label. The prescribed value is
multiplicative. For each $b\in B_\Lambda$ the condition $b\le q(x)$
is a finite conjunction of closed membership tests. The relation is closed
and satisfies the upper bound by \cref{forget}. The unit has its full
value since $Q_j^r(1)=C_j^r(1)$ is the downset of blank decorations,
giving $q(1)=1_{B_\Lambda}$.

For an idempotent $(x,f)\in V_a(c)$ choose an idempotent lift
$(x,F)$ in $W_a(c)$. Applying G2 with $H=Q_j^r(\rho x)$ gives
\[
  (x,f\cup f q(x) f)\in V_a(c+1)=V_a(c).
\]
Here the equality is \cref{stage-bound}. This is precisely
\eqref{enlarge}.

Induct on $a$. By \cref{compact-generators,trim-full} it suffices to
adjoin $q(x)$ on the old generators. At a letter this is the diagonal
by \cref{properties-Q}. At an old step apply induction to the source
and lift the resulting projection. For an idempotent source $y$, the
value $q(y)$ is idempotent too, so we can take an idempotent lift
of the pair. Execute the old step. It preserves the word and leaves
the new coordinate unchanged, even in the case of an old reset.
This proves the first assertion.

For the second assertion, choose finite generators $g_1,\ldots,g_m$
of $Q_j^r(u)$ by \cref{properties-Q}. Take their shapes for $\Lambda$
and set $C_j(u,r)=|B_\Lambda|$. The first assertion gives $g_t\in F$
for each $t$. Hence
\[
           Q_j^r(u)=\bigcup_{t=1}^m\down g_t
                   \subseteq F\subseteq Q_j^r(u).
\]
The choice of $\Lambda$ used only $j,r,u$, before any old parameter
or label was specified.
\end{proof}

\section{Simultaneous truncation of numerical annotations}\label{truncation}

The counter $C_j(u,r)$ in \cref{add} may depend on the bound $r$.
If we increase $r$, then the trees we have to represent also change.
To choose finite alphabets we need to know when these changes cease
to matter. We prove that, at each fixed $u$, clipping all numerical
annotations at a sufficiently large threshold preserves and reflects
membership of every tree. The threshold is chosen before the tree.

Fix $i$ and write $\up_i u=\{x\in U:u\pp_i x\}$.
Recall the supply $\sigma_i^r(x)$ from \eqref{sigma}.
To treat all $r$ at once, use the tagged supply
\[
           \sigma_i^\infty(x)=\{(r,\ell):\ell\in\sigma_i^r(x)\}.
\]
Write $L_i^\infty(u)$ for the trees realized above $u$ with this
supply and the preorder $\pp_i$. The bound tag may vary from node
to node. Restricting to trees with common tag $r$ gives $L_i^r(u)$.

We work downwards from $p$ to $1$, assuming the conclusions of
\cref{cap} at the grades $i<j\le p$ when treating $i$. Throughout
this section $j>i$ ranges over these grades.

\subsection{Adjoining a coordinate outside a finite square}

Call $(r,c)$ \emph{full} at $x$ for grade $j$ if the exact coordinate
$Q_j^r(x)$ can be adjoined at those parameters to any old joint label
at $x$ omitting $j$, preserving the old label in full.
More precisely, for every $J\subseteq\{i+1,\ldots,p\}\setminus\{j\}$ and
any $y\in\TT_J(d,\nu)$ with $\rho y=x$, fullness means
\[
 (y,Q_j^r(x))\in\TT_{J\cup\{j\}}(d,\nu,(r,c)).
\]

\begin{lemma}[Fullness outside a square]\label{cap-square}
For each $x$ there exists $b$ such that at every $j>i$,
every pair $(r,c)$ with $\max(r,c)\ge b$ is full at $x$.
\end{lemma}
\begin{proof}
For a fixed $j$ and $r$, \cref{add} and inheritance give fullness
whenever $c\ge C_j(x,r)$. For $r>R_j(x)$ we can remove the condition
on $c$. Indeed the induction hypothesis \eqref{capQ} at grade $j$
gives
\begin{equation}\label{reset-exact}
        \Lift_{r-1,r} Q_j^{r-1}(x) = Q_j^r(x).
\end{equation}
First adjoin $Q_j^{r-1}(x)$ at counter $C_j(x,r-1)$. Now apply G3
to increase the cap to $r$. We may set the new counter to any $c$,
even zero, and \eqref{reset-exact} gives precisely $Q_j^r(x)$.

It therefore suffices to take
\[
 b=\max\bigl(\{0\}\cup\{R_j(x)+1:j>i\}
       \cup\{C_j(x,r):j>i,\ 0\le r\le R_j(x)\}\bigr).
\]
This is a finite maximum, including when $i=p$.
\end{proof}

\subsection{Keeping all small demands together}

Write $(j,r,c,D)$ for the grade-$j$ part of a letter, where $D$
is its list of diagrams in $\gl_j(r)$. We call this part a column.
Any joint witness in \eqref{sigma} gives $D\subseteq Q_j^r(x)$
by \cref{forget}. When $(r,c)$ is full at $x$, the converse holds
in the following useful sense. From a witness for all other columns,
adjoin $Q_j^r(x)$. This gives a witness for the whole letter provided
$D\subseteq Q_j^r(x)$. Thus only the columns inside the finite square
of \cref{cap-square} need to be kept together.

\begin{lemma}[Simultaneous local dominance]\label{cap-near}
For every $x$ there is a neighborhood on which
$\sigma_i^r(z)\subseteq\sigma_i^r(x)$ for every $r$ simultaneously.
\end{lemma}
\begin{proof}
Fix $x$ and take $b$ from \cref{cap-square}. In a given letter
retain just the columns $j$ for which
\begin{equation}\label{retain}
                           \max(r_j,c_j)<b .
\end{equation}
There are finitely many choices of the retained set $J$ and its
pairs $\nu=(r_j,c_j)_{j\in J}$. The lists $D_j$ may still be
arbitrarily long.

Fix one choice $(J,\nu)$. For $z\in U$ let $K(z)$ consist of those
elements
\[
           ((s,E),(D_j)_{j\in J})\in
            X\times\prod_{j\in J}\Lists(\gl_j(r_j))
\]
for which $\alpha z=s$ and some $(z,E,(F_j)_{j\in J})\in\TT_J(d_*,\nu)$
satisfies $D_j\subseteq F_j$ for every $j\in J$. The product is
well-quasi-ordered by \cref{shape-wqo}, using equality on $X$.
Each $K(z)$ is a downset since weakening the lists preserves their
common witness. For a fixed element its membership in $K(z)$ is
closed in $z$ by compact projection. Thus the finite forbidden
patterns for $K(x)$ give a neighborhood on which $K(z)\subseteq K(x)$,
as in \eqref{LD}. This argument also covers $J=\varnothing$.

Intersect these neighborhoods over the finitely many choices.
By the induction hypothesis at each $j>i$, shrink the intersection
so that $Q_j^r(z)\subseteq Q_j^r(x)$ for all such $j$ and all $r$.
Now take any letter supplied at $z$. By \cref{forget}, its restriction
to the retained columns belongs to $K(z)$, so we have a common
witness at $x$ for those columns and the specified $X$-value. For
each omitted column we have
\[
             D_j\subseteq Q_j^{r_j}(z)\subseteq Q_j^{r_j}(x).
\]
Since $\max(r_j,c_j)\ge b$, we may adjoin these coordinates one at
a time, keeping the previous witness. The resulting label supplies
the original letter at $x$.
\end{proof}

\begin{lemma}[Clipping a supplied letter]\label{cap-letter}
For every $x$ there exists $b_i(x)$ such that for every $s\ge b_i(x)$
and $\ell\in\sigma_i^{s+1}(x)$ we have
$\capto{s}\ell\in\sigma_i^s(x)$.
\end{lemma}
\begin{proof}
Take $b_i(x)=b$ as in the proof of \cref{cap-square}. Clipping
does not change the $X$-value, and sends a column to
\[
 (j,r,c,D)\ \longmapsto\
 (j,\min(r,s),\min(c,s),\capto{\min(r,s)}D).
\]
If $r\le s$, the list is unchanged because its inner digits are
bounded by $r$. If $r=s+1$, every $g$ in $D$ belongs to $Q_j^{s+1}(x)$.
Since $s+1>R_j(x)$, \eqref{reset-exact} gives
$\capto{s}g\in Q_j^s(x)$.

Project the original witness onto the columns that did not change.
Every changed column now has at least one digit equal to $s\ge b$,
and its list lies in the true value at its new cap. As in the
preceding proof, adjoin the new columns one at a time by fullness.
\end{proof}

\begin{prop}[Uniform local bounds for trees and diagrams]\label{cap}
For each $u$ there is a finite $F\subseteq\up_i u$ supporting at $u$
all requests in $L_i^\infty(z)$ for all $z$ in a neighborhood of $u$.
On that neighborhood $L_i^r(z)\subseteq L_i^r(u)$ and
$Q_i^r(z)\subseteq Q_i^r(u)$ for all $r$. There exists $R_i(u)$ such
that for every $r\ge s\ge R_i(u)$, every $t\in\ctree_i(r)$ and
every $g\in\gl_i(r)$,
\begin{equation}\label{capQ}
\begin{aligned}
 t\in L_i^r(u)&\ \Longleftrightarrow\ \capto{s}t\in L_i^s(u),\\
 g\in Q_i^r(u)&\ \Longleftrightarrow\ \capto{s}g\in Q_i^s(u).
\end{aligned}
\end{equation}
At grade one only the statements for ordinary trees are needed.
\end{prop}
\begin{proof}
By \cref{cap-near}, the tagged supply is locally dominating.
Apply \cref{compact-support} to obtain the neighborhood and the
finite set $F$. Restricting to a common tag gives the inclusion
for $L_i^r$, and monotonicity of completion gives it for $Q_i^r$.

A tree above $u$ may have arbitrarily many nodes, but every such
tree admits an assignment using only points of the same finite
set $F$. Take
\[
               R_i(u)=\max\bigl(\{0\}\cup\{b_i(x):x\in F\}\bigr).
\]
Fix $s\ge R_i(u)$. Given $t\in L_i^{s+1}(u)$, choose an assignment
in $F$. By \cref{cap-letter} we may clip the letter at each node
without changing its assigned point. This proves
$\capto{s}t\in L_i^s(u)$. Conversely any assignment for $\capto{s}t$
works for $t$ by the lifting argument in \cref{properties-Q}.

For diagrams, \eqref{recolor} now gives
\[
 \begin{aligned}
 g\in Q_i^{s+1}(u)
 &\ \Longleftrightarrow\ \Ev g\subseteq L_i^{s+1}(u)\\
 &\ \Longleftrightarrow\ \capto{s}(\Ev g)\subseteq L_i^s(u)\\
 &\ \Longleftrightarrow\ \Ev{\capto{s}g}\subseteq L_i^s(u)
    \ \Longleftrightarrow\ \capto{s}g\in Q_i^s(u).
 \end{aligned}
\]
Iterating the adjacent equivalences proves \eqref{capQ}, and the
diagram equivalence supplies \eqref{reset-exact} for the next grade.
\end{proof}

The neighborhood and the threshold play different roles. First move
all requests from a nearby point to $u$. Only then apply the threshold
at $u$. The construction uses no single threshold for the entire
space.

\section{Choosing the finite projections}\label{selection}

A row of the table has to describe all its children by regular
languages over a finite alphabet. Which of the diagrams in $Q_i^r(u)$
do we have to keep? If we keep too few, we may lose a tree needed
to answer a query. It will suffice to recover all the trees at
finitely many points $u$, provided we choose these points before
choosing the shapes.

There is a second dependence. A letter at grade $i$ refers to
diagrams of grades $j>i$. Hence we work downwards. Once we have
fixed the shapes and the bounds at the higher grades, we can reduce
the letters at grade $i$ to a finite alphabet. We then choose
representatives for these letters and finally choose the shapes
needed at the representatives.

\subsection{Representatives and finite alphabets}

At step $i$, starting with $i=p$, suppose that for each
$j>i$ we have chosen bounds $R_j^*,C_j^*$ and a nonempty finite
family of shapes $\Lambda_{j,r}$ at every $0\le r\le R_j^*$.
Index a family by a finite set of diagrams on those shapes.
Projection keeps \emph{all} decorations on each shape. We identify
$\pi_\Lambda F$ with the subset of $F$ retained in this way, as
the two descriptions determine one another.
The families will be closed under truncation to smaller bounds.

Put
\[
 R_i^*=\max\bigl(\{0\}\cup\{R_j^*,C_j^*:j>i\}\bigr).
\]
In particular $R_p^*=0$. At an ambient bound $r$, call a letter
$\ell=(a,(\nu_j,D_j)_{j>i})\in\A_i(r)$ \emph{allowed} if
$r_j\le R_j^*$, $c_j\le C_j^*$ and every item of $D_j$ is a
decoration on $\Lambda_{j,r_j}$. This condition depends only on
the shape. It is preserved by truncation, and holds for letters
with zero pairs and empty lists.

Normalize an allowed letter by replacing each $D_j$ by a chosen list
of its distinct elements, one list for each finite set. Do this at
the immediate lists only. The items themselves, including their
internal lists, are unchanged. Normalization preserves supply by
\eqref{sigma}. The resulting alphabet $\pal_i(r)$ is finite because
there are only finitely many possible sets of items. Put
$\pal_i=\pal_i(R_i^*)$, so $\pal_p=X$. Truncation need not send
normalized lists to normalized lists.

Fix $\ell\in\pal_i$. The set of points supplying $\ell$ at bound
$R_i^*$ is compact. We choose finitely many representatives $u$
in this set so that for each $x$ supplying $\ell$ some representative
$u$ for the \emph{same} letter satisfies
\begin{equation}\label{domination}
           L_t^r(x)\subseteq L_t^r(u)
             \qquad(1\le t\le i,\ r\in\Nat).
\end{equation}
Indeed, for each candidate $u$ intersect the open neighborhoods
given by \cref{cap} for the finitely many grades $t$. On this
intersection even $L_t^\infty(x)\subseteq L_t^\infty(u)$ holds
with varying bound tags. Restricting to a common tag gives
\eqref{domination}. A finite subcover gives the required
representatives. We keep the pairs $(\ell,u)$ since the same point
may represent several letters.

\subsection{Which diagrams are needed}

Suppose $i\ge2$. For each representative $u$ chosen at any of the
steps $p,p-1,\ldots,i$, apply
\cref{exact-family} with $K=L_i^{R_i^*}(u)$ and $Y=\pal_i$.
The resulting diagrams $g^\circ$ belong to $Q_i^{R_i^*}(u)$
by \eqref{Q}, and have the property
\begin{equation}\label{exact-map}
 \begin{gathered}
 \text{every tree in }L_i^{R_i^*}(u)\text{ over }\pal_i
 \text{ has an exact map into some }g\\
 \text{with }g^\circ\text{ among the diagrams chosen for }u.
 \end{gathered}
\end{equation}
Take the union of the finite families of $g^\circ$ and include a
one-slot leaf from an allowed letter to ensure nonemptiness. Denote
the resulting set by $\Lambda_{i,R_i^*}$, using its members as
shape indices. Every decoration of these shapes is itself of the form
$g^\circ$ with allowed letters. Indeed the singleton embeddings are
bijective on decorations of a fixed shape, and allowedness is stable
under changes of decoration.

Take $\Lambda_{i,r}$ to be the image of this set by $\capto r$.
All decorations on these shapes still have the stated form. Truncation
commutes with the singleton embeddings, preserves allowedness, and
maps each fiber of decorations onto the new fiber. In particular
further truncation takes the retained shapes onto exactly the
retained shapes at the smaller bound.
Choose the common counter bound
\begin{equation}\label{counterchoice}
                 C_i^*=\max_{0\le r\le R_i^*}|B_{\Lambda_{i,r}}|.
\end{equation}
By \cref{add} and inheritance, at any joint stage missing coordinate
$i$ we can adjoin it at $(R_i^*,C_i^*)$ to any label at $u$ with
\begin{equation}\label{match}
          \pi_{\Lambda_{i,R_i^*}} F_i
              =\pi_{\Lambda_{i,R_i^*}} Q_i^{R_i^*}(u).
\end{equation}
This preserves every old coordinate in full. At a smaller bound $r$
the same counter bound works for the family there.

At $i=1$ we stop after choosing representatives and put $B=R_1^*$.
In particular, for $h=2$ we have just one step, $\pal_1=X$ and
$B=0$. In general, a representative chosen at step $j$ is included
in \eqref{exact-map} at every $2\le i\le j$. The bound $B$ uses
only finitely many choices of shapes. We never need a uniform bound
on $R_i(u)$ as $u$ ranges over $U$.

\subsection{Reading diagrams as concrete trees}\label{reading}

For $p\ge i\ge2$ we define $\tr_i(D)$, the language of concrete
trees represented by a set $D$ of retained diagrams. We work
downwards, so that $\tr_j$ is already defined for $j>i$.

An allowed letter $\ell$ at grade $i$ specifies the concrete head
$(a,\nu)$ with the indicated pairs at $j>i$ and zeros elsewhere.
Each indicated number is at most $R_i^*\le B$, so writing it into
the array at bound $B$ leaves it unchanged.
At each $j>i$ it also specifies a language $\tr_j(D_j)$ for the
$j$-children, using $D_j$ here as the set of its entries. We call
these languages its higher requests. Each higher list can be any
finite list of members of its language, independently of
the other lists. There are no children of grades lower than $i$.
The grade-$i$ children are given by an ordinary tree of letters,
the \emph{skeleton}, using one grade-$i$ edge per skeleton edge.
At each skeleton node insert the head and higher lists just described.
We call the result a concrete reading of the skeleton.

For instance, take $h=3$. The grade-one edges form the skeleton
at the root. At each of its nodes the list $D_2$ specifies which
grade-two trees we may attach there. Such a tree has only grade-two
edges, and all its numerical pairs are zero.

For $i\ge2$ and $D$ a set of diagrams on retained shapes at one
bound, let $\tr_i(D)$ consist of all concrete readings of skeletons
with an exact map into a $g$ such that $g^\circ\in D$. This defines
the languages recursively from $p$ down. At $p$ there are no higher
requests. The map can start at any slot and reuse slots. Repeated
occurrences of a diagram in a request list therefore cause no
restriction on its use.
For $F\subseteq\gl_i(r)$ we abbreviate $\pi_{\Lambda_{i,r}}F$ to
$\pi F$. In particular, $\pi\Lift_{r,r+1}F$ uses the shapes at
$r+1$, whereas $\pi F$ uses those at $r$.

For all $1\le i\le p$ write $\mathcal U_i(x)$ for the concrete readings
of the skeletons in $L_i^{R_i^*}(x)$ over $\pal_i$. A tree belongs to
$\mathcal U_i(x)$ precisely when its root admits the following
description. Some $y$ with $x\pp_i y$ supplies a letter $\ell\in\pal_i$
that gives the head and supports all higher children. The grade-$i$
children lie in $\mathcal U_i(y)$ and all lower lists are empty.
In fact, a realization
supplies $y$ at the root. Conversely, choose skeletons for the
grade-$i$ children independently over this common $y$ and join them
at $\ell$.

\begin{lemma}[Reading the selected shapes]\label{read-lemma}
At grade $i\ge2$ the following assertions hold.
\begin{enumerate}[label=\textup{(\roman*)}]
\item For $D\subseteq D'D''$ on a common retained family of shapes,
$\tr_i(D)\subseteq\tr_i(D')\tr_i(D'')$.
\item At a reset from $r$ to $r+1\le R_i^*$ every tree in
$\tr_i(\pi\Lift_{r,r+1}F)$ is obtained from one in
$\tr_i(\pi F)$ by weakly increasing the numbers at each node, with
shape and $X$-values fixed.
\item If $F\subseteq Q_i^r(u)$ and $r\le R_i^*$ then
$\tr_i(\pi F)\subseteq\mathcal U_i(u)$. At $r=R_i^*$ there is
equality whenever $u$ is a representative chosen at a step $j\ge i$
and $F$ satisfies
\eqref{match}.
\end{enumerate}
\end{lemma}
\begin{proof}
For (i), pull a same-shape factorization of the chosen diagram back
along the exact map. Both factors are still simple diagrams, meaning
that each is obtained from ordinary slots by singleton embeddings.
The slot letters multiply pointwise, with all numbers fixed. For
each higher child choose an occurrence of the item that supplied it,
and factor the child using the two corresponding items, by descending
induction on the grade. All list positions are retained in the diagram
factorization even if normalization would identify some of them.

For (ii), truncate the diagram and all nested requests, keeping the
maps unchanged. Membership in the inverse image gives membership
in $F$ after truncation. The truncated shapes are retained by
construction. Reading with the truncated data preserves each
$X$-value and can only decrease the arrays.

For (iii), use the exact slot letters of the chosen diagram. The
resulting ordinary tree belongs to its interpretation, hence to
$L_i^r(u)$. The slot letters are allowed. Normalize their immediate
lists, preserving supply and all the higher requests. To read at
$R_i^*$, take the same numerical pairs and columns at the larger
ambient bound and normalize there. Again \eqref{sigma} is unchanged,
and the same concrete tree can be read.
Conversely, suppose $u$ was chosen at a step $j\ge i$ and take a
skeleton in $L_i^{R_i^*}(u)$ over $\pal_i$. It has the map in
\eqref{exact-map}. By \eqref{match} its chosen
diagram is retained in $\pi F$, so every concrete reading is covered.
\end{proof}

\subsection{The lowest alphabet}\label{lowest}

Use $Y=\pal_1$ in Low. The block $B_y$ for $y\in Y$ consists of
its concrete readings as a one-node skeleton. In particular its
grade-one list is empty. Write $y\le z$ if the head is the same and
each immediate list in $y$, viewed as a set, is a subset of the
corresponding one in $z$. This uses literal membership of diagrams.
It implies structural comparison and inclusion of the block languages.

Use the same comparison on lists before normalization. Define
$z\in xy$ if the ordinary letter $z$ has a same-shape factorization
$z=x'y'$ with $x'\le x$ and $y'\le y$. The factors $x',y'$ need
not be normalized. Equivalently, all pairs agree, the
$X$-value is the product, and at each $j$ the set in $z$ is
contained in the product of the two diagram sets. Indeed choose a
factorization separately for each item of $z$. This yields ordered
lists of the right lengths in the two factors. The relation is
associative. For a prescribed output in $(xy)w$ pull the first
factorization back to each item needed in the second, obtaining a
triple of factors on its shape. Reassociate there and normalize the
new intermediate lists. They are allowed because each intermediate
item has the shape of the prescribed output item. This gives
membership in $x(yw)$, and reversing the argument gives the converse.
By \cref{read-lemma}(i) the blocks satisfy $B_z\subseteq B_xB_y$
whenever $z\in xy$.

A \emph{lowest downset} is a downset $H$ of ordinary $Y$-trees under
weak descent maps with this letter order. The same-shape language product of
\cref{checker} preserves downsets. Along any weakening, copy the
factor letters from the images of the nodes, using the fact that
shrinking the output preserves membership in a product.
Since $Y$
is finite, the tree argument of \cref{shape-wqo} applies. Thus the
downsets have the descending chain condition. Indeed objects lost
at successive strict steps would form a sequence
with no increasing pair. We use $H$ also for
the language of skeletons obtained by giving every edge grade one.
This operation preserves products exactly, and substitution in
\cref{lowrule} gives precisely the concrete readings $\Phi(H)$.

\begin{lemma}[Lowest languages]\label{lowest-data}
Let $L(u)$ be the restriction of $L_1^B(u)$ to $Y$, and put
\[
           I_0=L(1),\qquad V_s=I_0\cup\bigcup_{\alpha u=s} L(u).
\]
These are downsets. The assignment $L$ is locally dominating and
\begin{equation}\label{lowest-mult}
                 L(uv)=L(u)L(v),\qquad \Phi(L(u))=\mathcal U_1(u).
\end{equation}
The language $I_0$ is an identity on the downsets and $V_s^2=V_s$
whenever $s^2=s$.
\end{lemma}
\begin{proof}
Restriction preserves downward closure and local domination follows
from \cref{cap}. To factor a $Y$-tree in $L(uv)$, factor its ordinary
tree as in \cref{properties-Q}, preserving the shape at every node.
The factor letters are allowed by shape stability. Normalize them.
Both trees still belong to the respective languages, and their
product over $Y$ admits the original tree. In the converse direction
take actual cuts at each node witnessing the multivalued products.
The two trees of factor letters are structural weakenings of the
given inputs, so they belong to the two ordinary downsets. Multiply
them and restrict to $Y$. The second
equality follows from the definition of the blocks.

By the finite-word property, $I_0$ consists of all $Y$-trees with
unit $X$-values throughout, including inside the listed diagrams.
Multiplication by such a tree on either side can only shrink the
other tree. Conversely, for each node of an arbitrary tree, replace
all $X$-values of its letter by units and normalize. This gives a
letter in $Y$ allowing the original letter as output in both orders
of multiplication. Hence $I_0$ is an identity.
Now $V_s^2\subseteq V_s$ follows by multiplying witnesses and using
$s^2=s$. The inclusion $I_0\subseteq V_s$ gives the reverse.
\end{proof}

\subsection{Finite machines for the readings}\label{regular-readings}

\begin{lemma}[Regularity of the auxiliary languages]\label{reading-regular}
The language $\tr_i(\pi F)$ of each retained projection is regular. So are
the blocks $B_y$, every lowest downset $H$ written as a grade-one
skeleton language, and its concrete image $\Phi(H)$.
\end{lemma}
\begin{proof}
A lowest downset is still downward closed if we allow only weak
descent maps preserving labels exactly. Since $Y$ is finite, the
discrete-tag argument of \cref{exact-family} writes it as a finite
union of exact-map languages.

Fix a target $g$, and order its vertices by ancestry, with the
root least. At a node $v$ of the input skeleton store all vertices
$b$ of $g$ from which the subtree at $v$ can be read. The image
$q$ of $v$ may be $b$ itself or any descendant of $b$. It must
work for all the children of $v$. Thus if $P$ is the set of
vertices with a slot matching $v$, and $\mathcal S$ is the set of
states of its children, the transition is
\[
              \{b:\exists q\ge b,\ q\in P,\enspace
                                    \forall S\in\mathcal S,\ q\in S\}.
\]
Accept when the root vertex of $g$ belongs to the final set. This
tests the exact map by induction, including reuse of $q$ by a child.
Finite unions are tested in parallel.

For readings, a slot matches when its block test accepts the head
and the higher lists. Start with tests of the finite $X$-values and
numerical tags. Combine tests by finite unions, by simultaneous
tests of several fields, and by requiring each entry of a list to
pass a given test. At a tree field use the displayed transition with
the specified slot tests. Induction from the highest grade down
gives such tests for diagram readings and blocks. For $\Phi(H)$
use the exact-map family of $H$ with block tests in place of
letter equalities.

It remains to recover the input to these tests from a concrete
tree. Before assembling a reading at grade $i$, the local
data at a skeleton node are an $X$-value and, for each $j>i$, two
tags and a list of readings at the indicated bound. The head and
higher lists determine these data uniquely whenever they are valid.
At ambient bound $m\le B$ both tags of each higher grade must be
at most $m$. The cap $r_j$ becomes the ambient bound of each
entry of the $j$-list. Unused pairs must be zero, and removing
a column restores its pair to zero.
The list entries decode uniquely by induction at higher grades.
At the same grade, the $i$-list gives the ordered skeleton children.
Induction on
the tree thus proves uniqueness of the skeleton of local data.
The original request letters and the diagram map need not be unique.

For each nested tree test store either its state on these decoded
data or a failure symbol. Reject malformed local data, nonempty
lower lists or failure in any same-grade child. Otherwise apply the
tree transition to the local test results and the set of decoded
child states. For a list of higher readings the local test checks the
states of all entries at the prescribed bound. One may run the
finitely many such tests in parallel for all possible tags. This
constructs the claimed state by induction on the fields, with the
tree step by induction on the input. A block additionally requires
an empty grade-one list. For a bare $Y$-skeleton the local test simply
reads $y$ and forbids all higher lists.
Finally a set of child states is a finite list state of the
checker. Initialize it to the empty set and insert each state in
the fold.
\end{proof}

\section{Existence of a passing table}\label{table}

We can now turn a point of a joint stage into a row. To obtain a
passing table we have to do two things. First, we need a finite
set of rows that answer all the queries. Second, each of these
rows must have a finite derivation, even though a joint stage
contains limits of products of arbitrarily many generators.

Put $J_*=\{2,\ldots,p\}$. Restrict the parameters of
$\TT_{J_*}$ to the finite range
\[
        d\le d_*,\qquad r_i\le R_i^*,\qquad c_i\le C_i^*
                       \quad(i\in J_*).
\]
At a fixed parameter use the continuous finite test
\[
 \theta\bigl(u,E,(F_i)_{i\in J_*}\bigr)
           =\bigl(\alpha u,E,(\pi_{\Lambda_{i,r_i}} F_i)_{i\in J_*}\bigr).
\]
We call its value the color. Both definitions apply to the full
ambient compact monoid of the stage.
For $z=(u,E,(F_i))$ in this monoid and a lowest downset $H$, form
the row
\begin{equation}\label{desired}
 \begin{aligned}
     \text{head}&=((\alpha u,E),\nu),\\
     K_1&=\Phi(H),\qquad
     K_i=\tr_i(\pi F_i)\quad(2\le i\le p).
 \end{aligned}
\end{equation}
This depends only on the parameters, the color and $H$.
Call it an \emph{actual row} at $u$ when $z$ belongs to the stage
and $H=L(u)$.

\subsection{Common targets for all queries}\label{targets}

\begin{lemma}[Finite family of targets]\label{finite-targets}
There is a finite set $\mathcal P$ of actual rows with the following
property. For any grade $i$, any $x$ and any $\ell\in\pal_i$
supplied at $x$, a single row in $\mathcal P$ satisfies all three
conditions below.
\begin{enumerate}[label=\textup{(\roman*)}]
\item Its $X$-value and all pairs strictly above $i$ agree with
those of $\ell$.
\item Its $K_j$ contains the higher request $\tr_j(D_j)$ of
$\ell$ for each $j>i$.
\item Its $K_j$ contains $\mathcal U_j(x)$ for every $j\le i$.
\end{enumerate}
\end{lemma}
\begin{proof}
For each chosen pair $(\ell,u)$ at step $i$, start from a joint
witness to \eqref{sigma}. Its parameter $d$ equals $d_*$ and the
higher pairs lie in range since $\ell\in\pal_i$.
Each requested item is on a retained shape, hence belongs to the
projection of the corresponding coordinate. Append the missing
grades $i,i-1,\ldots,2$ in that order, with no additions if $i=1$.
At each step take the
maximal pair and use \eqref{match}, keeping every preceding
coordinate. This gives an actual row at $u$ satisfying (i) and
(ii).

At each added grade $j$, the point $u$ had already been chosen when
the diagrams there were selected. Thus $K_j=\mathcal U_j(u)$ by
\cref{read-lemma}(iii). At grade one this follows from
\eqref{lowest-mult}. Take the finite family of rows so obtained.
Given $x$ and $\ell$, choose a representative $u$ for $\ell$ as in
\eqref{domination}. Then $\mathcal U_j(x)\subseteq\mathcal U_j(u)$
for every $j\le i$, by reusing the very same concrete readings of
the ordinary skeletons. This proves (iii).
\end{proof}

There is one more row that we will need. Given $u$ with
$\mm\in P(u)$, we want to derive a row of
$X$-value $(\alpha u,P(u))$. For this, take the point supplied by
\cref{top-exact} at $d_*$ and adjoin all remaining grades. We
only need the specified head here, so we need no exact reading at
the new coordinates.

\subsection{Verifying the queries}\label{queries}

For now interpret $\WW$ in the rules as the union of the languages
of the rows in $\mathcal P$. Each query proved for this union
remains true for a table containing all these rows.

\paragraph{The lowest grade.}
We claim that $\Phi(V_s)\subseteq D_s$. In the contribution from
$I_0$ all $X$-values are units, even inside higher children. In
the remaining case the tree belongs to $\Phi(L(x))=\mathcal U_1(x)$
with $\alpha x=s$. Choose its root witness $x\pp_1 y$ and letter
$\ell$ as in \cref{reading}. The target of \cref{finite-targets}
for $\ell$ at $y$ has the whole prescribed head since all pairs
are above grade one. It accepts all the higher children and also
all the grade-one children, which belong to $\mathcal U_1(y)$.
The first root component is $\alpha y$ and
$\beta(\alpha y)=\delta y=\delta x=\beta(s)$. This proves the
claim.

\paragraph{A common guard.}
Fix an actual premise at $x$. Its child languages satisfy
$K_i\subseteq\mathcal U_i(x)$ by \cref{forget,read-lemma} for
$i>1$ and by \eqref{lowest-mult} for $i=1$.
For any guard grade $g$ choose
the letter in $\pal_g$ with the premise $X$-value, all its pairs
strictly above $g$, and the normalized lists of all items in the
corresponding $\pi F_j$ for $j>g$. This is allowed because
$R_g^*$ bounds all these higher pairs. It is supplied at $x$ by
forgetting all coordinates at grades $j\le g$ and inheriting up to
$d_*$, leaving
all the indicated labels unchanged.
Use its head as the guard label. For \emph{every} forest $f$ allowed
by the premise, the guard of \cref{midrule} with this label belongs
to $\mathcal U_g(x)$. Indeed its higher lists are supported by the
letter and the entire list $f_g$ consists of readings over $x$.
Attach them independently using $x\pp_g x$.

Consequently, if a proposed parent row accepts the prescribed
higher lists and has $K_i^{\rm parent}\supseteq\mathcal U_i(y)$
for $i\le g$, it suffices to have $y\pp_i x$ for these $i$.
Transitivity gives $\mathcal U_i(x)\subseteq\mathcal U_i(y)$.
This places the guard in its required language and places every
old list $f_i$ with $i<g$ directly at the parent. Subject to the
required head condition this one parent row and one guard label
work for all $f$.

\paragraph{An intermediate grade.}
For G2 at $j$, with middle $H_0\subseteq Q_j^{r_j}(x)$, take
$H=\tr_j(\pi H_0)$ in Mid$_j$. By \cref{read-lemma}(iii), every
$t\in H$ belongs to $\mathcal U_j(x)$. Its root has no children
below grade $j$. Choose a witness $x\pp_j y$ and a root letter
$\ell\in\pal_j$ supplied at $y$. Use \cref{finite-targets} for
this letter and $y$. The resulting parent has the required value
and higher pairs. It accepts the higher lists of $t$ by (ii) and
the list at $j$ by (iii), since its members lie in
$\mathcal U_j(y)$. For $g=j-1$, we have $y\pp_i x$ at every
$i\le g$ by the relation between successive preorders. The common
guard argument now applies. In particular the parent may take its
own pair at $j$, while the guard keeps the old pair there.

\paragraph{The highest grade.}
When $I=\varnothing$, $N$ is a singleton and $E$ contains its only
element. Thus G1 cannot enlarge $E$ in this case.
For G1 with middle $\varnothing\ne Y_0\subseteq P(x)$ take $\yy\in Y_0$ and
$n\in I$. Choose the $n$th witness $v$ in a joint $\eqv_h$-class
above $x$. Then $x\pp_h v$, $\alpha v=y_n$ and $\yy\in P(v)$.
At grade $p$ the letter $(\alpha v,P(v))$ is supplied at $v$
by \cref{top-exact}. Take its target from \cref{finite-targets}.
There are no prescribed higher lists and $v\pp_i x$ for every
$i\le p$. Apply the common guard argument at $g=p$, including
when $p=1$.

\subsection{Finite derivations for limits of products}\label{compact-proof}

Fix the parameters. Let $C$ be the ambient compact monoid,
$\rho:C\to U$ the word projection and $\lambda(z)=L(\rho z)$.
By \cref{lowest-data} we have
\[
  \theta(zz')=\theta(z)\theta(z'),\qquad
  \lambda(zz')=\lambda(z)\lambda(z').
\]
Thus we can handle a finite product by multiplying the data for
its factors. What happens when these products converge to $z$?
Continuity gives the correct color eventually. Local domination,
on the other hand, only puts the nearby languages \emph{inside}
$\lambda(z)$. To derive $\lambda(z)$ by shrinking we need the
opposite inclusion.

We use the enlargement allowed by Low to obtain this inclusion.
For a color $b$ with first component $s$ put $V(b)=V_s$.
If $b$ is idempotent then $V(b)$ is idempotent, contains $I_0$,
and bounds $\lambda(z)$ on the whole fiber $\theta z=b$.

A judgment at this parameter is a pair $(b,H)$ of a color and
a lowest downset. Call $(\theta z,\lambda(z))$ the exact judgment
of $z$. We use finite derivations, with the following operations.
\begin{enumerate}[label=\textup{(\roman*)}]
\item Take the exact judgment of $1$.
\item Multiply both components of two judgments.
\item Shrink the language by inclusion at fixed color.
\item Given $(b,H)$ with $b^2=b$ and $H\subseteq V(b)$, put
$V=V(b)$. If $HV=H^2V$ and $VH=VH^2$, infer $(b,HVH)$.
\end{enumerate}

\begin{lemma}[Finite derivations for closed products]\label{compact-derive}
Suppose the exact judgments of a trimmable set of generators
$\Gamma\subseteq C$ are available. Then the exact judgment of
every point of $\cl(\Gamma^*)$ has a finite derivation.
\end{lemma}
\begin{proof}
First suppose $\Gamma$ compact. Let $G$ consist of all points with
derivable exact judgment. By (i), (ii) and multiplicativity it is
a submonoid containing $\Gamma$. To use \cref{covered} it suffices to
cover $K^*$ in $G$ whenever $K$ is a compact subset of $G$ of
one idempotent color $b$.

Let $\operatorname{pr}_1,\operatorname{pr}_2$ be the coordinate
projections of $K\times K$. We choose finitely many representatives
in $K$ by constructing a compact relation $R\subseteq K\times K$
such that
\[
  \operatorname{pr}_1 R=K,\qquad
  \operatorname{pr}_2 R\text{ is finite},\qquad
  (z,v)\in R\Longrightarrow\lambda(z)\subseteq\lambda(v).
\]
Indeed each $v\in K$ has an open neighborhood $O_v$ whose closure
lies inside the neighborhood given by local domination. Take a
finite $F\subseteq K$ with $K\subseteq\bigcup_{v\in F}O_v$ and put
$R=\bigcup_{v\in F}(K\cap\cl O_v)\times\{v\}$.
This finite union of compact sets has all three properties.

Use $R$ as alphabet, with values $z$ and labels $v$ in $C$.
The representative values $\lambda(v)$ form a finite alphabet of
languages below $V=V(b)$. Apply \cref{blocks}, using the descending
chain condition from \cref{lowest}. We obtain $n$ such that every
word longer than $n$ has a nonempty factor of length at most $n$
whose representative product $w$ satisfies
\[
               H_wV=H_w^2V,\qquad VH_w=VH_w^2,
                    \qquad H_w=\lambda(w).
\]
Only finitely many such $w$ occur as products of at most $n$
representatives.

For each such $w$ let $D_w$ consist of the first-coordinate
products of nonempty words of length at most $n$ on $R$ whose
second-coordinate product equals $w$. These sets are compact by
continuity and closedness of the product constraint. The products
of length at most $n$ from $K$ also form a compact subset of $G$.
By \cref{compress} it remains to cover $D_wK^*D_w$ in $G$, since
coverage is preserved by subsets, finite unions and products.

If $D_w$ is nonempty then $w\in G$ by multiplication, $\theta w=b$,
and every $z\in D_w$ has color $b$ and
$\lambda(z)\subseteq H_w$. The set
\[
                   D_w\bigl(\{1\}\cup\theta^{-1}(b)\bigr)D_w
\]
is compact and contains $D_wK^*D_w$. Every element $zmz'$ in this
compact set has color $b$, and
\[
       \lambda(zmz')=\lambda(z)\lambda(m)\lambda(z')
                           \subseteq H_wVH_w.
\]
Indeed $\theta m=b$ gives $\lambda(m)\subseteq V$, and for $m=1$
we have $\lambda(1)=I_0\subseteq V$. By (iv) applied to the exact
judgment of $w$ we obtain $(b,H_wVH_w)$. Now (iii) gives the exact
judgment of every $zmz'$ in the compact set. This proves
coverage and the compact case. In this argument
$\lambda$ need not be continuous and $G$ need not be closed.

For general $\Gamma$ choose a compact $K\subseteq\Gamma$ matching
$(\rho,\theta)$ on $\Gamma$ by trimmability. The compact image of
$\cl(K^*)$ under $(\rho,\theta)$ is a closed submonoid containing
the image of $\Gamma$. Each point in $\cl(\Gamma^*)$ thus has
the same word and color as a point in $\cl(K^*)$. Their exact
judgments agree, giving the result.
\end{proof}

\subsection{Staying within the chosen bounds}\label{bounded-steps}

Allow the exact judgments of letter atoms, and allow a step
G1--G3 from the exact judgment of an actual source point to the
exact judgment of its output. Both parameters must be in range.
The step is witnessed by the actual source, including its
idempotence when required.

\begin{prop}[Deriving every actual judgment]\label{all-judgments}
At every parameter in range, the exact judgments of all points of
the stage have finite derivations with these steps and (i)--(iv).
\end{prop}
\begin{proof}
We use strong induction in the lexicographic order \eqref{stage}.
By \cref{compact-generators,compact-derive}
we need only handle the generators. For G1 and G2 the preceding
parameters remain in range, so apply induction to the actual
premise. For G3 from cap $r$ to $r+1$ at grade $j$, the old
counter might exceed $C_j^*$. Put $j$ last and use
\cref{stage-bound} at the family $\Lambda_{j,r}$. By
\eqref{counterchoice} and inheritance we can use $C_j^*$ as old
counter, preserving the word and every other coordinate exactly
and the $j$th coordinate on this family.

Write $F_j$ and $F'_j$ for the old and replacement coordinates.
For any diagram $g$ on a shape retained at $r+1$ we have
\[
 \begin{aligned}
 g\in\Lift_{r,r+1} F_j
   &\ \Longleftrightarrow\ \capto{r}g\in F_j\\
   &\ \Longleftrightarrow\ \capto{r}g\in F'_j\\
   &\ \Longleftrightarrow\ g\in\Lift_{r,r+1} F'_j.
 \end{aligned}
\]
The middle equivalence holds because $\capto{r}g$ is on a shape
retained at $r$. Thus we have preserved exactly the part of the
reset output that its color records. Restore the original order of
the coordinates. The new source is in range and strictly earlier
in this order, since its cap is smaller and the other coordinates
are unchanged. Apply induction and perform the reset. Its output
has the desired word and color, hence the desired exact judgment.
\end{proof}

\subsection{From judgments to rows}\label{derive-rows}

\begin{prop}[Finite derivations of actual rows]\label{actual-rows}
Every actual row has a finite derivation by the rules of
\cref{checker} with queries interpreted in $\mathcal P$.
\end{prop}
\begin{proof}
Translate the derivations of \cref{all-judgments} by
\eqref{desired}. Every color used is the image of some ambient
point, since the constructors start with such colors, multiply
them, preserve them or take the image of a step output. The
choice of that point does not affect the row. All its languages
and the auxiliary languages below are regular by
\cref{reading-regular}.

The unit and letter atoms give D1. At these finite words the
lowest skeletons and all their requests are constant with the
appropriate diagonal $X$-value by \cref{properties-Q}, as are the
higher projections. Reading any of them keeps that value at
each node. Products give D2 by
\cref{read-lemma}(i) and \eqref{phi}, and shrinking the lowest
language gives D3 by monotonicity of $\Phi$.

In (iv) idempotence of the color implies idempotence of the
$X$-value and splitting at all grades $i>1$. Indeed the color of
$z^2$ is the color of $z$, so the higher readings of these points
agree, and the product inclusion applies. Use Low with $H$ and
$V_s$. The two equations of (iv) give the first two inclusions
in \eqref{lowcheck}, and the prescribed old and new lowest languages
are exactly $\Phi(H)$ and $\Phi(HV_sH)$. The last inclusion was
verified in \cref{queries}. Thus this step uses only the idempotence
of the finite color.

It remains to translate the steps on actual points. Each preserves
the word, hence the lowest language. At an idempotent
actual source, all child languages split, including the lowest since
$L(u)=L(u)^2$ by \eqref{lowest-mult}. Apply \eqref{phi} again.
\begin{itemize}
\item If G1 keeps $E$ fixed, apply D3 with no changes. Otherwise
Top has the required strict growth, and its query is verified in
\cref{queries}.
\item For G2, inheritance increases the counter by D3. Expansion
uses Mid$_j$ with middle $\tr_j(\pi H_0)$ for the middle $H_0$
in \eqref{gen-i}. A reading of a union uses a diagram from one
of its summands. Two applications of \cref{read-lemma}(i) give
\eqref{midcheck}. The counter increases strictly, the cap and
other pairs stay fixed, and \cref{queries} gives the guard query.
\item G3 increases the cap strictly and keeps all higher pairs.
For the changed child language use \cref{read-lemma}(ii) and for
the others the identity renumbering. This gives D4.
\end{itemize}
All these numerical changes are displayed exactly since the parameters
are in range. For each direct inference concatenate the finite
derivations of its premises and append its conclusion, keeping the
same interpretation of queries throughout.
\end{proof}

\begin{theorem}[Passing tables]\label{passing}
Let $h\ge2$ and let $\alpha$ be onto with $\beta\alpha=\delta$.
A tuple $\mm$ is pointlike for $\BB_h$ if and only if some
finite table of the test in \cref{checker} passes for $\mm$.
\end{theorem}
\begin{proof}
Soundness is \cref{pass-sound}. Conversely choose $u$ with
$\mm\in P(u)$ by \cref{compact-match}. Take the actual row with
$X$-value $(\alpha u,P(u))$ together with the finite family
$\mathcal P$ of \cref{finite-targets}. Concatenate their
derivations from \cref{actual-rows}. All direct premises are
earlier in this list. The union of the listed row languages
contains the designated union used for every query. Enlarging that
union preserves all the query conditions. The resulting table is
valid and contains the requested row.
\end{proof}

\section{The decision algorithm}\label{algorithm}

The proof of \cref{passing} chooses finitely many pseudowords, but it
does not tell us how to find them. We only need the table that they
give rise to. We will enumerate all finite descriptions of tables
and check their rules directly. We say that a search \emph{semidecides}
a property if it halts with a positive answer exactly on the inputs
having that property. On other inputs it may run forever.

\subsection{Expressions and covers}

\begin{lemma}[Expression and cover searches]\label{negative}
Given $h$ and a deterministic finite automaton $D$, one can
semidecide $L(D)\in\BB_h$. Given also a tuple of states, one can
semidecide failure of pointlikeness at level $h$.
\end{lemma}
\begin{proof}
Enumerate the expressions of \eqref{hierarchy} in order of size.
The four initial languages have finite automata. Boolean operations
use products and complementation. To recognize $LaR$, run a machine
for $L$ and maintain the set of possible states of a machine for
$R$. Initially this set is empty. On reading $b$, advance all states
in the set and add the initial state of the second machine if $b=a$
and the first machine accepted just before this step. By induction,
the set consists precisely of the states reached on suffixes following
a possible marked split. Accept if it meets the final states of the
second machine. Thus we can test each expression for equality with
$L(D)$ by checking reachability in a product automaton.

For the second assertion enumerate finite lists of these expressions.
Test whether their union is $A^*$ and whether each language misses
the fiber of some requested state. Both are finite automaton tests.
By \eqref{cover-test} such a list exists if and only if the tuple
fails to be pointlike.
\end{proof}

\subsection{Checking the tree languages}

Fix $h\ge2$ and $p=h-1$. The conditions in \cref{checker} quantify
over trees and lists of arbitrary size. We show that it suffices to
consider finitely many states, even for the queries in which the
choice of a letter depends on an entire forest.

\begin{lemma}[Finite tree operations]\label{tree-verification}
Over a given finite alphabet, inclusion of two regular tree languages
can be checked effectively. Automata can be produced for union,
intersection, an allowed set of labels at every node, synchronized
product, the substitution $\Phi$ and a row language. The guard query
is effective with its universal and existential quantifiers in the
order of \cref{midrule}.
\end{lemma}
\begin{proof}
The first step is to compute the sets $Q_{\rm tree}$ and
$Q_{\rm list}$ of reachable tree and list states. Let $\Gamma$
be the alphabet and $b_\emptyset$ the state of the empty list.
Write $\operatorname{push}(q,b)$ for the state obtained by prepending
a tree in state $q$ to a list in state $b$. Write
$\operatorname{node}(a,b_1,\ldots,b_p)$ for the tree state obtained
from the letter $a$ and the $p$ list states. Starting with two empty
sets, compute the least pair satisfying
\begin{equation}\label{invariant}
 b_\emptyset\in Q_{\rm list},\quad
 \operatorname{push}(Q_{\rm tree},Q_{\rm list})\subseteq Q_{\rm list},\quad
 \operatorname{node}(\Gamma,Q_{\rm list}^p)\subseteq Q_{\rm tree}.
\end{equation}
On sets of inputs these operations denote the sets of all possible
outputs.
This process terminates since the state spaces are finite. Every
state reached by a tree or a list occurs in the corresponding set,
by induction on the input. Conversely each state added to the sets
has a witness. In the last operation we can choose a list witnessing
each of the $p$ entries independently. In particular, to test
inclusion, run the two machines in parallel and check that no
reachable pair accepts on the first side and rejects on the second.

Parallel runs give union and intersection by the final predicate.
A Boolean flag propagated through both node and list operations
tests a condition at every node. To recognize a row, run the child
machines together. At each list record for each machine whether it
accepts every member. A node sees its letter and the flags for the
lists, so it can check its head condition and the appropriate flag for
each grade.

\paragraph{Synchronized product.}
Store the set of possible pairs of input states. On the empty list
start with the pair of empty-list states. On prepending, take all
componentwise pushes from the two sets. At a node with output letter
$c$, choose $a,b$ related to $c$ and one attainable pair at each child
list. Apply the two node operations. Induction on the output gives
both directions of the invariant. Any related inputs supply these
choices. Conversely all witnesses can be assembled because each
chosen pair already has the required output shape at that position.
Accept if some pair is accepting on both sides.

\paragraph{Substitution.}
Run all block machines on the concrete input. Simultaneously compute
sets of possible skeleton states. At a node try a skeleton letter $y$
precisely when the $B_y$ machine accepts that node with its grade-one
list replaced by the empty list, leaving the other lists intact.
For each such $y$, apply the skeleton node operation to the attainable
states of the grade-one list, using empty lists at all other grades.
The list operation again takes all possible pushes. The two
computations play different roles. The first runs on whole concrete
subtrees, and the second follows only grade-one edges. Decomposing
a substitution at its root gives exactly these transitions. In the
reverse direction graft the list of substituted trees at the empty
grade-one position of the chosen block. This proves the invariant
and hence the acceptance test.

\paragraph{Guard.}
Run the child machines, the machine for $\WW$ and the one for the
auxiliary language $H$ together. Retain the root letter and the vector
of list states at a node, and record emptiness at each list.
For each reachable tree state accepting
$H$, check that the required lists at grades $i\le g$ are empty.
For \emph{each} vector of reachable list states passing the premise
flags, try all permitted pairs of parent and guard letters. Evaluate
the guard on the lists at grades $i\ge g$ with all others empty.
Use its singleton list at $g$, the lists at $i<g$ from the vector
and the saved higher lists
to evaluate the parent. Require an accepting run of $\WW$ for at
least one choice. This order permits the letters to depend on both
the auxiliary tree and the forest.

Every auxiliary tree and every allowed forest occur in this test
through their states. Conversely, for a reachable tree state and
a vector of reachable list states, choose witnesses for them
independently. The flags ensure that the forest is allowed. Applying
the query to these witnesses gives the two letters required by the
finite test. For Top the auxiliary tree is a leaf. Repeat the test
for each prescribed tuple and coordinate.
\end{proof}

\subsection{Searching for an obstruction}

\begin{prop}[Search for a pointlike tuple]\label{positive}
Pointlikeness of a tuple of states is semidecidable uniformly in
the level, alphabet, automaton and tuple length.
\end{prop}
\begin{proof}
Compute the monoid and the finite sets $D_i$ of \cref{presented}.
It suffices to find a pointlike tuple in $\prod_i D_i$.
At levels zero and one we have finite tests by \cref{zero,one}.
Suppose $h\ge2$ and fix a candidate tuple.

Enumerate a bound $B$, a list of rows, and for each row a proposed
rule with all its premises and auxiliary data. Enumerate these
objects together in order of total encoding length. This way we
also reach larger bounds when a smaller bound admits no certificate.
For a given $B$ the concrete alphabet is finite, and every regular
language in the rules can be specified by a finite transition table.

Use \cref{tree-verification} to build the union $\WW$ of all the
row languages. At each row check that its direct premises occur
earlier. D1--D3 and the splitting requirements reduce to tests of
labels and language inclusions. For D4 take the synchronized product
of a language with itself using the relation
\[
  \bigl((a,\nu),(a,\nu),(a,\nu')\bigr),\qquad \nu\le\nu'.
\]
The two inputs must coincide at every node. Hence this operation
gives exactly the allowed increases of the arrays on the child trees.

For Low check associativity of the proposed multiplication on $Y$
on each triple of letters, and $B_z\subseteq B_xB_y$ for every
$z\in xy$. Use substitution and inclusion to check \eqref{lowcheck}.
For Mid check \eqref{midcheck} and its guard query. For Top check
the enlargement and all its guard queries. In each case the numerical
conditions are finite comparisons. Finally check that some row
contains the requested tuple in its set component.

Every test terminates. By \cref{passing}, this search succeeds
exactly for the pointlike tuples. Running it in parallel for the
finitely many candidates proves the proposition.
\end{proof}

\begin{proof}[Proof of \cref{point,main}]
For a tuple of states, alternate steps of the two searches in
\cref{negative,positive}. Exactly one of them succeeds. This proves
\cref{point}.

For membership, apply \cref{point} to every pair consisting of a
final state and a nonfinal state. Answer yes if and only if none of
these pairs is pointlike. This is correct by \cref{pairs}. Equivalently,
we may run the expression search in parallel with the searches for
certificates for those pairs. The former gives a defining expression
when the answer is yes, and the latter give a finite obstruction
when the answer is no.
\end{proof}

\subsection{Binary inputs}

Fix $h\ge0$. We now express \cref{main} as a decision problem on
binary strings. A machine deciding this problem must also halt on
strings that do not encode automata.

For $v\in\Nat$ write $[v]=1^\ell 0\operatorname{bin}(v)$, where $\operatorname{bin}(v)$
is the binary expansion of $v$ of length $\ell$, most significant bit
first, with $\operatorname{bin}(0)=0$. Number the letters and states
from zero. For an alphabet of size $a$, a state set of size $n$,
initial state $q$ and transition function $\tau$, let $b_s$ be $1$
if state $s$ is final and $0$ otherwise. We use the code
\[
 \operatorname{code}(D)=[a][n][q]\,
  \left(\prod_{s=0}^{n-1}\prod_{i=0}^{a-1}[\tau(s,i)]\right)
  b_0\cdots b_{n-1}.
\]
The products concatenate strings in the displayed order.

\begin{cor}[Membership for binary encodings]\label{official}
For every $h\ge0$, the set of codes of deterministic finite automata
over finite nonempty alphabets whose languages belong to level $h$
is recursive.
\end{cor}
\begin{proof}
To read a field, count the initial ones, skip the zero and read
as many bits as the count. Reject if a required bit is missing or
a field is noncanonical. Read the three header fields, then $na$
transition fields and exactly $n$ final bits. Check $a>0$, $q<n$
and that all transitions are below $n$. Reject any remaining input.
The field rule recovers each encoded number uniquely, so these checks
accept precisely the valid descriptions. On such a description run
the algorithm of \cref{main} at the given $h$.

All operations in the algorithm are finite manipulations of lists,
tables and sets, and interleaving finitely many searches. They can
be performed by a deterministic Turing machine with read-only input
and finitely many work tapes. For instance, store the pending
computations as a list of configurations and repeatedly replace each
by its successor until one returns an answer. The termination proof
above applies to every valid description, and the preliminary check
halts on every string.
\end{proof}

\paragraph{Formalization.}
The uniform algorithm and \cref{official} have been formalized
and checked in Lean~4.
To obtain a deterministic Turing machine from a computable predicate,
the formal proof simulates four stacks on four work tapes. The
\href{https://github.com/Musan-HaoWu/dot-depth-hierarchy/blob/main/lean/DotDepth.lean}{Lean source}
and
\href{https://github.com/Musan-HaoWu/dot-depth-hierarchy/blob/main/lean/README.md\#reproduce-the-checks}{verification guide}
are on GitHub.\footnote{The only warning during verification
comes from the deprecated import \texttt{Mathlib.Data.Nat.Lattice}
in the TCS500 definitions~\cite{TCS}, which we use unchanged.}
\begin{center}
  \url{https://github.com/Musan-HaoWu/dot-depth-hierarchy}
\end{center}

\section*{Use of generative AI}\label{ai-disclosure}
\addcontentsline{toc}{section}{Use of generative AI}
OpenAI Codex agents running GPT-6.3 Astra carried out most of the
mathematical research, including the development and testing of
proof strategies. They also wrote most of the Lean formalization
and drafted most of this manuscript. The authors take responsibility
for the contents of this manuscript.

\begingroup
\small
\setlength{\parskip}{0pt}
\newcommand{\dddoi}[1]{\href{https://doi.org/#1}{doi:\nolinkurl{#1}}}
\phantomsection
\pdfbookmark[1]{References}{biblist}

\endgroup

\begin{thebibliography}{99}
\setlength{\itemsep}{4pt plus 1pt minus 1pt}
\bibitem{ACZ}
J.~Almeida, J.~C.~Costa and M.~Zeitoun.
Pointlike sets with respect to $\mathbf R$ and $\mathbf J$.
\emph{Journal of Pure and Applied Algebra} \textbf{212}(3),
486--499, 2008. \dddoi{10.1016/j.jpaa.2007.06.007}.

\bibitem{BCPS}
C.~Barloy, M.~Cadilhac, C.~Paperman and H.~Straubing.
The alternation hierarchy of first-order logic on words is decidable.
Withdrawn preprint, 2025.
\href{https://arxiv.org/abs/2501.14899v2}{arXiv:2501.14899v2, withdrawal notice}.

\bibitem{BK78}
J.~A.~Brzozowski and R.~Knast.
The dot-depth hierarchy of star-free languages is infinite.
\emph{Journal of Computer and System Sciences} \textbf{16}(1),
37--55, 1978. \dddoi{10.1016/0022-0000(78)90049-1}.

\bibitem{CB71}
R.~S.~Cohen and J.~A.~Brzozowski.
Dot-depth of star-free events.
\emph{Journal of Computer and System Sciences} \textbf{5}(1),
1--16, 1971. \dddoi{10.1016/S0022-0000(71)80003-X}.

\bibitem{Higman}
G.~Higman. Ordering by divisibility in abstract algebras.
\emph{Proceedings of the London Mathematical Society}, third series,
\textbf{2}(1), 326--336, 1952. \dddoi{10.1112/plms/s3-2.1.326}.

\bibitem{Knast}
R.~Knast. A semigroup characterization of dot-depth one languages.
\emph{RAIRO -- Informatique th\'eorique} \textbf{17}(4),
321--330, 1983. \dddoi{10.1051/ita/1983170403211}.

\bibitem{PP86}
D.~Perrin and J.-\'E.~Pin. First-order logic and star-free sets.
\emph{Journal of Computer and System Sciences} \textbf{32}(3),
393--406, 1986. \dddoi{10.1016/0022-0000(86)90037-1}.

\bibitem{PS85}
J.-\'E.~Pin and H.~Straubing. Monoids of upper-triangular matrices.
In \emph{Semigroups. Structure and Universal Algebraic Problems},
Colloquia Mathematica Societatis J\'anos Bolyai \textbf{39},
259--272, North-Holland, 1985.
\href{https://www.irif.fr/~jep/PDF/UpperTriangular.pdf}{Author version}.

\bibitem{Place}
T.~Place. Separating regular languages with two quantifier alternations.
\emph{Logical Methods in Computer Science} \textbf{14}(4),
article 16, 2018. \dddoi{10.23638/LMCS-14(4:16)2018}.

\bibitem{PZCover}
T.~Place and M.~Zeitoun. The covering problem.
\emph{Logical Methods in Computer Science} \textbf{14}(3),
article 1, 2018. \dddoi{10.23638/LMCS-14(3:1)2018}.

\bibitem{PZ19}
T.~Place and M.~Zeitoun.
Going higher in first-order quantifier alternation hierarchies on words.
\emph{Journal of the ACM} \textbf{66}(2), article 12, 2019.
\dddoi{10.1145/3303991}.

\bibitem{PZGeneric}
T.~Place and M.~Zeitoun. Generic results for concatenation hierarchies.
\emph{Theory of Computing Systems} \textbf{63}(4),
849--901, 2019. \dddoi{10.1007/s00224-018-9867-0}.

\bibitem{PZSucc}
T.~Place and M.~Zeitoun. Adding successor: a transfer theorem for
separation and covering.
\emph{ACM Transactions on Computational Logic} \textbf{21}(2),
article 9, 2020. \dddoi{10.1145/3356339}.

\bibitem{PZ21}
T.~Place and M.~Zeitoun. Separation for dot-depth two.
\emph{Logical Methods in Computer Science} \textbf{17}(3), article 24, 2021.
\dddoi{10.46298/lmcs-17(3:24)2021}.

\bibitem{PZ24}
T.~Place and M.~Zeitoun. Dot-depth three, return of the $\mathcal J$-class.
In \emph{Proceedings of the 39th Annual ACM/IEEE Symposium on Logic
in Computer Science}, article 64, 2024. \dddoi{10.1145/3661814.3662082}.

\bibitem{PZ26}
T.~Place and M.~Zeitoun. A generic characterization of Boolean polynomial
closure and application to the dot-depth hierarchy.
Preprint, 2026. \href{https://arxiv.org/abs/2612.08408}{arXiv:2612.08408}.

\bibitem{Simon}
I.~Simon. Factorization forests of finite height.
\emph{Theoretical Computer Science} \textbf{72}(1), 65--94, 1990.
\dddoi{10.1016/0304-3975(90)90047-L}.

\bibitem{Thomas}
W.~Thomas. Classifying regular events in symbolic logic.
\emph{Journal of Computer and System Sciences} \textbf{25}(3),
360--376, 1982. \dddoi{10.1016/0022-0000(82)90016-2}.

\bibitem{TCS}
TCS500. \href{https://vaclavrozhon.github.io/TCS500/index.html\#TCS-6561}%
{Decidability of every level of the dot-depth hierarchy}.
\href{https://prove2.me/theorems/aa254501-056f-576c-9c4c-c2277cd3ee2c}{Formal statement}
and \href{https://github.com/prove2me/formalpedia/tree/919d330fa98a790175cff0dde487f3b2602b875f/envs/0df444a/Definitions}{definitions}.
\end{thebibliography}
\end{document}